\RequirePackage{fix-cm}
\documentclass[twocolumn,epjc3]{svjour3}  
\smartqed  
\RequirePackage{graphicx}
\journalname{Eur. Phys. J. C}
\usepackage{cite}
\usepackage{amsmath}
\usepackage{amsfonts}
\usepackage{amssymb}
\usepackage{makeidx}
\usepackage{graphicx}
\usepackage{lmodern}
\usepackage{color}

\usepackage{bm}
\usepackage{enumerate}
\usepackage{float}
\usepackage{soul}
\usepackage{cancel}
\usepackage{multirow}
\usepackage{rotating}   
\usepackage{multirow} 
\usepackage{makecell}
\usepackage{booktabs}

\begin{document}
\title{Diminishing Dark Energy and the Evolution of Gravitational Waves in an FLRW Universe in $f(R,T)$ Gravity}

\author{Pham Van Ky \thanksref{e,addr1,addr2}, Nguyen Thi Hong Van \thanksref{addr1}, Phan To Quyen \thanksref{addr2, addr3, addr4}, Dinh Nguyen Dinh \thanksref{addr1},  Tran Tien Manh \thanksref{addr1}}

\thankstext{e}{e-mail: phamkyvatly@gmail.com (corresponding author)\\
ORCID: 0000-0003-4914-0859}

\institute{
\small
\textit{Institute of physics, Vietnam academy of science and technology (VAST), 10 Dao Tan, Hanoi, Viet Nam.\\}\label{addr1}
\and
\small
\textit{Graduate university of science and technology, Vietnam academy of science and technology (VAST), 18 Hoang Quoc Viet, Hanoi, Viet Nam.\\}\label{addr2}
\and
\small
\textit{Tuy Phuoc No. 1 High School, 194 Nguyen Hue, Tuy Phuoc Commune, Gia Lai Province, Vietnam.\\}\label{addr3}
\and
\small
\textit{Institute for interdisciplinary research in science and education, ICISE, Quy Nhon.}\label{addr4}
}

\date{Received: date / Accepted: date}
%
%
\maketitle
\begin{abstract}
We propose an $f(R,T)$ gravity model with $T$ being the trace of the energy--momentum tensor of standard matter, without introducing any exotic forms of matter. This model allows for two scenarios of cosmic evolution, both describing a decrease in the dark energy density over time, with the Universe undergoing accelerated expansion at the present time, and both having the potential to alleviate the Hubble tension. However, while the first scenario predicts that the Universe will undergo accelerated expansion forever, the second scenario predicts a transition from accelerated expansion to decelerated expansion in the future, but the Universe will continue to expand forever without turning around and contracting. In both scenarios, corrections to the dynamics of the Universe become significant mainly at late times and in the future, whereas gravitational corrections in high-density environments (such as the early Universe or astrophysical objects) are negligible. However, differences in the dynamics of the background Universe lead to significant differences in the evolution of primordial gravitational waves compared with the $\Lambda$CDM model. In the distant future, in the first scenario, although the Hubble parameter tends to zero rather than approaching a positive constant as in the $\Lambda$CDM model, the amplitudes of gravitational waves still approach constant values, as in the $\Lambda$CDM model. In contrast, in the second scenario, gravitational waves continue to oscillate with amplitudes decreasing in inverse proportion to the scale factor $a(t)$ of the Universe.
\end{abstract}

\section{Introduction}
In a recent study~\cite{VanKy:2026mdt}, we demonstrated that when describing the evolution of the Universe by considering only standard matter components, without introducing exotic scalar fields,  within the adopted perfect-fluid variational formulation, the energy--momentum conservation law $\nabla_{\mu} T^{\mu\nu} = 0$ is identically satisfied for general $f(R, T)$ gravity models. This result significantly relaxes previous theoretical constraints, which restricted possible cosmological scenarios to a narrow class of functional forms of $f(R, T)$ that ensure energy--momentum conservation. More importantly, in that paper, we obtained the exact expression for the tensor $ \Theta_{\mu\nu} $, an important quantity in $ f(R, T) $ gravity whose mathematical expression had previously been the subject of considerable debate. Based on the theoretical results established in~\cite{VanKy:2026mdt},  the present paper applies this formulation to a systematic investigation of the dynamical evolution of the Universe.\\

As is well known, in the $\Lambda$CDM model with the gravitational Lagrangian $\mathcal{L}_G = R - 2\Lambda$, the Universe undergoes accelerated expansion ($\ddot{a} > 0$) since the transition to cosmic acceleration, and approaches an asymptotically de Sitter phase in which the absolute acceleration $\ddot{a}$ increases exponentially forever. However, recent studies suggest that dark energy may evolve and weaken at late times \cite{Gialamas:2025pwv, VanRaamsdonk:2025wvj, DESI:2025wyn, DESI:2025zgx}. Nevertheless, the robustness of the evidence for dynamical dark energy remains under discussion, particularly in view of possible inconsistencies among observational data sets \cite{Wang:2025bkk}. A decreasing dark energy density does not necessarily imply a decreasing absolute acceleration $\ddot a$; the evolution of the relative acceleration $\ddot a/a$ must be examined separately.

In addition, in the $\Lambda$CDM model, the Hubble parameter $ H^{\Lambda\mathrm{CDM}}(z) $ can be expressed in the form
{\scriptsize
\begin{align}
\frac{H^{\Lambda\mathrm{CDM}}(z)}{\sqrt{(1+z)^4\Omega^{\Lambda\mathrm{CDM}}_{r0} + (1+z)^3\Omega^{\Lambda\mathrm{CDM}}_{m0}+\Omega^{\Lambda\mathrm{CDM}}_{\Lambda 0}}} = H_0^{\Lambda\mathrm{CDM}}, \label{GRct}
\end{align}}
where the superscript $\Lambda\mathrm{CDM}$ is used to distinguish the quantities in the standard model from those in modified gravity theories. Theoretically, the left-hand side of Eq.~\eqref{GRct} must remain constant and be exactly equal to the present-day Hubble constant $H_0^{\Lambda\mathrm{CDM}}$ at all epochs. However, observations reveal a serious discrepancy---known as the Hubble tension: while early-Universe measurements from the cosmic microwave background (CMB) ($z \approx 1100$), extrapolated through Eq.~\eqref{GRct}, yield the value $H_0^{\Lambda\mathrm{CDM}} \approx 67.4\,\mathrm{km\,s^{-1}\,Mpc^{-1}}$  \cite{Planck:2018vyg},  local distance-ladder measurements at $z \approx 0$ (using Cepheid and J-region asymptotic giant branch (JAGB) stars, Type Ia supernovae, and JWST observations) yield $H_0^{\Lambda\mathrm{CDM}} \approx 73\,\mathrm{km\,s^{-1}\,Mpc^{-1}}$ \cite{Riess:2021jrx, Breuval:2024lsv, Li:2025ife}. This discrepancy motivates investigations beyond the standard $\Lambda$CDM model, including modifications to recombination physics \cite{Hart:2019dxi} and late-time gravity. In modified gravity models, the ratio obtained by normalizing $H(z)$ with the reference $\Lambda$CDM expansion function can depend on redshift. We denote this diagnostic quantity by $H^{\rm eff}_0(z)$, while the actual present-day Hubble constant $H_0=H(0)$ remains fixed. This method, following Ref.~\cite{Krishnan:2020vaf}, is used to provide a common normalization for comparison with the $\Lambda$CDM model. Note that, according to Ref.~\cite{Krishnan:2020vaf}, $ H^{\rm eff}_0(z) $ (denoted by $\mathbb{H}_0(z)$) reflects the ``running'' of the present-day Hubble constant $ H_0 $ with redshift $ z $.\\

The $f(R,T)$ theory was proposed by Harko et al. in
2011 to incorporate a coupling between geometry and
matter in the gravitational Lagrangian \cite{Harko:2011kv}.
In this study, using only the trace $T$ of the
energy--momentum tensor of standard matter (without
introducing additional scalar fields), we propose
a model with the gravitational Lagrangian
\begin{equation}
f(R,T)
=
R-\lambda
\frac{(T/T_0)^n}{1+(T/T_0)^n},
\qquad n>0,
\label{fRT1}
\end{equation}
which not only gives rise to a scenario of diminishing dark energy but also has the potential to alleviate the Hubble tension through the running Hubble constant $ H^{\rm eff}_0(z) $, as discussed above. Note that, with the sign convention adopted in this
paper, $T=\epsilon-3P$. To extend the model to cases
with $T<0$ for noninteger values of $n$, a natural
possibility is to replace $T/T_0$ with $|T/T_0|$
in Eq.~\eqref{fRT1}. However, as will be seen below,
in this paper we restrict our attention to physical
systems satisfying $T\geq0$, such as the cosmological
background considered here and objects in the Solar
System, including their exterior vacuum regions.
For convenience, we therefore omit the absolute
value signs. In future studies of compact objects
such as neutron stars, where $T$ may become negative
in some regions of matter, such an extension of
the model may be considered.

From Eq.~\eqref{fRT1}, we can immediately draw
the following qualitative conclusions. First, for the Universe at the present time, $ T=T_0 $, we have $ f(R, T)=R-\frac{\lambda}{2} $, that is, if we choose $ \lambda=4\Lambda $, we obtain the gravitational Lagrangian of the $ \Lambda $CDM model, explaining the accelerated expansion of the Universe today. Second, in the early Universe, when $ T $ is very large, we have $ f(R, T)=R-\lambda $. During this epoch, $ \lambda $ and $ \Lambda $ are very small compared with $ R $, so the model does not introduce any significant corrections to GR. The model gives significant corrections to the $ \Lambda $CDM model only at late times and in the future. Note that the relation $ \lambda=4\Lambda $ is only qualitative, that is, in the detailed derivations below, we do not necessarily use this relation but instead use a value of the constant $ \lambda $ consistent with observational data. Third, as the Universe expands, $ T $ gradually decreases, and it is easy to see that the quantity $\Lambda_{eff}= \frac{\lambda}{2}\frac{(T/T_0)^n}{1+(T/T_0)^n}$ also gradually decreases, describing the weakening of dark energy. All the considerations presented above are only qualitative estimates.

We perform detailed quantitative calculations using both analytical and numerical methods to describe the evolution of the Universe. As presented in the abstract, the model \eqref{fRT1} gives two scenarios of cosmic evolution depending on the exponent $ n $. Both scenarios give a decreasing dark energy density and an accelerating Universe ($ \ddot{a} > 0 $) today, and both have the potential to alleviate the Hubble tension. However, one scenario predicts that the Universe will undergo accelerated expansion forever, while the other predicts that the Universe will undergo decelerated expansion in the distant future without turning around and contracting.

The Newtonian limit for astrophysical objects (such as the Earth, the Sun, stars, etc.) is also investigated in detail. The results show that, for astrophysical objects, the corrections introduced by the model are so small that they cannot be measured experimentally. In general, when $ T $ is small (as in the late Universe), the model gives significant corrections. However, when $ T $ is large (as in the early Universe or astrophysical objects), the corrections introduced by the model are very small and can be neglected.

The dependence of primordial  gravitational waves on the cosmological expansion history has been studied for several dark energy models \cite{Boyle:2005se, Micheletti:2025cit}. Cosmological tensor perturbations have also been investigated in higher-order $f(R)$ gravity \cite{Ananda:2007xh} and, using polar perturbations of the FLRW spacetime, in the linear trace-coupling model $f(R,T)=R+2\lambda T$ \cite{Sharif:2019hyl}. In the present work, we focus on the distant future of an expanding Universe in which dark energy weakens continuously. In particular, we examine how two expansion histories arising from the same nonlinear trace-coupling model lead to different asymptotic behaviors of primordial tensor modes.

However, when considering the effect of the expanding background Universe on the evolution of gravitational waves, the corrections introduced by the model become significant. We investigate the evolution of gravitational waves on the expanding cosmological background corresponding to the two scenarios mentioned above.\\ The results show that, in the first scenario, the amplitude of gravitational waves asymptotically approaches a constant in the future, that is, the amplitude curve approaches a horizontal line, as in the $ \Lambda $CDM model. In the second scenario, a more distinctive result is obtained, showing that gravitational waves continue to oscillate with amplitudes gradually decreasing in inverse proportion to the scale factor $ a(t) $ of the Universe. These results are demonstrated using both analytical and numerical methods.\\

In this article, the following conventions are used:

- Signature of the Minkowski metric: \((+,-,-,-)\), that is, the infinitesimal distance is given as 
  \[ ds^2 = \eta_{\mu\nu} dx^{\mu} dx^{\nu} \equiv (dx^0)^2 - dx^2 - dy^2 - dz^2,~ \text{with}~ x^0 = ct. \]

- Riemann curvature tensor:
  \begin{align*}
  R^{\alpha}_{~\mu\beta\nu} = &\frac{\partial \Gamma^\alpha_{\mu\beta}}{\partial x^\nu} - \frac{\partial \Gamma^\alpha_{\mu\nu}}{\partial x^\beta} + \Gamma^\alpha_{\sigma\nu} \Gamma^\sigma_{\mu\beta} - \Gamma^\alpha_{\sigma\beta} \Gamma^\sigma_{\mu\nu}.
  \end{align*}

- Ricci tensor: \( R_{\mu\nu} = R^\alpha_{~\mu\alpha\nu} \).

- Scalar curvature: \( R = g^{\mu\nu} R_{\mu\nu} \), \( g^{\mu\nu} = g^{\mu\nu}(x) \).

- Energy-momentum tensor of the perfect fluid: 
  \begin{equation*}
  T_{\mu\nu} = \frac{1}{c^2} (\epsilon + P) u_\mu u_\nu - P g_{\mu\nu},
  \end{equation*}
  where \( u^\mu = \frac{dx^\mu}{d\tau} = c \frac{dx^\mu}{ds} \), \( u^\mu u_\mu = c^2 \), while \(\epsilon\) and \(P\) are the energy density and the pressure, respectively. 

- The Einstein field equations
  \begin{align*}
  R_{\mu\nu} - \frac{1}{2} g_{\mu\nu} R = -k T_{\mu\nu},
  \end{align*}
  with \( k = 8\pi G / c^4 \).

\section{Field equations}
The Lagrangian \eqref{fRT1} can be written in the form $ f(R,T)=R-\lambda\Phi(x) $, where
\begin{equation}
\Phi(x)=\frac{x^n}{1+x^n}
\label{fRT2}
\end{equation}
with the dimensionless variable
\begin{equation}
x=\frac{T}{T_0}.
\end{equation}
Here, $ T $ is the trace of the energy--momentum tensor of matter in general, and its value depends on the context under consideration, such as the Universe or astrophysical objects (e.g., stars). However, the constant $T_0$ is always kept fixed regardless of whether the Universe or astrophysical objects are considered; it is the trace of the energy--momentum tensor of matter in the Universe today. The first derivative $ \Phi'(x)=d\Phi(x)/dx $ is
\begin{equation}
\Phi'(x)
=
\frac{nx^{n-1}}{(1+x^n)^2}.
\label{fRT3}
\end{equation}
With the sign convention adopted in this paper, $ T \geqslant 0 $ and hence $x\geqslant 0$. To avoid possible singularities, we choose $n>0$, implying that $ \Phi'(x)\geqslant 0 $. Therefore, $\Phi(x)$ is a monotonically increasing function
of the matter density. It is also easy to see that $ \Phi(x) $ approaches a saturation value of $ 1 $ at high densities and vanishes as $T\to 0$.

According to the sign conventions presented in the Introduction, the field equation
used in this study is \cite{VanKy:2026mdt}
\begin{align}
&f_RR_{\mu\nu}
-\frac12fg_{\mu\nu}
+
(\nabla_\mu\nabla_\nu
-g_{\mu\nu}\Box)f_R
= \nonumber\\
&
-kT_{\mu\nu}
-f_T
(T_{\mu\nu}+\Theta_{\mu\nu}).
\label{fRT7}
\end{align}
Here, $ f_R=\partial f(R, T)/\partial R $ and $ f_T=\partial f(R, T)/\partial T $. For the model under consideration, $ f_R=1 $, $ f_{RR}=0 $,
\begin{equation}
f_T
=
-\frac{\lambda}{T_0}\Phi'(x).
\end{equation}
Since $f_R$ is constant, $ \nabla_\mu f_R=0 $ and $ \Box f_R=0 $. Substituting these expressions into the field equation,
we obtain
\begin{equation}
G_{\mu\nu}
=
-kT_{\mu\nu}
-\frac{\lambda}{2}\Phi(x)g_{\mu\nu}
+
\frac{\lambda}{T_0}\Phi'(x)
(T_{\mu\nu}+\Theta_{\mu\nu}).
\label{fRT8}
\end{equation}
where the Einstein tensor is given by
\begin{align}
G_{\mu\nu}= R_{\mu\nu} - \frac{1}{2} g_{\mu\nu} R. \label{G}
\end{align}
The tensor $\Theta_{\sigma\gamma}$ associated with a perfect
fluid can be expressed in the form (see Ref.~\cite{VanKy:2026mdt})
\begin{equation}
\Theta_{\sigma\gamma}
=\frac{1}{2}\rho
\left(g_{\sigma\gamma}-u_{\sigma}u_{\gamma}\right)
\frac{\partial(\epsilon-3P)}{\partial\rho}
-T_{\sigma\gamma},
\label{fRT9}
\end{equation}
($ c=1$). Here, $\epsilon$, $P$, and $\rho$ denote, respectively,
the total energy density in the rest frame of the fluid
(including both the rest-mass energy and the internal
energy associated with the pressure), the pressure,
and the rest-mass density. The trace of
the energy--momentum tensor is given by $T=\epsilon-3P$.
An important feature of Eq.~\eqref{fRT9}
is that the tensor $\Theta_{\sigma\gamma}$ is determined
by the standard perfect-fluid energy--momentum tensor,
without requiring an explicit specification of the
matter Lagrangian $L_m$ within the adopted variational
formulation. Consequently, this expression is applicable
to both cosmological and astrophysical systems.

For a homogeneous cosmological fluid, provided that
$\dot{\rho}\neq0$, the derivatives with respect to
$\rho$ along the background evolution can be evaluated as
$\partial P/\partial\rho=\dot{P}/\dot{\rho}$ and
$\partial\epsilon/\partial\rho=\dot{\epsilon}/\dot{\rho}$.
In particular, for pressureless matter ($P=0$),
the energy density reduces to $\epsilon=\rho$.

Let us now consider a reference frame in which the
spatial components of the four-velocity vanish,
i.e., $u^1=u^2=u^3=0$. Such a condition is satisfied
by a static perfect fluid in astrophysical systems
as well as by a cosmological fluid in the comoving
frame. Taking into account the normalization condition
$u^\mu u_\mu=u^0u_0=1$, from
Eq.~\eqref{fRT9} we obtain
\begin{equation}
\Theta^0_0=-T^0_0=-\epsilon,
\label{fRT10}
\end{equation}
and
\begin{equation}
\Theta^1_1=\Theta^2_2=\Theta^3_3
=\frac{1}{2}\rho
\frac{\partial(\epsilon-3P)}{\partial\rho}+P.
\label{fRT11}
\end{equation}
Equations~\eqref{fRT10} and
\eqref{fRT11} therefore provide a common
description of the tensor $\Theta^\mu_\nu$ for
both static stellar configurations and homogeneous
cosmological backgrounds.

\section{Equations governing the evolution of the FLRW Universe}

Assume that the Universe contains pressureless matter (baryonic matter and cold dark matter)
and radiation:
\begin{equation}
\rho=\rho_m+\rho_r,
\end{equation}
\begin{equation}
P=P_m+P_r.
\end{equation}
For pressureless matter, $ P_m=0 $, while for radiation, $P_r=\frac{\rho_r}{3}$. Therefore, $T_r=\rho_r-3P_r=0$, and the trace of the energy--momentum tensor $ T=\rho-3P $ is
\begin{equation}
T=\rho_m.
\label{fRT13}
\end{equation}
It follows that $T_0=\rho_{m0}$. In the cosmological context, we have $ \epsilon = \rho $ (see Ref.~\cite{VanKy:2026mdt}), and hence, according to \eqref{fRT10}--\eqref{fRT11}, we have
\begin{equation}
\Theta^0{}_0=-\rho,
\end{equation}
and (here, there is no summation over the index $ i $, $ i=1, 2, 3 $)
\begin{equation}
\Theta^i{}_i
=
\frac{\rho}{2}+P
-\frac{3\rho}{2}
\frac{d P}{d\rho}.
\end{equation}
For pressureless matter, $ \Theta^0{}_{0(m)}=-\rho_m $ and $ \Theta^i{}_{i(m)}=\frac{\rho_m}{2} $. For radiation, $ \frac{d P_r}{d\rho_r}=\frac13 $, implying that $ \Theta^0{}_{0(r)}=-\rho_r $ and $ \Theta^i{}_{i(r)}=\frac{\rho_r}{3} $. Therefore,
\begin{equation}
\Theta^0{}_0=\Theta^0{}_{0(m)}+\Theta^0{}_{0(r)}=-(\rho_m+\rho_r),
\end{equation}
and (here, there is no summation over the index $ i $, $ i=1, 2, 3 $)
\begin{equation}
\Theta^i{}_i=\Theta^i{}_{i(m)}+\Theta^i{}_{i(r)}
=
\frac{\rho_m}{2}+\frac{\rho_r}{3}.
\end{equation}
Since $ T^0{}_0=\rho_m+\rho_r $ and $ T^1{}_1=T^2{}_2=T^3{}_3=-\frac{\rho_r}{3} $, we have
\begin{equation}
T^0{}_0+\Theta^0{}_0=0,
\label{fRT14}
\end{equation}
and
\begin{equation}
T^i{}_i+\Theta^i{}_i
=
\frac{\rho_m}{2}.
\label{fRT15}
\end{equation}

Consider the spatially flat FLRW metric:
\begin{equation}
d s^2
=
d t^2
-a^2(t)
(d x^2+d y^2+d z^2).
\end{equation}

With the definitions of the Hubble parameter $ H=\dfrac{\dot a}{a} $ and the relative acceleration $ A=\dfrac{\ddot a}{a} $, we obtain
\begin{align}
&R_{00}=3A,\\
&R_{ij}=-(a\ddot a+2\dot a^2)\delta_{ij},\\
&R^i{}_i=A+2H^2\quad (\text{no summation}),\\
&R=6(A+H^2).
\end{align}
Therefore, $ G^0{}_0=-3H^2 $ and $ G^i{}_i=-(2A+H^2) $.\\

The temporal component of Eq. \eqref{fRT8} is
\begin{align}
-3H^2
={}&
-k(\rho_m+\rho_r)
-\frac{\lambda}{2}\Phi(x)
\nonumber\\
&+
\frac{\lambda}{T_0}\Phi'(x)
(T^0{}_0+\Theta^0{}_0),
\end{align}
using Eq.~\eqref{fRT14}, this equation becomes
\begin{equation}
3H^2
=
k(\rho_m+\rho_r)
+
\frac{\lambda}{2}
\frac{x^n}{1+x^n}.
\label{fRT16}
\end{equation}

The spatial component of Eq. \eqref{fRT8} is (here, there is no summation over $i$):
\begin{equation}
-(2A+H^2)=kP-\frac{\lambda}{2}\Phi(x)
+\frac{\lambda}{T_0}\Phi'(x)(T^i{}_i+\Theta^i{}_i),
\end{equation}
with $P=\rho_r/3$ and, according to \eqref{fRT15}, $T^i{}_i+\Theta^i{}_i=\rho_m/2$, we have (note that \eqref{fRT13} is used)
\begin{equation}
2A+H^2
=
-\frac{k\rho_r}{3}
+\frac{\lambda}{2}\Phi(x)
-\frac{\lambda x}{2}\Phi'(x),
\end{equation}
combining this equation with Eq.~\eqref{fRT16},
we obtain
\begin{equation}
A
=
-\frac{k}{6}(\rho_m+2\rho_r)
+\frac{\lambda}{6}\Phi(x)
-\frac{\lambda x}{4}\Phi'(x),
\label{fRT17}
\end{equation}
or equivalently,

\begin{align}
A=\frac{\ddot a}{a}
=
-\frac{k}{6}(\rho_m+2\rho_r) +
\frac{\lambda}{6}
\frac{x^n}{1+x^n}
-
\frac{\lambda n}{4}
\frac{x^n}{(1+x^n)^2}.
\label{fRT18}
\end{align}
Thus, we obtain the two modified Friedmann equations \eqref{fRT16} and \eqref{fRT18}. In addition, for convenience in subsequent calculations, since $ \dot{H}=\dfrac{\ddot{a}}{a}-\dfrac{\dot{a}^2}{a^2}=A-H^2 $, we also have
\begin{equation}
\dot H
=
-\frac{k\rho_m}{2}
-\frac{2k\rho_r}{3}
-\frac{\lambda n}{4}
\frac{x^n}{(1+x^n)^2}.
\label{fRT19}
\end{equation}

As demonstrated in Ref.~\cite{VanKy:2026mdt},  for the homogeneous cosmological fluids considered here, the local conservation law
\begin{align}
\nabla_\mu T^{\mu\nu} =0 \label{nablaT}
\end{align}
is always satisfied for any function $ f(R, T) $. Assuming that dust and radiation are two components that do not exchange energy directly, using the separate conservation equations, from \eqref{nablaT} we obtain
\begin{equation}
\dot\rho_m+3H\rho_m=0, \label{fRT20}
\end{equation}
and
\begin{equation}
\dot\rho_r+4H\rho_r=0.   \label{fRT21}
\end{equation}
To check the consistency, differentiating Eq.~\eqref{fRT16} and using Eq.~\eqref{fRT19}, we obtain
\begin{align}
0={}&\left(k+\frac{\lambda}{2T_0}\Phi'(x)\right)
(\dot\rho_m+3H\rho_m) +k(\dot\rho_r+4H\rho_r).
\end{align}
The two separate conservation laws identically satisfy this relation. Normalizing the scale factor $ a(t) $ of the Universe today as
\begin{equation}
a_0=1,
\end{equation}
it is easy to see that the solutions of \eqref{fRT20} and \eqref{fRT21} are, respectively,
\begin{equation}
\rho_m=\rho_{m0}a^{-3}, \label{fRT22}
\end{equation}
\begin{equation}
\rho_r=\rho_{r0}a^{-4}.
\end{equation}

According to \eqref{fRT13}, $T=\rho_m$, and hence
\begin{equation}
x=a^{-3}.
\label{fRT23}
\end{equation}

Defining the density parameters:
\begin{equation}
\Omega_{m0}
=
\frac{k\rho_{m0}}{3H_0^2}, \label{fRT24}
\end{equation}
\begin{equation}
\Omega_{r0}
=
\frac{k\rho_{r0}}{3H_0^2}
\end{equation}
with $ H_0 $ being the present-day Hubble constant, the contribution of the modified gravity term (the term containing $ \lambda $) is
\begin{equation}
\Omega_{\Phi0}
=
1-\Omega_{m0}-\Omega_{r0}. \label{fRT25}
\end{equation}
At the present time, according to \eqref{fRT16},
\begin{equation}
3H_0^2
=
k(\rho_{m0}+\rho_{r0})
+\frac{\lambda}{4}.
\end{equation}
It follows that
\begin{equation}
\lambda
=
12H_0^2\Omega_{\Phi0}.
\label{fRT26}
\end{equation}
Defining
\begin{equation}
E(a)=\frac{H(a)}{H_0},
\end{equation}
and using \eqref{fRT23}, we have
\begin{equation}
E^2(a)=\frac{H^2(a)}{H^2_0}
=
\Omega_{m0}a^{-3}
+
\Omega_{r0}a^{-4}
+
\frac{2\Omega_{\Phi0}}
{1+a^{3n}}.
\label{fRT27}
\end{equation}
This is the exact solution describing the expansion history of the FLRW Universe. We see that the right-hand side of Eq.~\eqref{fRT27} cannot vanish during the expansion, $H(a)\neq 0$ and $\dot{a}\neq 0$, that is, the Universe will expand forever without turning around, $\dot{a} > 0$. However, although the acceleration $\ddot{a}$ of the Universe is currently positive (the Universe is undergoing accelerated expansion), whether the acceleration gradually decreases and eventually changes sign in the future remains to be investigated. It should be emphasized that even if the acceleration changes sign in the future, the Universe will still continue to expand forever, as discussed above.

Since $ H(a)=\dot{a}/a $, from Eq. \eqref{fRT27} we obtain the solution for cosmic time expressed as
\begin{equation}
t-t_0
=
\frac{1}{H_0}
\int_1^a
\frac{d\tilde a}
{\tilde a\sqrt{E^2(\tilde a)}}.
\label{fRT28}
\end{equation}
Here, $ t_0 $ is the present age of the Universe with $ a_0=1 $. In general, this integral cannot be expressed
in terms of elementary functions. However, it is an exact solution in the form of a one-dimensional integral.

The deceleration parameter is defined as
\begin{equation}
q=-\frac{\ddot a}{aH^2}=-\left(1+\frac{\dot{H}}{H^2} \right)=-\frac{A}{H^2} . \label{fRT29}
\end{equation}
The Universe expands when $ \dot{a} >0 $; the Universe undergoes accelerated expansion when $ \ddot{a} >0 $, that is, $ q <0 $; the Universe undergoes decelerated expansion when $ \ddot{a} <0 $, that is, $ q >0 $. From the definition \eqref{fRT29}, it is easy to see that
\begin{equation}
q(a)
=
-1-\frac{a}{2E^2(a)}
\frac{d E^2(a)}{d a}.
\end{equation}
Using Eq. \eqref{fRT27}, we obtain the deceleration parameter
\begin{equation}
q(a)=
\frac{
\frac{\Omega_{m0}}{2a^3}
+\frac{\Omega_{r0}}{a^4}
+\Omega_{\Phi0}
\frac{(3n-2)a^{3n}-2}{(1+a^{3n})^2}
}{
\frac{\Omega_{m0}}{a^3}
+\frac{\Omega_{r0}}{a^4}
+\frac{2\Omega_{\Phi0}}{1+a^{3n}}
}.
\label{fRT30}
\end{equation}
Note that the denominator of \eqref{fRT30} is $ E^2(a) $, and since $ H^2(a)=H_0^2 E^2(a) $, combining \eqref{fRT30} with \eqref{fRT29}, we also obtain the expression that will be used later
\begin{equation}
\frac{A}{H_0^2}=\frac{\ddot{a}}{aH_0^2}
=
-\frac{\Omega_{m0}}{2a^3}
-\frac{\Omega_{r0}}{a^4}
-\Omega_{\Phi0}
\frac{(3n-2)a^{3n}-2}{(1+a^{3n})^2}. \label{fRT31}
\end{equation}
The Lagrangian \eqref{fRT1} initially proposed contains three constants $ T_0 $, $ \lambda $, and $ n $. From the exact solutions \eqref{fRT31} and \eqref{fRT27}, we see that the dependence on the constant $ T_0 $ disappears through the relations \eqref{fRT22}--\eqref{fRT23}. The dependence on the constant $ \lambda $ is determined through Eq. \eqref{fRT26}. If we choose the density parameters $\Omega_{m0}$ and $\Omega_{r0}$ from observational measurements, then $ \Omega_{\Phi0} $ can be calculated from Eq.~\eqref{fRT25}. Therefore, the model has only one remaining free constant $ n $. In addition, the model contains the constant $ H_0 $, which appears when solving the cosmological differential equations.

\section{Condition for the present accelerated expansion of the Universe}
Using \eqref{fRT25} and \eqref{fRT30}, we obtain (note that at the present time $a=a_0=1$)
\begin{equation}
q_0=
\frac{1}{2}\Omega_{m0}
+\Omega_{r0}
+\left(\frac{3n}{4}-1\right)\Omega_{\Phi0},
\end{equation}
or
\begin{equation}
q_0
=
-1
+\frac32\Omega_{m0}
+2\Omega_{r0}
+\frac{3n}{4}\Omega_{\Phi0}.
\label{fRT32}
\end{equation}
The condition for the present accelerated expansion of the Universe is
\begin{equation}
q_0<0.
\end{equation}
It follows that
\begin{equation}
0<n<n_{\rm crit},\qquad n_{\rm crit}=\frac{4(1-3\Omega_{m0}/2-2\Omega_{r0})}{3\Omega_{\Phi0}}.
\label{fRT33}
\end{equation}
Thus, there exists a range of parameter values in the model that allows the Universe to undergo accelerated expansion at the present time. For example, if we choose the set of parameters $ \Omega_{m0}=0.315 $, $ \Omega_{r0}=9\times10^{-5} $, then from \eqref{fRT25} we obtain $ \Omega_{\Phi0}=0.68491 $. In this case, $ n_{\rm crit}= 1.0265485$ (this is only an example).

\section{Diminishing dark energy \label{fRT34}}

Let us write the Friedmann equation \eqref{fRT16} in the form:
\begin{equation}
3H^2
=
k(\rho_m+\rho_r+\rho_{DE}).
\end{equation}
Here, we have defined
\begin{equation}
\rho_{DE}
=
\frac{\lambda}{2k}
\frac{x^n}{1+x^n}.
\label{fRT35}
\end{equation}

In addition, from Eq.~\eqref{fRT8}, we see that
\begin{equation}
T^{DE}_{\mu\nu}
=
\frac{\lambda}{2k}\Phi(x)g_{\mu\nu}
-
\frac{\lambda}{kT_0}\Phi'(x)
(T_{\mu\nu}+\Theta_{\mu\nu}).
\label{fRT36}
\end{equation}
Since $ \rho=T^0_{~0} $ and $ P=-T^1_{~1} $, we again obtain the dark energy density given by \eqref{fRT35}, and the dark energy pressure is
\begin{equation}
P_{DE}
=
\frac{\lambda}{2k}
\left[
\frac{nx^n}{(1+x^n)^2}
-
\frac{x^n}{1+x^n}
\right].
\label{fRT37}
\end{equation}
Therefore, the equation-of-state parameter of dark energy is
\begin{equation}
w_{DE}
=
\frac{P_{DE}}{\rho_{DE}}.
\end{equation}
It follows that
\begin{equation}
w_{DE}(x)
=
-1+\frac{n}{1+x^n}.
\label{fRT38}
\end{equation}
At the present time:
\begin{equation}
w_{DE,0}
=
-1+\frac n2.
\label{fRT39}
\end{equation}
In the distant-past limit:
\begin{equation}
\lim_{x\to\infty}w_{DE}(x)=-1.
\end{equation}
In the distant-future limit:
\begin{equation}
\lim_{x\to0}w_{DE}(x)=n-1.
\end{equation}
Equation \eqref{fRT38} shows that as the Universe expands, $ a $ increases and $ x $ decreases, so that $ w_{DE}(x) $ gradually increases. This describes the weakening of dark energy throughout the expansion of the Universe. In addition, this can also be seen as follows. From Eq.~\eqref{fRT35}, we have
\begin{equation}
\dot\rho_{DE}
=
\frac{\lambda}{2k}
\Phi'(x)\dot x.
\end{equation}
Since $ x=a^{-3} $, we have $ \dot x=-3Hx $. It follows that
\begin{equation}
\dot\rho_{DE}
=
-\frac{3\lambda n}{2k}
H\frac{x^n}{(1+x^n)^2}.
\label{fRT40}
\end{equation}
With
\begin{equation}
\lambda>0,\qquad n>0,\qquad H>0,
\end{equation}
we have
\begin{equation}
\dot\rho_{DE}<0.
\end{equation}
Therefore, throughout the entire period
of expansion, the effective dark energy density
decreases monotonically. As $ a\to\infty $, we have $ x\to0 $, and hence $ \rho_{DE}\to0 $. The model therefore does not lead to
a constant positive dark energy density
in the distant future.

\section{Future evolution of the Universe \label{fRT41}}
As discussed below Eq.~\eqref{fRT27}, the Universe will expand forever. We now consider possible scenarios for the acceleration $\ddot{a}$ of the Universe. First, from \eqref{fRT30}, for $ 0< n < 1 $ we have
\begin{equation}
q_{\infty}=\lim_{a\rightarrow\infty}q(a)
=\frac{3n}{2}-1.
\label{fRT42}
\end{equation}

In the distant-future limit, $a\gg1$,
\begin{equation}
\frac{2\Omega_{\Phi0}}{1+a^{3n}}
\simeq
2\Omega_{\Phi0}a^{-3n}.
\end{equation}

The Friedmann equation \eqref{fRT27} becomes (note that the radiation term is now neglected)
\begin{equation}
E^2(a)
\simeq
\Omega_{m0}a^{-3}
+
2\Omega_{\Phi0}a^{-3n},
\end{equation}
or equivalently, since $ H(a)=H_0 E(a) $,
\begin{equation}
H^2(a)\simeq
H_0^2\left[\Omega_{m0}a^{-3} + 2\Omega_{\Phi0}a^{-3n} \right]. \label{fRT43}
\end{equation}
Similarly, in the distant future, Eq. \eqref{fRT31} becomes
\begin{equation}
\frac{A}{H_0^2}=\frac{\ddot{a}}{aH_0^2}
=
-\frac{\Omega_{m0}}{2}a^{-3}
-\Omega_{\Phi0}(3n-2)a^{-3n}. \label{fRT44}
\end{equation}
We consider the following two cases:

\subsection{The case $0<n<2/3$}
In this case, Eq.~\eqref{fRT43} becomes
\begin{equation}
H^2
\simeq
2H_0^2\Omega_{\Phi0}a^{-3n}, \label{fRT45}
\end{equation}
and Eq.~\eqref{fRT44} becomes
\begin{equation}
\frac{\ddot a}{aH_0^2}
\simeq
\Omega_{\Phi0}(2-3n)a^{-3n}.
\end{equation}
Since
\begin{equation}
2-3n>0,
\end{equation}
we have
\begin{equation}
\ddot a>0.
\end{equation}
Of course, this can also be seen using \eqref{fRT42}. The Universe continues to undergo accelerated expansion in
the distant future. However, $ H\to 0,$ $\frac{\ddot a}{a}\to0. $ Therefore, the relative acceleration gradually weakens
over time.

Integrating Eq. \eqref{fRT45}, we obtain
the asymptotic solution
\begin{equation}
a(t)\propto t^{2/(3n)}.
\label{fRT46}
\end{equation}
It should be emphasized that the distant-future solution \eqref{fRT46} is always valid for $ 0 < n < 1 $. This can easily be seen from Eq. \eqref{fRT43}, since for very large $ a $, the term $ a^{-3} $ can be neglected compared with the term $ a^{-3n} $.

\subsection{The case $n\geqslant 2/3$}
In this case, from Eq.~\eqref{fRT44}, we see that $ \ddot{a} < 0 $ in the distant future, and the Universe undergoes decelerated expansion in the sufficiently distant future. That is, the Universe undergoes a transition from accelerated expansion at the present time to decelerated expansion in the future. For the Universe to undergo accelerated expansion at the present time
but decelerated expansion in the distant future, we require (see \eqref{fRT33})
\begin{equation}
\frac23\leq n<n_{\rm crit}.
\label{fRT47}
\end{equation}
The transition time is determined
by the condition
\begin{equation}
\ddot a=0.
\end{equation}
That is, Eq. \eqref{fRT31} becomes
\begin{align}
-\frac{\Omega_{m0}}{2a^3}
-\frac{\Omega_{r0}}{a^4}
-\Omega_{\Phi0}
\frac{(3n-2)a^{3n}-2}{(1+a^{3n})^2} =0
\label{fRT48}
\end{align}
Equation \eqref{fRT48} is exact and can be solved numerically
to determine the scale factor $ a $ at the transition times, either from decelerated expansion to accelerated expansion (which occurred in the past) or from accelerated expansion to decelerated expansion (which will occur in the future).

\section{Absence of turnaround and bounce points}

A turnaround point of the Universe requires
\begin{equation}
H=0,
\end{equation}
or equivalently,
\begin{equation}
E^2(a)=0.
\end{equation}

However,
\begin{equation}
E^2(a)
=
\Omega_{m0}a^{-3}
+
\Omega_{r0}a^{-4}
+
\frac{2\Omega_{\Phi0}}{1+a^{3n}},
\end{equation}
with
\begin{equation}
a>0,\qquad n>0,
\end{equation}
and
\begin{equation}
\Omega_{m0}>0,\quad
\Omega_{r0}>0,\quad
\Omega_{\Phi0}>0,
\end{equation}
and hence,
\begin{equation}
E^2(a)>0
\qquad
\forall a>0.
\label{fRT49}
\end{equation}
Therefore, there is no solution $H(a)=0$ at a finite scale factor. The model does not give rise to a turnaround point
in the future. In addition, from Eq.~\eqref{fRT19}, we have
\begin{equation}
\dot H<0.
\end{equation}
Therefore, the Hubble parameter decreases monotonically. An initially expanding solution with $H>0$ cannot evolve into a contracting branch at a finite time.\\

A bounce point (instead of a singularity in the inflationary epoch) requires the simultaneous satisfaction of the conditions
\begin{equation}
H=0,
\end{equation}
and
\begin{equation}
\dot H>0.
\end{equation}
However, as mentioned above, Eq.~\eqref{fRT19} gives $\dot H<0$. Thus, the bounce condition cannot be satisfied, and the model has no bounce point.

\section{Numerical calculations}
The redshift is defined as $ z=a_0/a - 1 $. With the normalization of the present-day scale factor $ a_0=1 $, we obtain
\begin{align}
z=\frac{1}{a}-1, \label{fRT50}
\end{align}
and the exact solutions \eqref{fRT30} and \eqref{fRT27} become
{\small
\begin{equation}
H(z)=H_0\sqrt{(z+1)^{3}\Omega_{m0}
+
(z+1)^{4}\Omega_{r0}
+
\frac{2\Omega_{\Phi0}}
{1+(z+1)^{-3n}}} \label{fRT51}
\end{equation}
}
and
{\scriptsize
\begin{align}
&q(z)= \nonumber\\
&\frac{
\displaystyle
\frac{\Omega_{m0}}{2}(1+z)^{3-3n}+(z+1)^{4-3n}\Omega_{r0}
+\Omega_{\Phi0}
\frac{3n-2-2(1+z)^{3n}}
{\left[1+(1+z)^{3n}\right]^2}
}{
\displaystyle
\Omega_{m0}(1+z)^{3-3n}+(z+1)^{4-3n}\Omega_{r0}
+\frac{2\Omega_{\Phi0}}{1+(1+z)^{3n}}
}.
\label{fRT52}
\end{align}
}

 For the numerical calculations, we adopt the following observationally motivated values of the Hubble parameter: at the present time, at $ z=0 $, Refs. \cite{Riess:2021jrx, Breuval:2024lsv, Li:2025ife}
\begin{align}
H_0 = 73 ~km/s/Mpc \label{fRT53}
\end{align}
 and at $z\simeq0.43$, we adopt the combined cosmic chronometer measurement obtained using the M11 stellar population synthesis models in Ref.~\cite{Moresco:2016mzx} (at $z=0.4293$),
\begin{align}
H(0.43) = 91.8 \pm 5.3 ~km/s/Mpc. \label{fRT54}
\end{align}
 The same reference also reports $H(0.4293)=85.7\pm5.2~\mathrm{km\,s^{-1}\,Mpc^{-1}}$ using the BC03 models. Our two illustrative scenarios are calibrated to the M11 result; their parameter range is therefore conditional on this choice.
Thus, the range of values under consideration is
\begin{equation}
86.5\leq H(0.43)\leq 97.1
\quad \mathrm{km/s/Mpc}.
\end{equation}
As mentioned above, this modified gravity model gives significant corrections to the $ \Lambda $CDM model only at late times. In this section, we consider the late Universe, where the very small contribution from radiation can be neglected, $ \Omega_{r0}=0 $. Then, from Eq.~\eqref{fRT25}, $\Omega_{\Phi0} = 1-\Omega_{m0}$, and hence from \eqref{fRT51} we obtain the dependence of $ n $ on $ \Omega_{m0} $. That is, there are different scenarios of cosmic evolution. Taking $ \Omega_{r0}=0 $, from \eqref{fRT51} we have
\begin{equation}
n=\frac{1}{3\ln(1+z)}
\ln\left[
\frac{D(z)}
{2(1-\Omega_{m0})-D(z)}
\right],
\label{fRT55}
\end{equation}
where $D(z)=\frac{H^2(z)}{H_0^2}-\Omega_{m0}(1+z)^3.$
And according to \eqref{fRT33},
\begin{equation}
n_{\mathrm{crit}}=
\frac{4-6\Omega_{m0}}{3(1-\Omega_{m0})}.
\label{fRT56}
\end{equation}
To choose the value of $\Omega_{m0}$, we use
the present-day physical matter density
in the Planck $\Lambda$CDM model as a
reference value. Specifically, we assume
\begin{equation}
\rho_{m0}=\rho_{m0}^{\Lambda\mathrm{CDM}}.
\label{fRT57}
\end{equation}
According to the definition \eqref{fRT24}, this is equivalent to
\begin{equation}
H_0^2\Omega_{m0}
=
\left(H_0^{\Lambda\mathrm{CDM}}\right)^2
\Omega_{m0}^{\Lambda\mathrm{CDM}}. \label{fRT58}
\end{equation}
Using the values inferred from Planck data \cite{Planck:2018vyg} within the $ \Lambda $CDM model,
\begin{equation}
H_0^{\Lambda\mathrm{CDM}}
=67.4~\mathrm{km/s/Mpc},
\qquad
\Omega_{m0}^{\Lambda\mathrm{CDM}}=0.315,
\end{equation}
and the value $H_0=73~\mathrm{km/s/Mpc}$ chosen as mentioned above, we obtain
\begin{equation}
\Omega_{m0}
=0.315\left(\frac{67.4}{73}\right)^2
=0.26852494,
\label{fRT59}
\end{equation}
and hence
\begin{equation}
\Omega_{\Phi0}=1- \Omega_{m0}=0.73147506.
\label{fRT60}
\end{equation}
Thus, the choice \eqref{fRT59}--\eqref{fRT60} is used for both scenarios of this model (for all values of $ n $). It should be emphasized that Eq. \eqref{fRT57} is an assumption
used to choose the set of parameters for numerical calculations,
rather than a necessary consequence of the gravity model
under consideration.

Substituting the above values into Eq. (\ref{fRT56}), we obtain
\begin{equation}
n_{\mathrm{crit}}=1.08859960.
\end{equation}
Using Eq. (\ref{fRT55}) and \eqref{fRT54}, we obtain
\begin{equation}
n=0.16528256^{+0.50586732}_{-0.45459196}.
\label{fRT61}
\end{equation}
Since the model is constructed with the condition $n>0$, from \eqref{fRT61},
the parameter range consistent with the range of observational values
under consideration is
\begin{equation}
0<n\leq 0.67114989.
\label{fRT62}
\end{equation}
In particular, we note that $0.67114989>\frac{2}{3}.$ Therefore, within the observational uncertainty of the
Hubble parameter at $z=0.43$, both scenarios of the future evolution
of the Universe analyzed in Section \ref{fRT41} are possible.\\

\subsection{\textbf{Two scenarios of cosmic evolution}}

As analyzed in Section \ref{fRT41}, depending on the value
of the exponent $n$, the Universe may continue to undergo accelerated expansion
or undergo a transition to decelerated expansion in the future.
In both cases, the Universe continues to expand forever
and the effective dark energy density decreases to zero. To illustrate these two possibilities, we consider two sets of
parameters corresponding to the central value and the upper limit
of the measurement \eqref{fRT61}.

\subsubsection{Scenario I: The Universe continues to undergo accelerated expansion
in the future.}

Using the central value $ H(0.43)=91.8~\mathrm{km/s/Mpc} $ from Eq. \eqref{fRT61}, we obtain
\begin{equation}
n_{\mathrm{I}}=0.16528256.
\end{equation}
In this case,
\begin{equation}
0<n_{\mathrm{I}}<\frac{2}{3}<n_{\mathrm{crit}}.
\end{equation}
The Universe undergoes accelerated expansion forever in the future. The deceleration parameter at the present time, calculated using
Eq. \eqref{fRT32}, is
\begin{equation}
q_{0,\mathrm{I}}=-0.50653754.
\end{equation}
The negative value of $q_{0,\mathrm{I}}$ shows that the Universe
is undergoing accelerated expansion today. In the distant-future limit, from \eqref{fRT42}, we have
\begin{equation}
q_{\infty,\mathrm{I}}=-0.75207616.
\end{equation}
Thus, the Universe continues to undergo accelerated expansion
in the distant future, although the effective dark energy density
decreases to zero. For scenario I, the distant-future asymptotic solution \eqref{fRT46} takes the form
\begin{equation}
a_{\mathrm{I}}(t)\propto t^{4.03349666}. \label{fRT63}
\end{equation}

\subsubsection{Scenario II: The Universe undergoes a transition from accelerated expansion
to decelerated expansion in the future.}

Using the upper limit of the measurement \eqref{fRT54}, $H(0.43)=91.8+5.3=97.1~\mathrm{km/s/Mpc},$ from Eq. (\ref{fRT61}) we obtain
\begin{equation}
n_{\mathrm{II}}=0.67114989.
\end{equation}
In this case,
\begin{equation}
\frac{2}{3}<n_{\mathrm{II}}<n_{\mathrm{crit}}.
\end{equation}
This is precisely the condition \eqref{fRT47} for the Universe to undergo
accelerated expansion at the present time but
decelerated expansion in the distant future. From Eq. \eqref{fRT32}, we obtain
\begin{equation}
q_{0,\mathrm{II}}=-0.22901554.
\end{equation}
On the other hand, from Eq. (\ref{fRT42}), we have
\begin{equation}
q_{\infty,\mathrm{II}}=0.00672483>0.
\end{equation}
Thus, the deceleration parameter changes from a negative value
at the present time to a positive value in
the distant future. This means that the acceleration
$\ddot a$ of the Universe will change sign from positive to negative
at some time in the future.

Since $n_{\mathrm{II}}<1$, the dark energy component still dominates the expansion of the Universe in
the distant-future limit. Therefore, Eq. (\ref{fRT46})
remains applicable, and we obtain the distant-future asymptotic solution
\begin{equation}
a_{\mathrm{II}}(t)\propto t^{0.99332009}.
\end{equation}
Although the Universe undergoes decelerated expansion in the distant future, it should be emphasized
that the change in the sign of the acceleration $\ddot a$ does not lead to
a change in the sign of the expansion velocity $\dot a$.
The Universe continues to expand forever, as discussed in the previous sections.

\begin{figure}[htbp]
\centering
\caption{\textit{Evolution of the scale factor $a(t)$ as a function of cosmic time $t-t_0$ for Scenario I ($n=0.16528256$), Scenario II ($n=0.67114989$), and the reference $\Lambda$CDM model. Both scenarios adopt $\Omega_{m0}=0.26852494$ and $H_0=73~\mathrm{km\,s^{-1}\,Mpc^{-1}}$, whereas the reference $\Lambda$CDM model adopts $\Omega_{m0}=0.315$ and $H_0=67.4~\mathrm{km\,s^{-1}\,Mpc^{-1}}$. The radiation contribution is neglected. The scale factor is plotted on a logarithmic scale. The vertical dotted line at $t-t_0=0$ represents the present epoch, at which all three models satisfy $a(t_0)=1$. The marked points correspond to the transitions between accelerated and decelerated expansion. In particular, Scenario II predicts a future transition from accelerated to decelerated expansion at $t-t_0=66.30~\mathrm{Gyr}$ and $a=6.7780$. Nevertheless, the scale factor increases monotonically in all three models.}}
\includegraphics[width=0.495\textwidth]{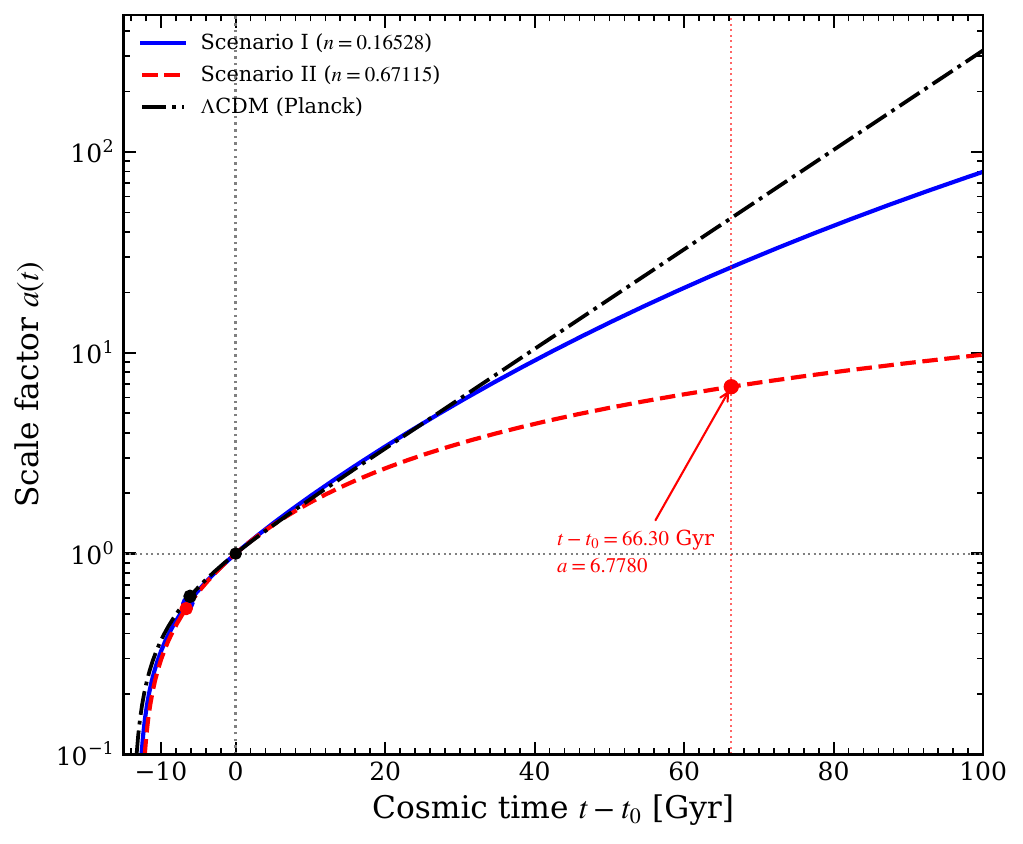}
\label{fig:a_t}
\end{figure}

\begin{figure}[htbp]
\centering
\caption{\textit{Evolution of the deceleration parameter $q(t)$ as a function of cosmic time $t-t_0$ for Scenario I, Scenario II, and the reference $\Lambda$CDM model.
Scenario I adopts $n=0.16528256$, and Scenario II adopts $n=0.67114989$. Both scenarios adopt $\Omega_{m0}=0.26852494$ and $H_0=73\,\mathrm{km\,s^{-1}\,Mpc^{-1}}$. The reference $\Lambda$CDM model adopts $\Omega_{m0}=0.315$ and $H_0=67.4\,\mathrm{km\,s^{-1}\,Mpc^{-1}}$. The radiation contribution is neglected.
The horizontal dashed line at $q=0$ separates the accelerating and decelerating phases.
The vertical dotted line at $t-t_0=0$ represents the present epoch.
The marked points indicate the transitions between decelerated and accelerated expansion.
The past transitions occur at
$t_{\mathrm{I}}-t_{0, \mathrm{I}}=-6.3994\,\mathrm{Gyr}$ for Scenario I,
$t_{\mathrm{II}}-t_{0, \mathrm{II}}=-6.6150\,\mathrm{Gyr}$ for Scenario II,
and
$t_{\Lambda\mathrm{CDM}}-t_{0, \Lambda\mathrm{CDM}} =-6.1015\,\mathrm{Gyr}$ for the reference $\Lambda$CDM model.
Scenario II predicts a future transition from accelerated to decelerated expansion at
$t_{\mathrm{II}}-t_{0, \mathrm{II}}=66.3012\,\mathrm{Gyr}$. Here, the present age of the Universe, $t_0$, is determined
from the solution \eqref{fRT65} by setting $t=0$ and
the integration limit $a=0$. The resulting values are
$t_{0,\mathrm{I}}=13.135933\,\mathrm{Gyr}$,
$t_{0,\mathrm{II}}=12.705132\,\mathrm{Gyr}$, and
$t_{0,\Lambda\mathrm{CDM}}=13.796235\,\mathrm{Gyr}$
for Scenario I, Scenario II, and the reference
$\Lambda$CDM model, respectively.
The asymptotic future limits are
$q_\infty=-0.752076$ for Scenario I,
$q_\infty=0.006725$ for Scenario II,
and $q_\infty=-1$ for the reference $\Lambda$CDM model.
The inset highlights the past and present evolution of the three models.}}
\includegraphics[width=0.495\textwidth]
{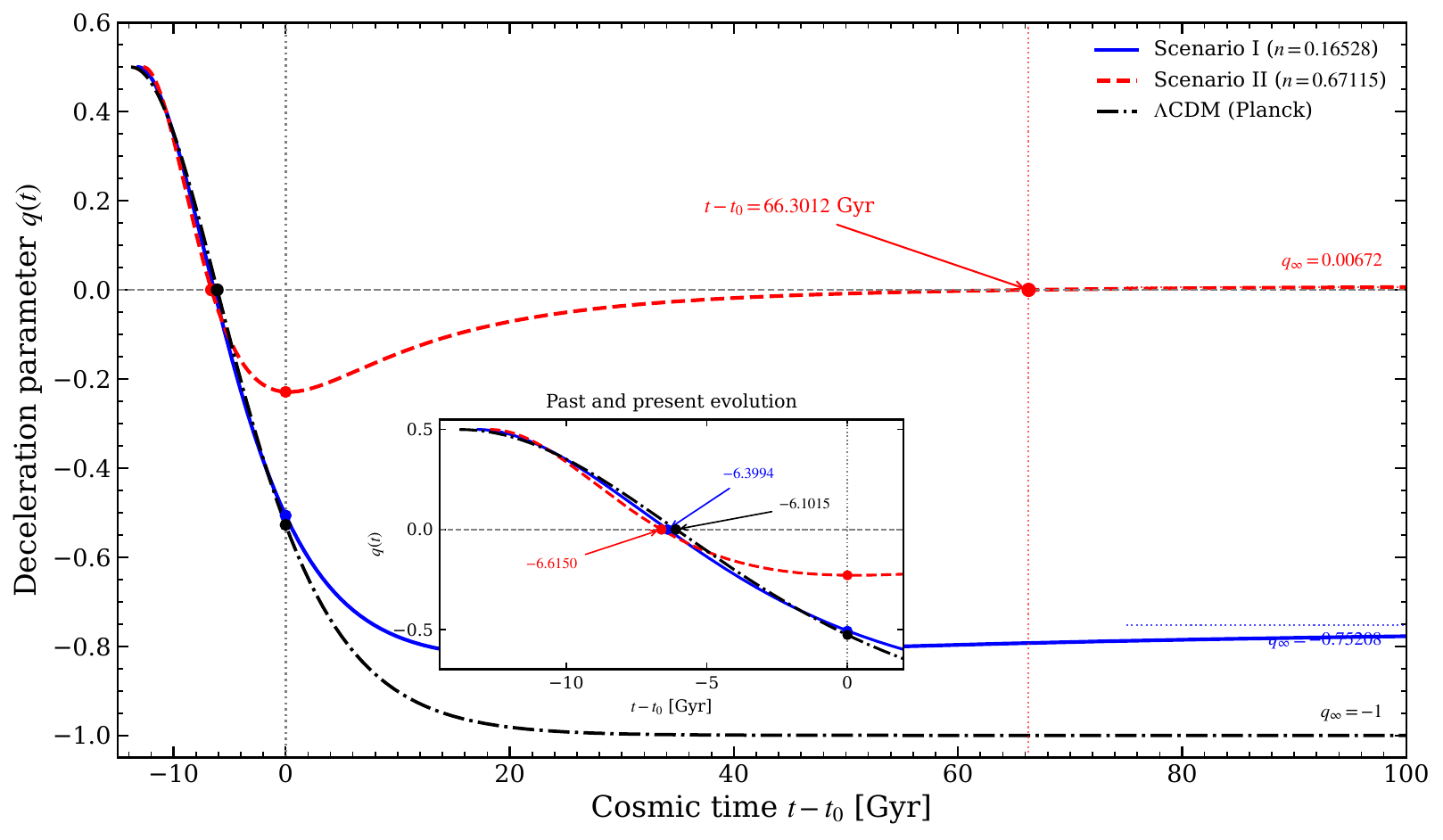}
\label{fig:qt}
\end{figure}

\subsection{\textbf{Evolution of the deceleration parameter $q$ and the Hubble parameter $H$ in the cosmological scenarios}}
To determine the transition times between the phases of
decelerated and accelerated expansion, we
numerically solve Eq. \eqref{fRT30}, $ q(a)=0 $ (neglecting
the radiation contribution):
\begin{equation}
\frac{\Omega_{m0}}{2a^3}
+\Omega_{\Phi0}
\frac{(3n-2)a^{3n}-2}{(1+a^{3n})^2}
=0.
\label{fRT64}
\end{equation}
Let $a_-$ denote the solution of Eq. (\ref{fRT64})
in the range $0<a<1$, corresponding to the time at which the Universe
underwent a transition from decelerated expansion to accelerated expansion
in the past. Similarly, if a solution $a_+>1$ exists, this solution
corresponds to the time at which the Universe undergoes a transition from
accelerated expansion to decelerated expansion in the future.

For Scenario I, we obtain one solution
in the past:
\begin{equation}
a_{-,\mathrm{I}}=0.56471360.
\end{equation}
The corresponding redshift is
\begin{equation}
z_{-,\mathrm{I}}
=\frac{1}{a_{-,\mathrm{I}}}-1
=0.77080912.
\end{equation}
In this scenario, there is no solution
$a_{+,\mathrm{I}}>1$.

For Scenario II, we obtain two solutions:
\begin{equation}
a_{-,\mathrm{II}}=0.53238222,
\end{equation}
and
\begin{equation}
a_{+,\mathrm{II}}=6.77802536.
\end{equation}
The corresponding redshifts are
\begin{equation}
z_{-,\mathrm{II}}=0.87834973,
\end{equation}
and
\begin{equation}
z_{+,\mathrm{II}}=-0.85246441.
\end{equation}
To determine the times corresponding to the values
of the scale factor $a$, we use the integral
solution \eqref{fRT28}:
\begin{equation}
t-t_0=\frac{1}{H_0}
\int_1^a
\frac{d\widetilde a}
{\widetilde a
\sqrt{
\Omega_{m0}\widetilde a^{-3}
+\displaystyle\frac{2\Omega_{\Phi0}}
{1+\widetilde a^{3n}}
}}.
\label{fRT65}
\end{equation}
From Eq. \eqref{fRT65}, the evolution of the scale factor $a(t)$ as a function of the time difference $ t - t_0 $ is shown in Fig. \ref{fig:a_t}. Similarly, the deceleration parameter $ q(t) $ calculated using Eq. \eqref{fRT30} is presented in Fig.~\ref{fig:qt} and Table~\ref{fRT66}. More detailed explanations are given in the caption of Fig.~\ref{fig:qt}, where the age of the Universe at different stages of its evolution is also specified.

In the numerical calculations presented in this section, we neglect the radiation contribution because, as discussed above, the proposed model introduces significant corrections to the cosmological evolution only at late times. For the reference $\Lambda$CDM model, the transition from the radiation-dominated era to the matter-dominated era occurs at $a_{\rm eq}\simeq2.92\times10^{-4}$, corresponding to $t-t_0\simeq-13.79~\mathrm{Gyr}$. The figures and tables presented in this section describe the evolution of the Universe well after this transition, when the radiation contribution is already very small. Therefore, neglecting radiation is a reasonable approximation for these calculations.

\begin{table*}[htbp]
\centering
\caption{\textit{Evolution of the deceleration parameter $q(t)$ as a function of cosmic time $t-t_0$.
Scenario I adopts $n=0.16528256$, and Scenario II adopts $n=0.67114989$. Both scenarios adopt $\Omega_{m0}=0.26852494$ and $H_0=73\,\mathrm{km\,s^{-1}\,Mpc^{-1}}$. The reference $\Lambda$CDM model adopts $\Omega_{m0}=0.315$ and $H_0=67.4\,\mathrm{km\,s^{-1}\,Mpc^{-1}}$. The radiation contribution is neglected.
A dash indicates that the corresponding time precedes the Big Bang in the given model.}}
\label{fRT66}
\begin{tabular}{rrrr|rrrr}
\hline\hline
$t-t_0$ [Gyr] & $q_{\rm I}$ & $q_{\rm II}$ & $q_{\Lambda{\rm CDM}}$ & $t-t_0$ [Gyr] & $q_{\rm I}$ & $q_{\rm II}$ & $q_{\Lambda{\rm CDM}}$ \\
\hline
-14 & -- & -- & -- & 20 & -0.822115 & -0.071175 & -0.981660 \\
-13 & 0.499589 & -- & 0.493057 & 25 & -0.823612 & -0.050540 & -0.992178 \\
-12 & 0.476239 & 0.486704 & 0.465109 & 30 & -0.821187 & -0.036080 & -0.996671 \\
-11 & 0.423881 & 0.428126 & 0.417286 & 35 & -0.817236 & -0.025747 & -0.998584 \\
-10 & 0.349718 & 0.337705 & 0.352201 & 40 & -0.812822 & -0.018207 & -0.999398 \\
-9 & 0.260465 & 0.232824 & 0.273197 & 45 & -0.808417 & -0.012592 & -0.999744 \\
-8 & 0.162353 & 0.127932 & 0.184008 & 50 & -0.804226 & -0.008335 & -0.999891 \\
-7 & 0.060789 & 0.032795 & 0.088417 & 55 & -0.800330 & -0.005054 & -0.999954 \\
-6 & -0.039862 & -0.047374 & -0.010032 & 60 & -0.796749 & -0.002489 & -0.999980 \\
-5 & -0.136350 & -0.110878 & -0.108238 & 65 & -0.793477 & -0.000458 & -0.999992 \\
-4 & -0.226463 & -0.158305 & -0.203668 & 70 & -0.790497 & 0.001168 & -0.999996 \\
-3 & -0.308890 & -0.191490 & -0.294396 & 75 & -0.787785 & 0.002484 & -0.999998 \\
-2 & -0.383031 & -0.212776 & -0.379083 & 80 & -0.785318 & 0.003556 & -0.999999 \\
-1 & -0.448815 & -0.224554 & -0.456912 & 85 & -0.783073 & 0.004438 & -1.000000 \\
0 & -0.506538 & -0.229016 & -0.527500 & 90 & -0.781027 & 0.005168 & -1.000000 \\
5 & -0.695760 & -0.196057 & -0.777721 & 95 & -0.779160 & 0.005775 & -1.000000 \\
10 & -0.778477 & -0.143118 & -0.901211 & 100 & -0.777455 & 0.006283 & -1.000000 \\
15 & -0.811239 & -0.100949 & -0.957198 &  & & &  \\
\hline\hline
\end{tabular}%
\end{table*}

\begin{figure}[htbp]
\centering
\caption{\textit{Evolution of the deceleration parameter
$q(z)$ as a function of redshift $z$ for
Scenario I ($n=0.16528256$),
Scenario II ($n=0.67114989$),
and the reference $\Lambda$CDM model.
Both scenarios adopt $\Omega_{m0}=0.26852494$
and $H_0=73\,\mathrm{km\,s^{-1}\,Mpc^{-1}}$,
whereas the reference $\Lambda$CDM model adopts
$\Omega_{m0}=0.315$
and $H_0=67.4\,\mathrm{km\,s^{-1}\,Mpc^{-1}}$.
The radiation contribution is neglected.
The horizontal dashed line at $q=0$ separates
the accelerating and decelerating phases.
The vertical dotted line at $z=0$ represents
the present epoch.
All transition redshifts are marked explicitly.
In particular, Scenario II predicts a future
transition from accelerated to decelerated expansion
at $z=-0.852464$.}}
\includegraphics[width=0.495\textwidth]{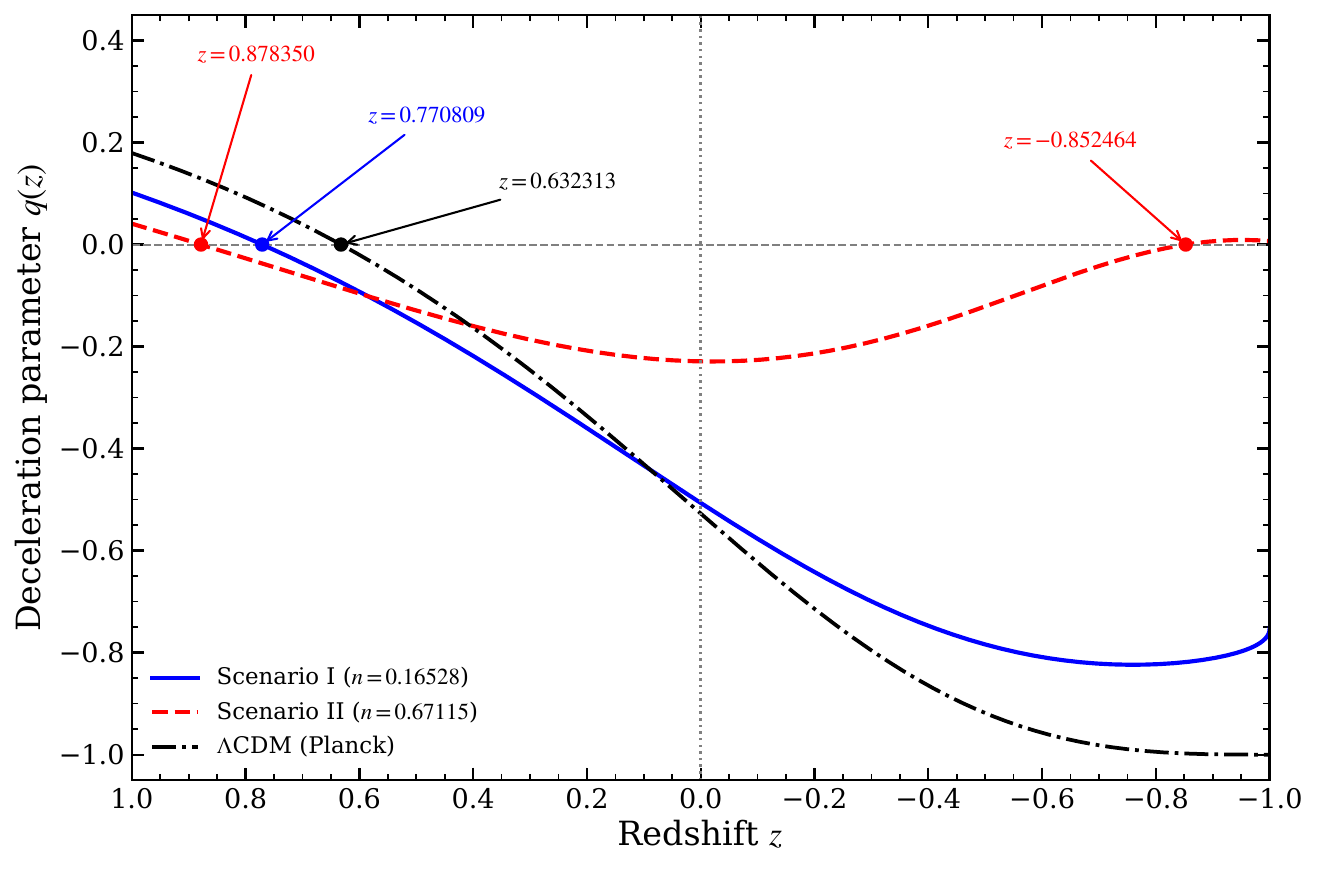}
\label{fig:qz}
\end{figure}

The evolution of the deceleration parameter $ q(z) $ as a function of redshift $ z $ for the cosmological scenarios, calculated using Eq. \eqref{fRT52}, is presented in Fig.~\ref{fig:qz} and Table~\ref{fRT67}. The values of $ z $ at the transition times between accelerated and decelerated expansion of the Universe are explicitly indicated in Fig.~\ref{fig:qz}.

\begin{table*}[htbp]
\centering
\caption{\textit{Comparison of the deceleration parameter
$q(z)$ for Scenario I, Scenario II, and the
reference $\Lambda$CDM model.
Both scenarios adopt $\Omega_{m0}=0.26852494$,
whereas $\Omega_{m0}=0.315$
is adopted for the reference $\Lambda$CDM model.
The values at $z=-1$ represent the
asymptotic future limits.}}
\label{fRT67}
\begin{tabular}{rrrr|rrrr}
\hline\hline
$z$ & $q_{\rm I}$ & $q_{\rm II}$ & $q_{\Lambda{\rm CDM}}$ & $z$ & $q_{\rm I}$ & $q_{\rm II}$ & $q_{\Lambda{\rm CDM}}$ \\
\hline
1.00 & 0.1019 & 0.0409 & 0.1794 & -0.05 & -0.5422 & -0.2288 & -0.5758 \\
0.95 & 0.0817 & 0.0243 & 0.1598 & -0.10 & -0.5769 & -0.2262 & -0.6234 \\
0.90 & 0.0604 & 0.0074 & 0.1389 & -0.15 & -0.6102 & -0.2210 & -0.6697 \\
0.85 & 0.0380 & -0.0097 & 0.1165 & -0.20 & -0.6420 & -0.2133 & -0.7141 \\
0.80 & 0.0143 & -0.0270 & 0.0926 & -0.25 & -0.6718 & -0.2032 & -0.7563 \\
0.75 & -0.0105 & -0.0444 & 0.0670 & -0.30 & -0.6995 & -0.1906 & -0.7956 \\
0.70 & -0.0365 & -0.0618 & 0.0398 & -0.35 & -0.7247 & -0.1759 & -0.8318 \\
0.65 & -0.0638 & -0.0791 & 0.0107 & -0.40 & -0.7473 & -0.1592 & -0.8645 \\
0.60 & -0.0923 & -0.0962 & -0.0202 & -0.45 & -0.7671 & -0.1409 & -0.8934 \\
0.55 & -0.1221 & -0.1130 & -0.0530 & -0.50 & -0.7839 & -0.1213 & -0.9185 \\
0.50 & -0.1530 & -0.1293 & -0.0878 & -0.55 & -0.7979 & -0.1011 & -0.9397 \\
0.45 & -0.1851 & -0.1449 & -0.1245 & -0.60 & -0.8088 & -0.0807 & -0.9571 \\
0.40 & -0.2183 & -0.1598 & -0.1632 & -0.65 & -0.8167 & -0.0608 & -0.9710 \\
0.35 & -0.2525 & -0.1737 & -0.2038 & -0.70 & -0.8216 & -0.0421 & -0.9816 \\
0.30 & -0.2876 & -0.1865 & -0.2462 & -0.75 & -0.8237 & -0.0254 & -0.9893 \\
0.25 & -0.3234 & -0.1980 & -0.2902 & -0.80 & -0.8228 & -0.0113 & -0.9945 \\
0.20 & -0.3598 & -0.2079 & -0.3358 & -0.85 & -0.8188 & -0.0004 & -0.9977 \\
0.15 & -0.3965 & -0.2162 & -0.3827 & -0.90 & -0.8111 & 0.0065 & -0.9993 \\
0.10 & -0.4334 & -0.2226 & -0.4305 & -0.95 & -0.7977 & 0.0090 & -0.9999 \\
0.05 & -0.4702 & -0.2269 & -0.4789 & -1.00 & -0.7521 & 0.0067 & -1.0000 \\
0.00 & -0.5065 & -0.2290 & -0.5275 &  & & &  \\
\hline\hline
\end{tabular}
\end{table*}


\begin{table*}[htbp]
\centering
\caption{\textit{Comparison of the Hubble parameter $H(z)$
for Scenario I, Scenario II, and the reference
$\Lambda$CDM model. All Hubble parameters are
in units of $\mathrm{km\,s^{-1}\,Mpc^{-1}}$.}}
\label{fRT69}
\begin{tabular}{rrrr|rrrr}
\hline\hline
$z$ & $H_{\rm I}$ & $H_{\rm II}$ & $H_{\Lambda{\rm CDM}}$
&
$z$ & $H_{\rm I}$ & $H_{\rm II}$ & $H_{\Lambda{\rm CDM}}$ \\
\hline
1.00 & 126.5272 & 133.0271 & 120.6629 &
-0.05 & 71.2414 & 70.1698 & 65.8686 \\

0.95 & 123.0774 & 129.5944 & 117.1420 &
-0.10 & 69.5659 & 67.3000 & 64.4590 \\

0.90 & 119.7003 & 126.2195 & 113.6961 &
-0.15 & 67.9695 & 64.3793 & 63.1711 \\

0.85 & 116.3974 & 122.9019 & 110.3275 &
-0.20 & 66.4474 & 61.3959 & 62.0036 \\

0.80 & 113.1702 & 119.6406 & 107.0383 &
-0.25 & 64.9936 & 58.3380 & 60.9547 \\

0.75 & 110.0205 & 116.4345 & 103.8311 &
-0.30 & 63.6007 & 55.1940 & 60.0218 \\

0.70 & 106.9498 & 113.2824 & 100.7082 &
-0.35 & 62.2597 & 51.9527 & 59.2011 \\

0.65 & 103.9597 & 110.1823 & 97.6723 &
-0.40 & 60.9596 & 48.6040 & 58.4883 \\

0.60 & 101.0517 & 107.1324 & 94.7261 &
-0.45 & 59.6870 & 45.1390 & 57.8780 \\

0.55 & 98.2276 & 104.1300 & 91.8724 &
-0.50 & 58.4256 & 41.5510 & 57.3643 \\

0.50 & 95.4887 & 101.1723 & 89.1140 &
-0.55 & 57.1547 & 37.8360 & 56.9402 \\

0.45 & 92.8364 & 98.2559 & 86.4539 &
-0.60 & 55.8482 & 33.9931 & 56.5983 \\

0.40 & 90.2720 & 95.3767 & 83.8950 &
-0.65 & 54.4713 & 30.0251 & 56.3307 \\

0.35 & 87.7966 & 92.5303 & 81.4402 &
-0.70 & 52.9764 & 25.9393 & 56.1287 \\

0.30 & 85.4112 & 89.7115 & 79.0925 &
-0.75 & 51.2935 & 21.7479 & 55.9835 \\

0.25 & 83.1163 & 86.9145 & 76.8548 &
-0.80 & 49.3123 & 17.4676 & 55.8859 \\

0.20 & 80.9124 & 84.1326 & 74.7296 &
-0.85 & 46.8366 & 13.1207 & 55.8267 \\

0.15 & 78.7996 & 81.3586 & 72.7194 &
-0.90 & 43.4523 & 8.7343 & 55.7963 \\

0.10 & 76.7772 & 78.5845 & 70.8266 &
-0.95 & 37.9395 & 4.3422 & 55.7850 \\

0.05 & 74.8445 & 75.8015 & 69.0530 &
-1.00 & 0.0000 & 0.0000 & 55.7834 \\

0.00 & 73.0000 & 73.0000 & 67.4000 &
 & & & \\
\hline\hline
\end{tabular}
\end{table*}

\begin{figure}[htbp]
\centering
\caption{\textit{Evolution of the Hubble parameter $H(z)$
as a function of redshift $z$ for
Scenario I ($n=0.16528256$),
Scenario II ($n=0.67114989$),
and the reference $\Lambda$CDM model.
Both scenarios adopt $\Omega_{m0}=0.26852494$
and $H_0=73\,\mathrm{km\,s^{-1}\,Mpc^{-1}}$,
whereas the reference $\Lambda$CDM model adopts
$\Omega_{m0}=0.315$
and $H_0=67.4\,\mathrm{km\,s^{-1}\,Mpc^{-1}}$.
The radiation contribution is neglected.
The observational data point
$H(0.43)=91.8\pm5.3\,\mathrm{km\,s^{-1}\,Mpc^{-1}}$
is shown with its corresponding error bar.
The vertical dotted line at $z=0$ represents
the present epoch, while $z=-1$ corresponds
to the asymptotic future.}}
\includegraphics[width=0.495\textwidth]{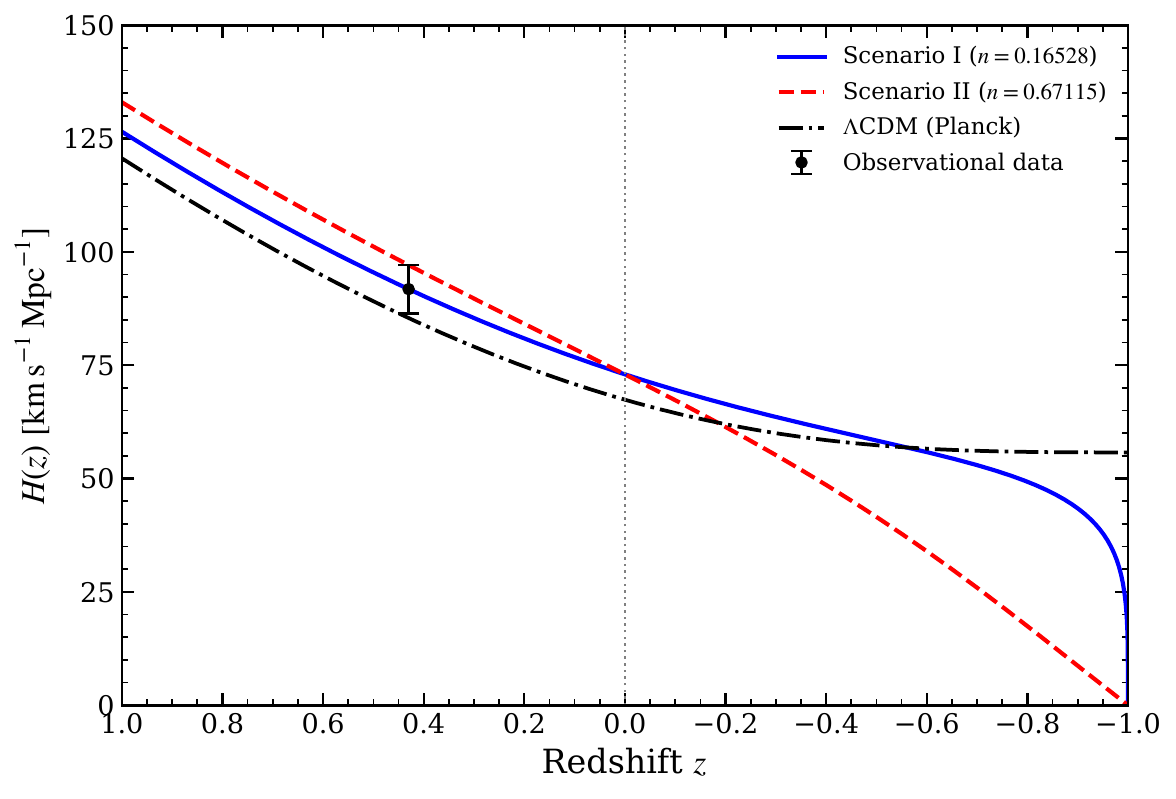}
\label{fig:Hz}
\end{figure}

From Eq. (\ref{fRT51}), the curves of $H(z)$ corresponding to the two scenarios
of the model under consideration and the $\Lambda$CDM model
are presented in Fig. \ref{fig:Hz} and Table~\ref{fRT69}. Here, for comparison, we consider the Hubble parameter
in the $\Lambda$CDM model at late times:
{\small
\begin{equation}
H_{\Lambda\mathrm{CDM}}(z)
=H_0^{\Lambda\mathrm{CDM}}
\sqrt{
\Omega_{m0}^{\Lambda\mathrm{CDM}}(1+z)^3
+1-\Omega_{m0}^{\Lambda\mathrm{CDM}}
}.
\label{fRT68}
\end{equation}
}

As presented above, in this study we have adopted the value of the Hubble constant $H_0=73~\mathrm{km/s/Mpc}$. To determine the value of the exponent $n$ in the Lagrangian of the gravitational field, we have used the measurement of the Hubble parameter at redshift $z\simeq0.43$ in Ref.~\cite{Moresco:2016mzx}, $H(0.43)=91.8\pm5.3~\mathrm{km/s/Mpc}$. Using the central value and the upper limit of the uncertainty interval of this measurement, namely, $H(0.43)=91.8~\mathrm{km/s/Mpc}$ and $H(0.43)=97.1~\mathrm{km/s/Mpc}$, we have determined the values of the exponent $n$ for Scenario I and Scenario II, respectively. Now, to examine the consistency of the two scenarios with other observational data, we compare the calculated values of the Hubble parameter in the two scenarios as well as in the $\Lambda$CDM model with several cosmological-model-independent measurements of the Hubble parameter in Refs.~\cite{Jimenez:2023flo,Loubser:2025fzl}. The combined uncertainty of each measurement is determined by
\begin{align}
\sigma=\sqrt{\sigma_{\mathrm{stat}}^2+\sigma_{\mathrm{sys}}^2},
\end{align}
where $\sigma_{\mathrm{stat}}$ and $\sigma_{\mathrm{sys}}$ are the statistical and systematic uncertainties of the measurement, respectively. The results of the comparison are presented in Table~\ref{tab:H_observational_comparison}.

\begin{table}[htbp]
\centering
\caption{\textit{Comparison of the calculated values of the Hubble parameter $H(z)$ in the two scenarios and in the $\Lambda$CDM model with observational measurements at several redshifts. The combined uncertainties of the observational values are calculated using the formula $\sigma_{\mathrm{tot}}=\sqrt{\sigma_{\mathrm{stat}}^2+\sigma_{\mathrm{syst}}^2}$, where $\sigma_{\mathrm{stat}}$ and $\sigma_{\mathrm{syst}}$ are the statistical and systematic uncertainties, respectively, assuming that these two types of uncertainty are uncorrelated. All values of the Hubble parameter and their corresponding uncertainties in the table are in units of km/s/Mpc.}}
\label{tab:H_observational_comparison}
\scriptsize
\begin{tabular}{cccccc}
\hline\hline
$z$ & Observations & Scenario I & Scenario II & $\Lambda$CDM & Ref.\\
\hline
$0.46$ & $88.48\pm12.33$  & $93.36$  & $98.84$  & $86.98$  & \cite{Loubser:2025fzl}\\
$0.67$ & $119.45\pm17.82$ & $105.15$ & $111.42$ & $98.88$  & \cite{Loubser:2025fzl}\\
$0.75$ & $105.00\pm10.76$ & $110.02$ & $116.43$ & $103.83$ & \cite{Jimenez:2023flo}\\
$0.83$ & $108.28\pm18.13$ & $115.10$ & $121.59$ & $109.00$ & \cite{Loubser:2025fzl}\\
\hline\hline
\end{tabular}
\end{table}

From Table~\ref{tab:H_observational_comparison}, we see that all the calculated values of the Hubble parameter in Scenario I lie within the $1\sigma$ uncertainty intervals of the measurements under consideration. For Scenario II, the calculated values also lie within the $1\sigma$ uncertainty intervals of the measurements, except at redshift $z=0.75$, where the deviation of the calculated value from the central value of the measurement is approximately $1.06\sigma$. Note that even for the $\Lambda$CDM model, the calculated value of the Hubble parameter at redshift $z=0.67$ lies outside the $1\sigma$ uncertainty interval of the measurement, with a deviation of approximately $1.15\sigma$. It is worth noting that at this redshift, the calculated value in Scenario II is closer to the central value of the measurement than those in Scenario I and in the $\Lambda$CDM model. Thus, with the observational data under consideration and the current precision of the measurements, we do not yet have sufficient grounds to rule out either of the two scenarios of cosmic evolution proposed in this study. To quantitatively assess the agreement of the two scenarios as well as the $\Lambda$CDM model with observational data, statistical analyses using a more comprehensive set of cosmological observational data are required.

In addition to comparing the calculated values of the Hubble parameter with observational measurements, we can also examine the consistency of the two scenarios with observational data on the redshift at which the Universe underwent a transition from the decelerated expansion phase to the accelerated expansion phase in the past. In Ref.~\cite{Myrzakulov:2024auu}, using a cosmological-model-independent parameterization of the Hubble parameter, the authors obtained a value of the transition redshift in the range from $0.5$ to $0.8$. Recently, from a statistical analysis of the results of studies on the transition redshift over the period from 2004 to 2024, the authors of Ref.~\cite{Hu:2025fsz} obtained the mean value $z_{\mathrm{ac}}=0.64\pm0.16$ for the studies in which $H_0$ was treated as a free parameter. In particular, using the Gaussian Process (GP) method with cosmic chronometer data combined with DESI BAO data, the authors obtained $H_0=72.54\pm4.56~\mathrm{km/s/Mpc}$ and $ z_{\mathrm{ac}}=0.77^{+0.07}_{-0.09} $ (see Table~2 in Ref.~\cite{Hu:2025fsz}). Meanwhile, our calculations give $z_{\mathrm{ac}}=z_{-, I}\simeq0.77081$ for Scenario I, $z_{\mathrm{ac}}=z_{-, II}\simeq0.87835$ for Scenario II, and $z_{\mathrm{ac}}\simeq0.63231$ for the $\Lambda$CDM model. Thus, the calculated values in Scenario I and in the $\Lambda$CDM model both lie within the $1\sigma$ uncertainty interval of the mean value $z_{\mathrm{ac}}=0.64\pm0.16$, while the calculated value in Scenario II deviates from this mean value by approximately $1.49\sigma$. It is worth noting that the calculated value in Scenario I almost coincides with the central value of the transition redshift obtained using the GP method, while the calculated values in Scenario II and in the $\Lambda$CDM model deviate from this central value by approximately $1.55\sigma$ and $1.53\sigma$, respectively. Thus, although the calculated value in Scenario I is in better agreement with the result reconstructed using the GP method, with the current precision of the observational data on the transition redshift $ z_{ac} $, we still do not have sufficient grounds to rule out Scenario II.\\

As mentioned in the Introduction, to investigate the redshift dependence of
the present-day Hubble value inferred using
the normalization of the $\Lambda$CDM model,
we define the quantity called the effective present-day Hubble constant $ H_{0,\mathrm{eff}}(z) $  (a redshift-dependent diagnostic, distinct from the fixed present-day value $H_0$). This allows us to investigate whether a modified gravity model has the potential to alleviate the Hubble tension. It is defined following Ref.~\cite{Krishnan:2020vaf} as
\begin{equation}
H_{0,\mathrm{eff}}(z)=
\frac{H(z)}
{\sqrt{
\Omega_{m0}^{\Lambda\mathrm{CDM}}(1+z)^3
+1-\Omega_{m0}^{\Lambda\mathrm{CDM}}
}}.
\label{fRT70}
\end{equation}
Note that $ H(z) $ in the numerator of Eq. \eqref{fRT70} is the Hubble parameter of the modified gravity model under consideration, which is calculated using Eq. (\ref{fRT51}). For the $\Lambda$CDM model,
$H_{0,\mathrm{eff}}(z)$ is a constant.
However, in the gravity model under consideration,
this quantity generally depends on redshift.

At $z=0$, from Eq. (\ref{fRT70}) we have
\begin{equation}
H_{0,\mathrm{eff}}(0)=H_0
=73~\mathrm{km/s/Mpc}. \label{H73}
\end{equation}
In the redshift range in which matter dominates
and the radiation contribution can still be neglected, for sufficiently large redshifts, for example, $ z = 1100 $,
from Eqs. (\ref{fRT51}) and (\ref{fRT70}) we have
\begin{equation}
H_{0,\mathrm{eff}}(1100)\simeq
H_0\sqrt{
\frac{\Omega_{m0}}
{\Omega_{m0}^{\Lambda\mathrm{CDM}}}
}.
\end{equation}
Using Eq. (\ref{fRT59}), we obtain
\begin{equation}
H_{0,\mathrm{eff}}(1100)\simeq
67.4~\mathrm{km/s/Mpc}. \label{H674}
\end{equation}
Thus, for both scenarios, the quantity
$H_{0,\mathrm{eff}}(z)$ can evolve from the value
$73~\mathrm{km/s/Mpc}$ at the present time
toward a value close to $67.4~\mathrm{km/s/Mpc}$ in
the matter-dominated redshift range (large values of $ z $).

\begin{figure}[htbp]
\centering
\caption{\textit{Evolution of the effective Hubble parameter
$H_{0,\mathrm{eff}}(z)$ from $z=10$ to $z=-1$
for Scenario I, Scenario II, and the reference
$\Lambda$CDM model.
Scenario I adopts $n=0.16528256$, and Scenario II adopts $n=0.67114989$. Both scenarios adopt $\Omega_{m0}=0.26852494$ and $H_0=73\,\mathrm{km\,s^{-1}\,Mpc^{-1}}$. The reference $\Lambda$CDM model adopts $\Omega_{m0}=0.315$ and $H_0=67.4\,\mathrm{km\,s^{-1}\,Mpc^{-1}}$. The radiation contribution is neglected.
The black dash-dotted horizontal line represents
the reference value $H_0^{\Lambda{\rm CDM}}=67.4$.
Both scenarios approach this value from above
as the redshift increases.
The vertical dotted line at $z=0$ represents
the present epoch.
The observational data point at $z=0.43$
is converted into $H_{0,\mathrm{eff}}$ using
the reference $\Lambda$CDM expansion function.
The intersections with the reference model occur at
$z=-0.561710$ for Scenario I and
$z=-0.183836$ for Scenario II.
The inset highlights the low-redshift evolution
and the maxima of the two curves, located at
$z=0.087142$ and $z=0.406738$, respectively.
The endpoint $z=-1$ corresponds to the
asymptotic future.}}
\includegraphics[width=0.495\textwidth]{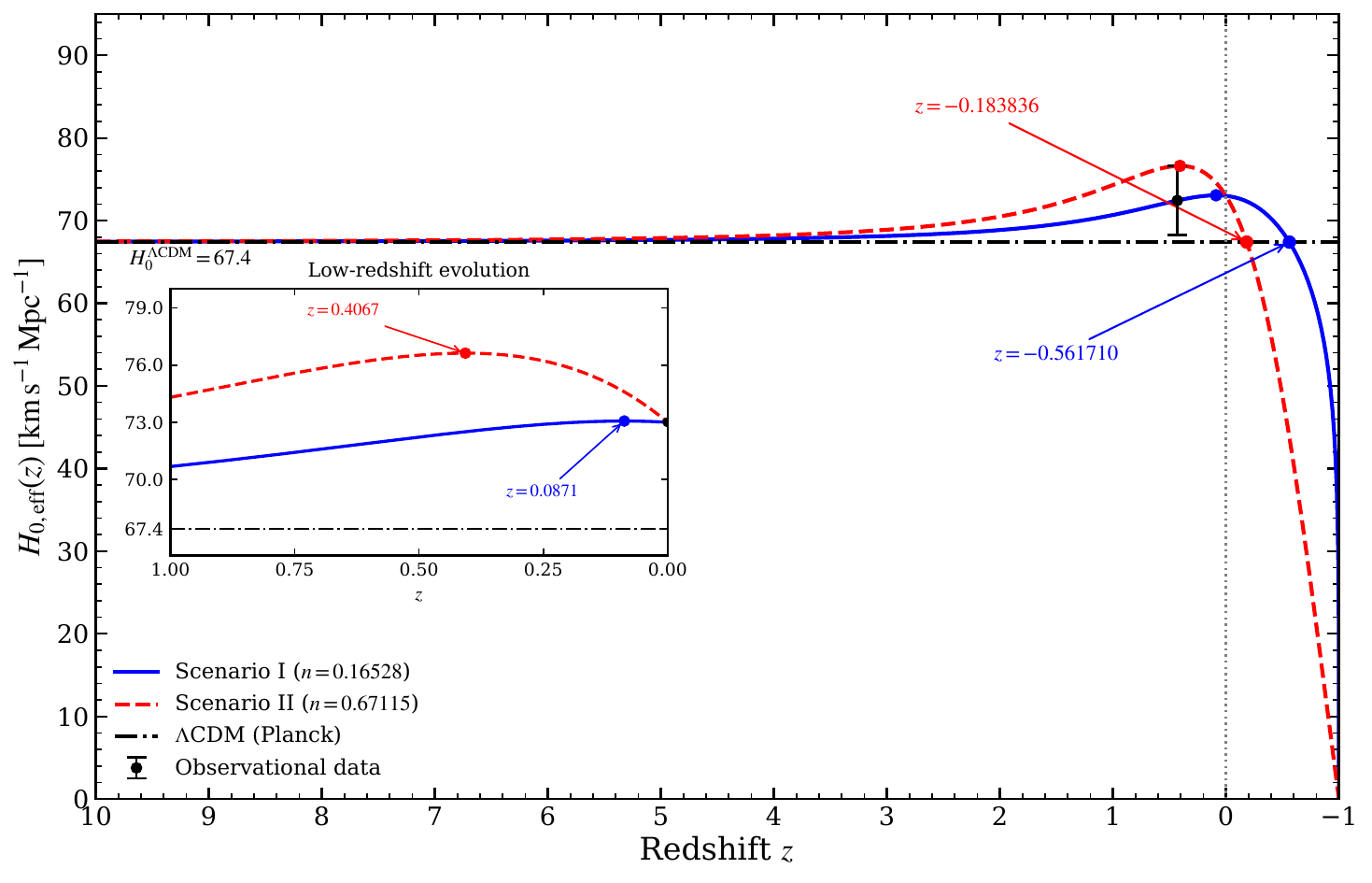}
\label{fig:H0eff}
\end{figure}

The values of $H_{0,\mathrm{eff}}(z)$ in
Eqs.~\eqref{H73} and \eqref{H674} and its evolution
in Fig.~\ref{fig:H0eff} illustrate the potential
of both scenarios to alleviate the Hubble tension
at the background level. In both scenarios,
$H_{0,\mathrm{eff}}(z)$ decreases rapidly at low
redshifts and approaches an approximately constant
value at high redshifts. This decreasing trend is
qualitatively consistent with that inferred from
observational data in
Refs.~\cite{Hu:2022kes, Jia:2022ycc}.
Some values of $H_{0,\mathrm{eff}}(z)$ are given
in Tables~\ref{fRT71}--\ref{fRT72}.

\begin{table*}[htbp]
\centering
\caption{\textit{Comparison of the effective Hubble constant
$H_{0,\mathrm{eff}}(z)$ for Scenario I,
Scenario II, and the reference $\Lambda$CDM model.
Both scenarios adopt $\Omega_{m0}=0.26852494$,
whereas $\Omega_{m0}=0.315$
is adopted for the reference $\Lambda$CDM model.
All effective Hubble constants are in units of
$\mathrm{km\,s^{-1}\,Mpc^{-1}}$.
The values at $z=-1$ represent the
asymptotic future limits.}}
\label{fRT71}
\begin{tabular}{rrrr|rrrr}
\hline\hline
$z$ & $H_{0,\rm I}^{\rm eff}$ & $H_{0,\rm II}^{\rm eff}$ & $H_{0,\Lambda{\rm CDM}}^{\rm eff}$ & $z$ & $H_{0,\rm I}^{\rm eff}$ & $H_{0,\rm II}^{\rm eff}$ & $H_{0,\Lambda{\rm CDM}}^{\rm eff}$ \\
\hline
1.00 & 70.6757 & 74.3064 & 67.4000 & -0.05 & 72.8978 & 71.8012 & 67.4000 \\
0.95 & 70.8151 & 74.5647 & 67.4000 & -0.10 & 72.7398 & 70.3706 & 67.4000 \\
0.90 & 70.9593 & 74.8240 & 67.4000 & -0.15 & 72.5196 & 68.6891 & 67.4000 \\
0.85 & 71.1082 & 75.0818 & 67.4000 & -0.20 & 72.2306 & 66.7394 & 67.4000 \\
0.80 & 71.2611 & 75.3354 & 67.4000 & -0.25 & 71.8659 & 64.5066 & 67.4000 \\
0.75 & 71.4177 & 75.5813 & 67.4000 & -0.30 & 71.4189 & 61.9788 & 67.4000 \\
0.70 & 71.5772 & 75.8154 & 67.4000 & -0.35 & 70.8822 & 59.1478 & 67.4000 \\
0.65 & 71.7386 & 76.0327 & 67.4000 & -0.40 & 70.2479 & 56.0096 & 67.4000 \\
0.60 & 71.9008 & 76.2274 & 67.4000 & -0.45 & 69.5066 & 52.5651 & 67.4000 \\
0.55 & 72.0623 & 76.3925 & 67.4000 & -0.50 & 68.6470 & 48.8202 & 67.4000 \\
0.50 & 72.2213 & 76.5201 & 67.4000 & -0.55 & 67.6539 & 44.7864 & 67.4000 \\
0.45 & 72.3758 & 76.6009 & 67.4000 & -0.60 & 66.5067 & 40.4805 & 67.4000 \\
0.40 & 72.5232 & 76.6243 & 67.4000 & -0.65 & 65.1753 & 35.9252 & 67.4000 \\
0.35 & 72.6605 & 76.5782 & 67.4000 & -0.70 & 63.6147 & 31.1483 & 67.4000 \\
0.30 & 72.7845 & 76.4491 & 67.4000 & -0.75 & 61.7537 & 26.1828 & 67.4000 \\
0.25 & 72.8913 & 76.2222 & 67.4000 & -0.80 & 59.4720 & 21.0664 & 67.4000 \\
0.20 & 72.9765 & 75.8808 & 67.4000 & -0.85 & 56.5462 & 15.8407 & 67.4000 \\
0.15 & 73.0354 & 75.4072 & 67.4000 & -0.90 & 52.4889 & 10.5508 & 67.4000 \\
0.10 & 73.0627 & 74.7826 & 67.4000 & -0.95 & 45.8388 & 5.2463 & 67.4000 \\
0.05 & 73.0529 & 73.9870 & 67.4000 & -1.00 & 0.0000 & 0.0000 & 67.4000 \\
0.00 & 73.0000 & 73.0000 & 67.4000 &  & & &  \\
\hline\hline
\end{tabular}

\vspace{1.1em} 

\caption{\textit{Evolution of the effective Hubble parameter $H_{0,\mathrm{eff}}(z)$ from $z=10$ to $z=1$, illustrating its convergence toward the reference value $H_0^{\Lambda{\rm CDM}}=67.4$.
Scenario I adopts $n=0.16528256$, and Scenario II adopts $n=0.67114989$. Both scenarios adopt $\Omega_{m0}=0.26852494$ and $H_0=73\,\mathrm{km\,s^{-1}\,Mpc^{-1}}$. The reference $\Lambda$CDM model adopts $\Omega_{m0}=0.315$ and $H_0=67.4\,\mathrm{km\,s^{-1}\,Mpc^{-1}}$. The radiation contribution is neglected.
All values of $H_{0,\mathrm{eff}}$ are in units of $\mathrm{km\,s^{-1}\,Mpc^{-1}}$.}}
\label{fRT72}
\begin{tabular}{rrrr|rrrr}
\hline\hline
$z$ & $H_{0,\rm I}^{\rm eff}$ & $H_{0,\rm II}^{\rm eff}$ & $H_{0,\Lambda{\rm CDM}}^{\rm eff}$ & $z$ & $H_{0,\rm I}^{\rm eff}$ & $H_{0,\rm II}^{\rm eff}$ & $H_{0,\Lambda{\rm CDM}}^{\rm eff}$ \\
\hline
10.00 & 67.450580 & 67.481605 & 67.400000 & 5.00 & 67.659885 & 67.881697 & 67.400000 \\
9.50 & 67.457481 & 67.493673 & 67.400000 & 4.50 & 67.726468 & 68.017585 & 67.400000 \\
9.00 & 67.465710 & 67.508231 & 67.400000 & 4.00 & 67.817960 & 68.208215 & 67.400000 \\
8.50 & 67.475605 & 67.525953 & 67.400000 & 3.50 & 67.947035 & 68.482858 & 67.400000 \\
8.00 & 67.487613 & 67.547740 & 67.400000 & 3.00 & 68.134669 & 68.890217 & 67.400000 \\
7.50 & 67.502332 & 67.574819 & 67.400000 & 2.50 & 68.416666 & 69.512838 & 67.400000 \\
7.00 & 67.520577 & 67.608883 & 67.400000 & 2.00 & 68.855418 & 70.489456 & 67.400000 \\
6.50 & 67.543476 & 67.652314 & 67.400000 & 1.50 & 69.557603 & 72.030923 & 67.400000 \\
6.00 & 67.572621 & 67.708522 & 67.400000 & 1.00 & 70.675670 & 74.306362 & 67.400000 \\
5.50 & 67.610300 & 67.782495 & 67.400000 &  & & &  \\
\hline\hline
\end{tabular}%
\end{table*}

\subsection{\textbf{Graphical illustration of the weakening of dark energy}}

As demonstrated in Section \ref{fRT34}, the dark energy
density decreases monotonically throughout the entire
expansion of the Universe. From Eqs. \eqref{fRT35} and \eqref{fRT23}, we have
\begin{equation}
\rho_{\mathrm{DE}}(a)
=\frac{\lambda}{2k}\frac{1}{1+a^{3n}}.
\end{equation}
At the present time, $a=1$, we have
\begin{equation}
\rho_{\mathrm{DE},0}=\frac{\lambda}{4k}.
\end{equation}
Therefore,
\begin{equation}
\frac{\rho_{\mathrm{DE}}(a)}
{\rho_{\mathrm{DE},0}}
=\frac{2}{1+a^{3n}}=\frac{2(z+1)^{3n}}{1+(z+1)^{3n}}.
\label{fRT74}
\end{equation}

For Scenario I, Eq. (\ref{fRT74}) becomes
\begin{equation}
\frac{\rho_{\mathrm{DE,I}}(z)}
{\rho_{\mathrm{DE,I},0}}
=\frac{2(z+1)^{0.49584769}}{1+(z+1)^{0.49584769}}.
\end{equation}

Similarly, for Scenario II, we have
\begin{equation}
\frac{\rho_{\mathrm{DE,II}}(z)}
{\rho_{\mathrm{DE,II},0}}
=\frac{2(z+1)^{2.01344966}}{1+(z+1)^{2.01344966}}.
\end{equation}

\begin{figure}[htbp]
\centering
\caption{\textit{Evolution of the relative dark energy density $\rho_{\mathrm{DE}}(z)/\rho_{\mathrm{DE},0}$ as a function of redshift $z$ for Scenario I and Scenario II, compared with the reference $\Lambda$CDM model.
Scenario I adopts $n=0.16528256$, and Scenario II adopts $n=0.67114989$. Both scenarios adopt $\Omega_{m0}=0.26852494$, $\Omega_{\Phi0}=0.73147506$, and $H_0=73\,\mathrm{km\,s^{-1}\,Mpc^{-1}}$. The reference $\Lambda$CDM model adopts $\Omega_{m0}=0.315$, $\Omega_{\Lambda0}=0.685$, and $H_0=67.4\,\mathrm{km\,s^{-1}\,Mpc^{-1}}$. The radiation contribution is neglected.
The vertical dotted line at $z=0$ represents the present epoch, at which all three curves are normalized to unity.
The dark energy density decreases monotonically during cosmic expansion in both scenarios, whereas the dark energy density remains constant in the $\Lambda$CDM model.
For $-1<z<0$, the relative dark energy density in Scenario II is smaller than that in Scenario I.
In the asymptotic future ($z\to-1$), the dark energy density approaches zero in both scenarios.}}
\includegraphics[width=0.495\textwidth]{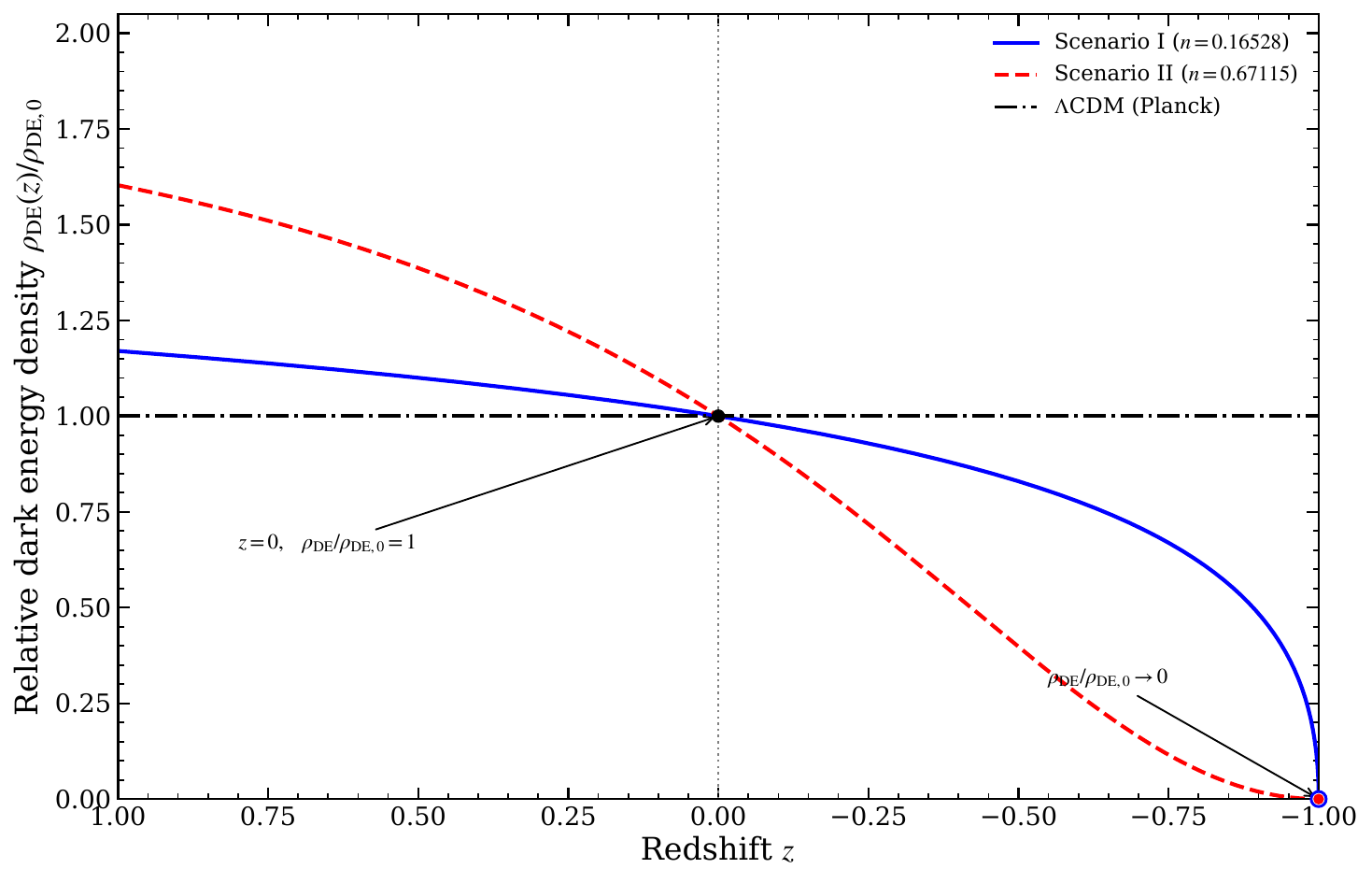}
\label{fig:rho_DE_z}
\end{figure}

The dependence of the relative dark energy density
on redshift $z$ for the two scenarios is shown in
Fig. \ref{fig:rho_DE_z} and Table~\ref{fRT75}. Some analyses of the evolution of dark energy in the two scenarios are presented in the caption of Fig. \ref{fig:rho_DE_z}.

In addition, from Eq. \eqref{fRT38}, using $x=a^{-3}$, we obtain
the dark energy equation-of-state parameter:
\begin{equation}
w_{\mathrm{DE}}(a)
=-1+\frac{n}{1+a^{-3n}}=-1+\frac{n}{1+(z+1)^{3n}}.
\label{fRT76}
\end{equation}

For Scenario I, at the present time and in
the distant-future limit, we have, respectively,
\begin{equation}
w_{\mathrm{DE},0}^{\mathrm{I}}=-0.91735872,
\end{equation}
and
\begin{equation}
w_{\mathrm{DE},\infty}^{\mathrm{I}}=-0.83471744.
\end{equation}

Similarly, for Scenario II, we obtain
\begin{equation}
w_{\mathrm{DE},0}^{\mathrm{II}}=-0.66442506,
\end{equation}
and
\begin{equation}
w_{\mathrm{DE},\infty}^{\mathrm{II}}=-0.32885011.
\end{equation}

Thus, in the distant-future limit,
\begin{equation}
w_{\mathrm{DE},\infty}^{\mathrm{I}}<-\frac{1}{3}, \label{w1}
\end{equation}
while
\begin{equation}
w_{\mathrm{DE},\infty}^{\mathrm{II}}>-\frac{1}{3}. \label{w2}
\end{equation}
As we know, if $ w $ denotes the total equation-of-state parameter (including matter and dark energy), the Universe undergoes accelerated expansion when $ w < -1/3 $ and decelerated expansion when $ w >-1/3 $.

\begin{figure}[htbp]
\centering
\caption{\textit{Evolution of the  dark energy equation-of-state parameter $w_{\mathrm{DE}}(z)$ as a function of redshift $z$ for Scenario I and Scenario II, compared with the reference $\Lambda$CDM model.
Scenario I adopts $n=0.16528256$, and Scenario II adopts $n=0.67114989$. Both scenarios adopt $\Omega_{m0}=0.26852494$, $\Omega_{\Phi0}=0.73147506$, and $H_0=73\,\mathrm{km\,s^{-1}\,Mpc^{-1}}$. The reference $\Lambda$CDM model adopts $\Omega_{m0}=0.315$, $\Omega_{\Lambda0}=0.685$, and $H_0=67.4\,\mathrm{km\,s^{-1}\,Mpc^{-1}}$. The radiation contribution is neglected in the adopted background cosmology.
The vertical dotted line at $z=0$ represents the present epoch.
The horizontal dashed line at $w_{\mathrm{DE}}=-1/3$ is shown for comparison.
The present values are $w_{\mathrm{DE,I},0}=-0.91735872$ and $w_{\mathrm{DE,II},0}=-0.66442505$.
The asymptotic future values are $w_{\mathrm{DE,I},\infty}=-0.83471744$ and $w_{\mathrm{DE,II},\infty}=-0.32885011$.
Scenario II crosses the line $w_{\mathrm{DE}}=-1/3$ at $z=-0.91661340$, corresponding to $a=11.99233451$.
This crossing does not coincide with the transition from accelerated to decelerated expansion, since matter still contributes to the total energy density.
In contrast, Scenario I remains below $w_{\mathrm{DE}}=-1/3$ throughout cosmic evolution. The reference $\Lambda$CDM model satisfies $w_\Lambda=-1$ at all redshifts.}}
\includegraphics[width=0.495\textwidth]{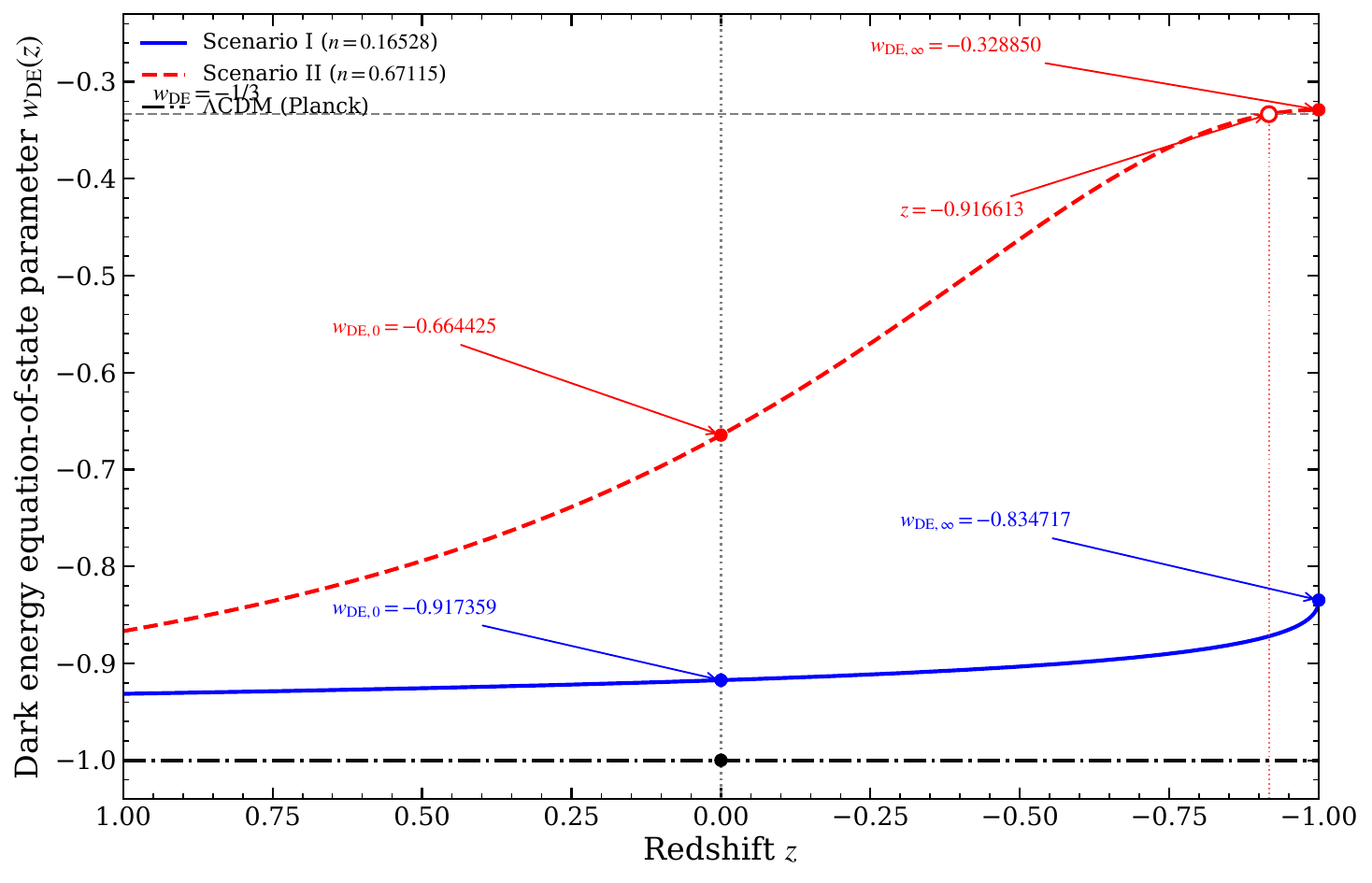}
\label{fig:w_DE_z}
\end{figure}

The evolution of the dark energy equation-of-state parameter $ w_{\mathrm{DE}}(z) $ as a function of redshift $ z $ is presented in Fig. \ref{fig:w_DE_z} and Table~\ref{fRT77}. Detailed analyses are presented in the caption of Fig. \ref{fig:w_DE_z}.

\begin{table*}[htbp]
\centering
\caption{\textit{Evolution of the relative dark energy density as a function of redshift $z$ for Scenario I, Scenario II, and the reference $\Lambda$CDM model.
Scenario I adopts $n=0.16528256$, and Scenario II adopts $n=0.67114989$. Both scenarios adopt $\Omega_{m0}=0.26852494$, $\Omega_{\Phi0}=0.73147506$, and $H_0=73\,\mathrm{km\,s^{-1}\,Mpc^{-1}}$. The reference $\Lambda$CDM model adopts $\Omega_{m0}=0.315$, $\Omega_{\Lambda0}=0.685$, and $H_0=67.4\,\mathrm{km\,s^{-1}\,Mpc^{-1}}$. The radiation contribution is neglected.
The endpoint $z=-1$ corresponds to the asymptotic future.}}
\label{fRT75}
\begin{tabular}{rrrr|rrrr}
\hline\hline
$z$ & $\rho_{\rm DE,I}/\rho_{\rm DE,I,0}$ & $\rho_{\rm DE,II}/\rho_{\rm DE,II,0}$ & $\rho_\Lambda/\rho_{\Lambda,0}$ & $z$ & $\rho_{\rm DE,I}/\rho_{\rm DE,I,0}$ & $\rho_{\rm DE,II}/\rho_{\rm DE,II,0}$ & $\rho_\Lambda/\rho_{\Lambda,0}$ \\
\hline
1.00 & 1.170176 & 1.602975 & 1.000000 & -0.05 & 0.987284 & 0.948408 & 1.000000 \\
0.95 & 1.164074 & 1.586504 & 1.000000 & -0.10 & 0.973885 & 0.894327 & 1.000000 \\
0.90 & 1.157801 & 1.569086 & 1.000000 & -0.15 & 0.959729 & 0.837833 & 1.000000 \\
0.85 & 1.151347 & 1.550656 & 1.000000 & -0.20 & 0.944734 & 0.779060 & 1.000000 \\
0.80 & 1.144703 & 1.531145 & 1.000000 & -0.25 & 0.928797 & 0.718218 & 1.000000 \\
0.75 & 1.137859 & 1.510480 & 1.000000 & -0.30 & 0.911802 & 0.655602 & 1.000000 \\
0.70 & 1.130802 & 1.488582 & 1.000000 & -0.35 & 0.893603 & 0.591608 & 1.000000 \\
0.65 & 1.123520 & 1.465369 & 1.000000 & -0.40 & 0.874027 & 0.526742 & 1.000000 \\
0.60 & 1.116001 & 1.440752 & 1.000000 & -0.45 & 0.852858 & 0.461630 & 1.000000 \\
0.55 & 1.108228 & 1.414640 & 1.000000 & -0.50 & 0.829824 & 0.397025 & 1.000000 \\
0.50 & 1.100187 & 1.386936 & 1.000000 & -0.55 & 0.804577 & 0.333801 & 1.000000 \\
0.45 & 1.091860 & 1.357540 & 1.000000 & -0.60 & 0.776658 & 0.272944 & 1.000000 \\
0.40 & 1.083227 & 1.326348 & 1.000000 & -0.65 & 0.745446 & 0.215532 & 1.000000 \\
0.35 & 1.074266 & 1.293254 & 1.000000 & -0.70 & 0.710067 & 0.162701 & 1.000000 \\
0.30 & 1.064955 & 1.258153 & 1.000000 & -0.75 & 0.669227 & 0.115599 & 1.000000 \\
0.25 & 1.055266 & 1.220940 & 1.000000 & -0.80 & 0.620892 & 0.075338 & 1.000000 \\
0.20 & 1.045171 & 1.181514 & 1.000000 & -0.85 & 0.561525 & 0.042925 & 1.000000 \\
0.15 & 1.034636 & 1.139781 & 1.000000 & -0.90 & 0.484005 & 0.019204 & 1.000000 \\
0.10 & 1.023625 & 1.095658 & 1.000000 & -0.95 & 0.369218 & 0.004791 & 1.000000 \\
0.05 & 1.012096 & 1.049079 & 1.000000 & -1.00 & 0.000000 & 0.000000 & 1.000000 \\
0.00 & 1.000000 & 1.000000 & 1.000000 &  & & &  \\
\hline\hline
\end{tabular}%

\end{table*}

\begin{table*}[htbp]
\centering
\caption{\textit{Evolution of the dark energy equation-of-state parameter $w_{\rm DE}(z)$ as a function of redshift $z$ for Scenario I, Scenario II, and the reference $\Lambda$CDM model.
Scenario I adopts $n=0.16528256$, and Scenario II adopts $n=0.67114989$. Both scenarios adopt $\Omega_{m0}=0.26852494$, $\Omega_{\Phi0}=0.73147506$, and $H_0=73\,\mathrm{km\,s^{-1}\,Mpc^{-1}}$. The reference $\Lambda$CDM model adopts $\Omega_{m0}=0.315$, $\Omega_{\Lambda0}=0.685$, and $H_0=67.4\,\mathrm{km\,s^{-1}\,Mpc^{-1}}$. The radiation contribution is neglected in the adopted background cosmology.
The endpoint $z=-1$ corresponds to the asymptotic future.}}
\label{fRT77}
\begin{tabular}{rrrr|rrrr}
\hline\hline
$z$ & $w_{\rm DE,I}$ & $w_{\rm DE,II}$ & $w_\Lambda$ & $z$ & $w_{\rm DE,I}$ & $w_{\rm DE,II}$ & $w_\Lambda$ \\
\hline
1.00 & -0.931422 & -0.866768 & -1.000000 & -0.05 & -0.916308 & -0.647112 & -1.000000 \\
0.95 & -0.930918 & -0.861241 & -1.000000 & -0.10 & -0.915201 & -0.628964 & -1.000000 \\
0.90 & -0.930400 & -0.855396 & -1.000000 & -0.15 & -0.914031 & -0.610006 & -1.000000 \\
0.85 & -0.929866 & -0.849211 & -1.000000 & -0.20 & -0.912791 & -0.590283 & -1.000000 \\
0.80 & -0.929317 & -0.842664 & -1.000000 & -0.25 & -0.911474 & -0.569866 & -1.000000 \\
0.75 & -0.928752 & -0.835729 & -1.000000 & -0.30 & -0.910070 & -0.548854 & -1.000000 \\
0.70 & -0.928168 & -0.828381 & -1.000000 & -0.35 & -0.908566 & -0.527379 & -1.000000 \\
0.65 & -0.927567 & -0.820591 & -1.000000 & -0.40 & -0.906948 & -0.505611 & -1.000000 \\
0.60 & -0.926945 & -0.812331 & -1.000000 & -0.45 & -0.905199 & -0.483762 & -1.000000 \\
0.55 & -0.926303 & -0.803568 & -1.000000 & -0.50 & -0.903295 & -0.462082 & -1.000000 \\
0.50 & -0.925638 & -0.794271 & -1.000000 & -0.55 & -0.901209 & -0.440865 & -1.000000 \\
0.45 & -0.924950 & -0.784406 & -1.000000 & -0.60 & -0.898901 & -0.420443 & -1.000000 \\
0.40 & -0.924237 & -0.773939 & -1.000000 & -0.65 & -0.896322 & -0.401177 & -1.000000 \\
0.35 & -0.923496 & -0.762834 & -1.000000 & -0.70 & -0.893398 & -0.383448 & -1.000000 \\
0.30 & -0.922727 & -0.751055 & -1.000000 & -0.75 & -0.890023 & -0.367642 & -1.000000 \\
0.25 & -0.921926 & -0.738567 & -1.000000 & -0.80 & -0.886029 & -0.354132 & -1.000000 \\
0.20 & -0.921092 & -0.725337 & -1.000000 & -0.85 & -0.881123 & -0.343255 & -1.000000 \\
0.15 & -0.920221 & -0.711332 & -1.000000 & -0.90 & -0.874716 & -0.335294 & -1.000000 \\
0.10 & -0.919311 & -0.696525 & -1.000000 & -0.95 & -0.865230 & -0.330458 & -1.000000 \\
0.05 & -0.918358 & -0.680895 & -1.000000 & -1.00 & -0.834717 & -0.328850 & -1.000000 \\
0.00 & -0.917359 & -0.664425 & -1.000000 &  & & &  \\
\hline\hline
\end{tabular}%

\end{table*}

Recent analyses of observational data have provided indications of the evolution of dark energy over time \cite{DESI:2025zgx, Li:2025ops}. Specifically, in Ref.~\cite{DESI:2025zgx}, using DESI DR2 data combined with CMB data and the Chevallier--Polarski--Linder (CPL) parameterization of the dark energy equation-of-state parameter in the form
\begin{align}
w_{\mathrm{DE}}(z)=w_0+w_a\frac{z}{1+z},
\end{align}
the authors obtained $w_0=-0.42\pm0.21$ and $w_a=-1.75\pm0.58$ (see Eq.~(25) and Table~V in Ref.~\cite{DESI:2025zgx}). In our model, the present values of the dark energy equation-of-state parameter are $w_{\mathrm{DE}}(0)\simeq-0.91736$ and $w_{\mathrm{DE}}(0)\simeq-0.66443$ for Scenario I and Scenario II, respectively. These values deviate from the central value of $w_0$ in Ref.~\cite{DESI:2025zgx} by approximately $2.37\sigma$ and $1.16\sigma$, respectively, whereas the corresponding value in the $\Lambda$CDM model ($w_{\mathrm{DE}}=-1$) deviates by approximately $2.76\sigma$. Here, $\sigma$ is the standard deviation of the parameter $w_0$ inferred within the framework of the CPL parameterization. Thus, considering only the present value of the dark energy equation-of-state parameter and the combination of DESI DR2 and CMB data, the result obtained in Scenario II is closer to the central value inferred from observational data than those obtained in Scenario I and in the $\Lambda$CDM model.  This comparison concerns only the marginalized CPL constraint on $w_0$ and does not constitute a full statistical test of the proposed model against the DESI and CMB data.

In particular, in Ref.~\cite{Li:2025ops}, using DESI DR2 data, distance constraints from CMB data, and Type Ia supernova data, the authors reconstructed the dependence of the dark energy density and the dark energy equation-of-state parameter on redshift using two methods, namely, the redshift binning method and the polynomial interpolation method, without imposing the CPL parameterization in advance. The results obtained show that the dark energy density tends to reach a maximum at $z\simeq0.5$ and decreases as the Universe evolves from the epoch corresponding to $z\simeq0.5$ to the present time. This decreasing trend in the dark energy density is qualitatively consistent with the results obtained in both of our scenarios at low redshifts.

However, there is a difference between the results obtained in our model and the reconstructed results in Ref.~\cite{Li:2025ops}. Specifically, while the reconstructed results show that the dark energy equation-of-state parameter tends to cross the value $w_{\mathrm{DE}}=-1$ in the redshift range $0.5<z<1.5$, in our model, $w_{\mathrm{DE}}>-1$ and the dark energy density decreases monotonically with time. It should also be noted that, as pointed out in Ref.~\cite{Li:2025ops}, the current observational data at $z>1.5$ are insufficient to place tight constraints on the evolution of dark energy. Therefore, although recent observational results provide indications supporting the weakening of dark energy in the late Universe, the quantitative agreement of the proposed model with observational data requires further investigation.

 It is also worth noting that Gialamas et al.~\cite{Gialamas:2025pwv}, using DESI BAO, CMB and supernova data, found stronger evidence for late-time dark energy decay than for phantom behavior. In their analysis, non-phantom models remained compatible with the data at the $2\sigma$ confidence level. This is qualitatively consistent with the common feature of our two scenarios, namely $w_{\mathrm{DE}}>-1$ and $\dot\rho_{\mathrm{DE}}<0$ throughout the expansion. However, their constraints do not directly establish the statistical viability of our particular model or the monotonic decrease of dark energy at all epochs.\\

A noteworthy result here is that the dark energy density
decreases to zero in both scenarios, but
the decrease in the dark energy density does not
necessarily lead to the end of the epoch of
accelerated expansion. The fate of the Universe in the distant future
depends on the rate at which the dark energy component
decreases, which is characterized by
the exponent $n$ in the Lagrangian \eqref{fRT1}.

\section{Stability of the model and consistency with Newtonian gravity in the Solar System}
\label{fRT79}

In the model proposed here, in addition to the curvature scalar $R$, we use only the quantity $T$, which is the trace of the energy--momentum tensor of standard matter, without introducing any independent scalar fields into the theory to describe dark energy. From the Lagrangian \eqref{fRT1}, we can easily see that
\begin{equation}
f_R=1>0,\qquad f_{RR}=0.
\end{equation}
 Since $f_R=1>0$, the sign of the tensor kinetic term remains unchanged compared with Einstein's theory. Moreover, $f_{RR}=0$ implies that there is no additional curvature scalar degree of freedom and no Dolgov--Kawasaki instability associated with nonlinear dependence on $R$ \cite{Dolgov:2003px, Faraoni:2006sy}.

Another noteworthy feature of the model is the dependence
of the second term in the Lagrangian on the ratio $T/T_0$.
For $n>0$, from Eq.~\eqref{fRT1} we have
\begin{equation}
\lim_{T\to 0^+}f(R,T)=R,\qquad
\lim_{T\to\infty}f(R,T)=R-\lambda.
\end{equation}
That is, in both limits $T\to 0^+$ and $T\to\infty$,
the second term in the Lagrangian approaches finite
values. The correction to the Lagrangian is thus bounded
for $T\geq0$. Although $f_T$ diverges as $T\to0^+$
for $0<n<1$, the combination $Tf_T$ remains finite
and tends to zero in this limit for all $n>0$.
These properties ensure that both the correction term
in the gravitational Lagrangian and the combination
$Tf_T$ appearing in the field equations remain finite
in both cosmological and astrophysical applications.
As discussed below, Einstein's vacuum field equations
are recovered when the matter-dependent contributions
vanish in the vacuum limit.

We now investigate the consistency of the model with Einstein's theory of gravity and Newtonian gravity at the scale of astrophysical objects such as the Earth, the Sun, stars, etc., which will collectively be referred to as the Sun whenever no confusion arises, except that, when numerical values are substituted, we use the physical parameters of the Sun as an illustrative example. We use common notation for these astrophysical objects, such as the mass $ M_\odot $ and the radius $ R_\odot $.

First, consider the vacuum region outside the gravitational source. From Eqs.~\eqref{fRT2} and \eqref{fRT3}, we have
\begin{equation}
\lim_{x\to 0^+}\Phi(x)=0,\qquad
\lim_{x\to 0^+}x\Phi'(x)=0.
\end{equation}
It should be noted that although $f_T$ diverges as $T\to 0^+$ for $0<n<1$, we have
\begin{equation}
\lim_{T\to 0^+}
f_T(T_{\mu\nu}+\Theta_{\mu\nu})=0.
\end{equation}
Therefore, by continuously extending the field equation \eqref{fRT8} to the vacuum region, we obtain Einstein's field equation
\begin{equation}
R_{\mu\nu}-\frac{1}{2}Rg_{\mu\nu}=0.
\end{equation}
Thus, the solutions of the field equation outside the gravitational source are precisely those of Einstein's theory.

Next, we consider the gravitational field inside the Sun. It should be emphasized here that the model is considered suitable for describing both cosmological and solar scales if the constants $T_0$, $\lambda$, and $n$ in the Lagrangian \eqref{fRT1} are kept unchanged at both scales, that is, they must retain the same values as those used to investigate the evolution of the Universe in the preceding sections. Only the quantity $T$ now represents the trace of the energy--momentum tensor of matter inside the Sun.

For numerical calculations, we restore the speed of light $c$ and use SI units. From Eqs.~\eqref{fRT24} and \eqref{fRT26}, we have
\begin{equation}
\rho_{m0}=\frac{3H_0^2\Omega_{m0}}{8\pi G},
\qquad
\lambda=\frac{12H_0^2\Omega_{\Phi0}}{c^2}.
\end{equation}
Using the set of parameters \eqref{fRT53}, \eqref{fRT59}, and \eqref{fRT60} determined above, we obtain
\begin{align}
\rho_{m0}&\simeq 2.68785\times10^{-27}
~\mathrm{kg/m^3},\\
\lambda&\simeq 5.46618\times10^{-52}
~\mathrm{m^{-2}}. \label{x0}
\end{align}

In the nonrelativistic matter limit, $T=\rho c^2-3P\simeq\rho c^2$. Therefore, using the mean mass density of the Sun, $\bar{\rho}_{\odot}\simeq1408~\mathrm{kg/m^3}$, we have
\begin{align}
x_{\odot}=\frac{T_{\odot}}{T_0}
\simeq\frac{\bar{\rho}_{\odot}}{\rho_{m0}}
\simeq5.23839\times10^{29}. \label{x1}
\end{align}
Thus, the mean matter density of the Sun is nearly 30 orders of magnitude greater than the matter density of the Universe at the present time. Hence, in both scenarios considered above, we have $x_{\odot}^n\gg1$. Therefore, the Lagrangian \eqref{fRT1} for describing the Sun can be approximately written in the form
\begin{equation}
f(R,T)\simeq R-\lambda.
\end{equation}
On the other hand, in the Einstein limit to leading order, $R\simeq kT$. Therefore, for the mean density of the Sun, $ R\simeq\frac{8\pi G}{c^2}\bar{\rho}_{\odot}
\simeq2.62789\times10^{-23}~\mathrm{m^{-2}}. $ It follows that the ratio of the magnitude of the second term to that of the first term in the Lagrangian is $ \frac{\lambda\Phi(x_{\odot})}{|R|}
\simeq\frac{\lambda}{|R|}
\simeq2.08\times10^{-29}. $ That is, at the matter density scale of the Sun, the modified gravity term is nearly 29 orders of magnitude smaller than the Einstein--Hilbert term.\\

However, since the field equation \eqref{fRT7} also contains the derivative $f_T$, we need to investigate the field equation directly in the weak gravitational field limit. Returning to units in which $c=1$, taking the trace of the field equation \eqref{fRT8}, we obtain
\begin{equation}
R=kT+2\lambda\Phi(x)
-\frac{\lambda}{T_0}\Phi'(x)(T+\Theta),
\end{equation}
where $\Theta=g^{\mu\nu}\Theta_{\mu\nu}$. Substituting this back into Eq.~\eqref{fRT8}, we obtain
\begin{align}
R_{\mu\nu}={}&
-k\left(T_{\mu\nu}-\frac{1}{2}Tg_{\mu\nu}\right)
+\frac{\lambda}{2}\Phi(x)g_{\mu\nu}
\nonumber\\
&+\frac{\lambda}{T_0}\Phi'(x)
\left[T_{\mu\nu}+\Theta_{\mu\nu}
-\frac{1}{2}(T+\Theta)g_{\mu\nu}\right].
\label{fRT82}
\end{align}

In the weak and static gravitational field limit, consider the metric
\begin{equation}
ds^2=(1+2\varphi)dt^2
-(1-2\psi)\delta_{ij}dx^idx^j,
\end{equation}
with $|\varphi|,|\psi|\ll1$. According to the sign convention for the curvature tensor used in this paper, we have $R_{00}\simeq-\nabla^2\varphi$.

In the approximation in which the pressure is small compared with the energy density (to locally estimate the modified gravity terms), we have
\begin{equation}
T_{00}\simeq T\simeq\rho,\qquad
T+\Theta=\frac{3}{2}\rho.
\end{equation}
Therefore, from the $00$ component of Eq.~\eqref{fRT82}, we obtain
\begin{equation}
\nabla^2\varphi
=\frac{k\rho}{2}
-\frac{\lambda}{2}\Phi(x)
+\frac{3\lambda}{4}x\Phi'(x).
\end{equation}
Restoring the constant $c$, defining $U=c^2\varphi$, and using Eqs.~\eqref{fRT2} and \eqref{fRT3}, we obtain the Poisson equation of the model in SI units:
\begin{equation}
\nabla^2 U=4\pi G\rho
-\frac{\lambda c^2}{2}
\frac{x^n}{1+x^n}
+\frac{3\lambda nc^2}{4}
\frac{x^n}{(1+x^n)^2}.
\label{fRT83}
\end{equation}
Here, $\rho$ is the mass density of matter and $x\simeq\rho/\rho_{m0}$.

In the high-density limit, $x^n\gg1$, Eq.~\eqref{fRT83} becomes
\begin{equation}
\nabla^2 U\simeq4\pi G\rho-\frac{\lambda c^2}{2}.
\label{fRT84}
\end{equation}
To quantitatively estimate the difference between the Poisson equation of the model and that of Newtonian gravity, we write Eq.~\eqref{fRT83} in the form
\begin{equation}
\nabla^2 U=4\pi G\rho[1+\delta_N(x)].
\end{equation}
Using Eqs.~\eqref{fRT24} and \eqref{fRT26}, we have
\begin{equation}
\delta_N(x)=
-\frac{4\Omega_{\Phi0}}{\Omega_{m0}x}
\frac{x^n(1+x^n-3n/2)}{(1+x^n)^2}.
\label{fRT85}
\end{equation}
In addition, the ratio of the magnitude of the coefficient $f_T$ to the gravitational constant $k$ in the field equation \eqref{fRT7} is
\begin{equation}
\frac{|f_T|}{k}
=\frac{4n\Omega_{\Phi0}}{\Omega_{m0}}
\frac{x^{n-1}}{(1+x^n)^2}.
\label{fRT86}
\end{equation}
It is easy to see that in the limit $x\to\infty$, both quantities $\delta_N(x)$ and $|f_T|/k$ approach zero. Using the value $x_{\odot}\simeq 5.23839\times10^{29}$ given in Eq.~\eqref{x1}, the numerical results for the two scenarios are presented in Table~\ref{fRT87}.

\begin{table}[htbp]
\centering
\caption{Gravitational corrections to several quantities in the present gravity model evaluated at the mean matter density of the Sun.}
\label{fRT87}
\renewcommand{\arraystretch}{1.2}
\begin{tabular}{lcc}
\hline\hline
Quantity & Scenario I & Scenario II\\
\hline
$n$ & $0.16528256$ & $0.67114989$\\
$\lambda\Phi(x_{\odot})/|R|$
& $2.08\times10^{-29}$
& $2.08\times10^{-29}$\\
$|f_T|/k$
& $4.21\times10^{-35}$
& $1.58\times10^{-49}$\\
$\delta_N(x_{\odot})$
& $-2.08\times10^{-29}$
& $-2.08\times10^{-29}$\\
\hline\hline
\end{tabular}
\end{table}

From Table~\ref{fRT87}, we see that, for both scenarios, the direct correction arising from the dependence on $T$ in the Poisson equation under the dust approximation, evaluated at the mean density of the Sun, is of the order of $10^{-29}$. Therefore, at the matter density scale of the Sun, the equation reduces to the Newtonian limit
\begin{equation}
\nabla^2 U\simeq4\pi G\rho.
\end{equation}

To determine the gravitational mass measured outside a static, spherically symmetric source, we use the exact field equation (see Appendix~\ref{fRT120}). With $R_\star$ being the radius of the source and $\epsilon$ being the total energy density in SI units, we define
\begin{equation}
M(r)=\frac{4\pi}{c^2}\int_0^r\epsilon(s)s^2ds,
\qquad M=M(R_\star).
\end{equation}
The mass function associated with the metric component $ g_{11}=-\left( 1-\frac{2Gm(r)}{c^2r}\right)^{-1} $ is
\begin{equation}
m(r)=M(r)+\frac{\lambda c^2}{4G}
\int_0^r\Phi(x(s))s^2ds.
\label{fRT88}
\end{equation}
The quantity $ m(r) $ can be referred to as the total effective mass enclosed within a sphere of radius $ r $. Therefore, the effective gravitational mass is
\begin{equation}
M_{\rm eff}=M+\frac{\lambda c^2}{4G}
\int_0^{R_\star}\frac{x(r)^n}{1+x(r)^n}r^2dr.
\label{fRT89}
\end{equation}
This result does not require the weak-field approximation, a uniform density, or vanishing pressure (see Appendix~\ref{fRT120}). For $\lambda>0$, $n>0$, and $T\geq0$, since $0\leq\Phi(x)=\frac{x^n}{1+x^n}\leq 1$, from \eqref{fRT89} we can easily see that
\begin{equation}
0\leq M_{\rm eff}-M\leq
\frac{\lambda c^2R_\star^3}{12G}. \label{0M}
\end{equation}
The upper bound in \eqref{0M} is obtained by setting $ \Phi=1 $ in \eqref{fRT89}, that is, it is approached when $x^n\gg1$ throughout most of the volume of the source. This approximation is valid for most astrophysical objects, such as the Earth, the Sun, stars, etc.

More generally than \eqref{0M}, from Eq.~\eqref{fRT88} we also obtain a bound for any spherical region inside the source
\begin{equation}
0\leq m(r)-M(r)\leq\frac{\lambda c^2r^3}{12G}.
\end{equation}
Defining the Newtonian gravitational acceleration $g_N(r)=-GM(r)/r^2$ and the quantity $\Delta g_{\rm in}=g_{\rm in}-g_{\rm GR}$, according to Appendix~\ref{fRT120}, for $\Phi\simeq1$ and $|\rho h_T\partial T/\partial\rho|\ll\lambda$, we have
\begin{equation}
\Delta g_{\rm in}(r)\simeq \frac{\lambda c^2r}{6}.
\end{equation}
Therefore, with $\bar\rho(r)=3M(r)/(4\pi r^3)$,
\begin{equation}
\frac{|\Delta g_{\rm in}(r)|}{|g_N(r)|}
\simeq\frac{\lambda c^2r^3}{6GM(r)}
=\frac{\lambda c^2}{8\pi G\bar\rho(r)}.
\label{fRT90}
\end{equation}
This is the direct correction in the high-density region. Since the gravitational accelerations are negative, the positive sign of $\Delta g_{\rm in}$ corresponds to a weakening of the gravitational attraction. Using the mean density of the Sun as an illustrative density scale, the above ratio is approximately $2.08\times10^{-29}$.

In the weak-field limit outside the source,
\begin{equation}
U_{\rm out}(r)=-\frac{GM_{\rm eff}}{r},
\qquad g_{\rm out}(r)=-\frac{GM_{\rm eff}}{r^2}.
\end{equation}
Comparing with $g_N(r)=-GM/r^2$, we can easily see that
\begin{equation}
\frac{|g_{\rm out}-g_N|}{|g_N|}
=\frac{M_{\rm eff}-M}{M}
\leq\frac{\lambda c^2R_\star^3}{12GM}.
\label{fRT91}
\end{equation}
With $M\simeq M_\odot=1.98847\times10^{30}~\mathrm{kg}$ and
$R_\star=R_\odot=6.957\times10^8~\mathrm{m}$, we obtain
\begin{align}
&0\leq M_{\rm eff}-M\lesssim20.7~\mathrm{kg},\nonumber\\
&0\leq\frac{M_{\rm eff}-M}{M}\lesssim1.04\times10^{-29}.
\end{align}
Thus, with the same set of constants $T_0$, $\lambda$, and $n$, the modified gravity term can contribute significantly to the evolution of the Universe, while its direct contribution to the mass function of a source with a mean density comparable to that of the Sun is extremely small.\\

It should be emphasized that the smallness of the
corrections estimated above does not imply that the
relativistic corrections to Newtonian gravity are
negligible. These estimates characterize only the
additional contributions arising from the dependence
of the gravitational Lagrangian on $T$ in the
Newtonian limit, rather than the relativistic
corrections inherent in Einstein's theory.

Since the exact exterior vacuum solution of a static,
spherically symmetric source is the Schwarzschild
solution with the mass parameter $M_{\rm eff}$,
the usual relativistic effects predicted by
Einstein's theory are retained in the vacuum geometry.
In particular, for a test body following a timelike
geodesic, the relativistic advance of the perihelion
per orbital revolution, to leading post-Newtonian
order, is given by
\begin{equation}
\Delta\phi
=\frac{6\pi GM_{\rm eff}}
{c^2a_{\rm orb}(1-e^2)},
\label{perihelion}
\end{equation}
where $a_{\rm orb}$ and $e$ are the semi-major axis
and the eccentricity of the orbit, respectively. At fixed orbital parameters and for the same matter
distribution of the gravitational source, the relative
difference from the corresponding result in Einstein's
theory is
\begin{equation}
\frac{\Delta\phi-\Delta\phi_{\rm GR}}
{\Delta\phi_{\rm GR}}
=\frac{M_{\rm eff}-M}{M}.
\end{equation}
For the Sun, according to the estimate obtained above,
this ratio is at most of the order of $10^{-29}$.

\section{Gravitational waves and their propagation on the cosmological background}
\label{fRT92}

\subsection{\textbf{Gravitational waves and radiation power \label{shdn}}}

Let $h(T)=-\lambda\Phi(x)$, with $x=T/T_0$.
Equation~\eqref{fRT8} can be written exactly in the form
\begin{equation}
G_{\mu\nu}=-kT_{\mu\nu}^{\rm eff},\qquad
T_{\mu\nu}^{\rm eff}=T_{\mu\nu}
-\frac{h}{2k}g_{\mu\nu}
+\frac{h_T}{k}(T_{\mu\nu}+\Theta_{\mu\nu}).
\label{fRT93}
\end{equation}
The Bianchi identity $ \nabla^\mu G_{\mu\nu}=0 $ leads to
\begin{equation}
\nabla^\mu T_{\mu\nu}^{\rm eff}=0,
\label{fRT94}
\end{equation}
without requiring the energy--momentum tensor of ordinary matter to be separately conserved.
According to Eq.~\eqref{fRT9}, with $u^\mu u_\mu=1$,
the effective source of a perfect fluid also takes the form of a perfect fluid:
\begin{align}
T_{\mu\nu}^{\rm eff}&=(\epsilon_{\rm eff}+P_{\rm eff})u_\mu u_\nu-P_{\rm eff}g_{\mu\nu},\\
\epsilon_{\rm eff}&=\epsilon-\frac{h}{2k},\\
P_{\rm eff}&=P+\frac{h-\rho h_T\partial T/\partial\rho}{2k}.
\label{fRT95}
\end{align}
In a true vacuum, $T_{\mu\nu}^{\rm eff}=0$, and $G_{\mu\nu}=0$ reduces to Einstein's field equation.

Consider a weak-field perturbation
\begin{align}
g_{\mu\nu}=\eta_{\mu\nu}+\gamma_{\mu\nu} \label{gmunu}
\end{align}
on the Minkowski background, and define $\bar\gamma_{\mu\nu}=\gamma_{\mu\nu}-\eta_{\mu\nu}\gamma/2$, with $\gamma=\eta^{\alpha\beta}\gamma_{\alpha\beta}$.
In the Lorenz gauge $\partial^\mu\bar\gamma_{\mu\nu}=0$, following the same procedure as in Einstein's theory (see Ref.~\cite{Maggiore2008}), from Eq.~\eqref{fRT93} we obtain the linearized equation
\begin{equation}
\Box_\eta\bar\gamma_{\mu\nu}=-\frac{16\pi G}{c^4}T_{\mu\nu}^{\rm eff},\qquad
\Box_\eta=c^{-2}\partial_t^2-\nabla^2.
\label{fRT96}
\end{equation}
In the vacuum wave zone, we can choose the
transverse-traceless gauge such that \cite{Maggiore2008}
\begin{equation}
\gamma^{0\mu}=0,\qquad
\gamma^{i}{}_i=0,\qquad
\partial^j\gamma_{ij}=0. \label{dks}
\end{equation}
The first condition shows that the metric perturbation
has only spatial components, the second condition
ensures that the metric perturbation is traceless,
and the third condition ensures the transverse nature of
gravitational waves. With these conditions, the metric
perturbation has only two independent degrees of freedom, corresponding
to the two polarization states $+$ and $\times$
of gravitational waves.

In the vacuum region, the transverse-traceless (TT) wave equation is (the definition of the TT projection can be found in Appendix~\ref{fRT132})
\begin{equation}
\Box_\eta\gamma_{ij}^{\rm TT}=0.
\label{fRT97}
\end{equation}
Thus, the propagation speed of gravitational waves is $c_{\rm GW}=c$, with two tensor polarizations and no curvature-induced scalaron mode. In addition, it is easy to see that, with the same initial data and boundary conditions, the dynamical equations of the system of gravitational waves and matter have the same form as those in GR, with $T_{\mu\nu}$ simply replaced by $T^{\rm eff}_{\mu\nu}$.

For an isolated source in the weak-field and slow-motion approximations, whose size is small compared with the wavelength, the effective quadrupole moment formula has the same form as in GR (see Appendix~\ref{fRT132}):
\begin{align}
Q_{ij}^{\rm eff}(t)&=\frac{1}{c^2}\int T_{00}^{\rm eff}(t,\boldsymbol{x})
\left(x_i x_j-\frac13\delta_{ij}r^2\right)d^3x, \label{fRT98}\\
\gamma_{ij}^{\rm TT}(t,\boldsymbol{x})&=-\frac{2G}{c^4D}
\left[\ddot Q_{ij}^{\rm eff}(t-D/c)\right]^{\rm TT}. \label{fRT99}
\end{align}
Here, $D$ is the distance to the source in the wave zone. In addition, the energy--momentum pseudotensor of gravitational waves is
\begin{equation}
t_{\mu\nu}
=\frac{c^4}{32\pi G}
\left\langle
\partial_\mu \gamma_{\alpha\beta}
\partial_\nu \gamma^{\alpha\beta}
\right\rangle= \frac{c^4}{32\pi G}
\left\langle
\partial_\mu \gamma^{TT}_{\alpha\beta}
\partial_\nu \gamma^{TT\alpha\beta}
\right\rangle\label{tmunu}
\end{equation}
with the conditions \eqref{dks}, and the gravitational-wave radiation power of the source is
\begin{align}
\mathcal P_{\rm GW}&=\frac{G}{5c^5}
\left\langle\dddot Q_{ij}^{\rm eff}\dddot Q_{ij}^{\rm eff}\right\rangle.
\label{fRT100}
\end{align}
Here, the brackets $\langle\cdots\rangle$ denote
a local time average over
a time interval $\Delta t$ that is sufficiently large compared with
the oscillation period of gravitational waves but sufficiently small
compared with the characteristic timescale of the variation
of the wave amplitude and the background metric.\\

Since gravitational radiation is determined by the
effective energy--momentum tensor, modifications
to the effective mass distribution and dynamics
of matter sources can lead to differences in the
amplitude and radiated power of gravitational waves
compared with the predictions of general relativity.
If sufficiently large, such differences may provide
observational signatures of the model. The formation of black holes and
their interactions with surrounding matter may
be affected by the trace-dependent modification.
A quantitative investigation of these effects
requires a detailed analysis of the structure
and dynamics of the sources.
The formulas in Section~10.1 provide a starting
point for such studies. Note that the quantity $ T^{\rm eff}_{\mu\nu} $ in this section is a general notation applicable to models of the form $ f(R, T)= R + h(T) $, where $ h(T) $ is an arbitrary nonsingular function and does not necessarily take the form $ h(T)=-\lambda\Phi(x) $.

We now investigate a simpler case that still exhibits significant differences in the evolution of gravitational waves compared with GR, namely, the evolution of gravitational waves propagating on the background of an FLRW Universe.

\subsection{\textbf{Evolution of gravitational waves on the FLRW cosmological background}}

Consider the FLRW metric with tensor perturbations (see Sec.~19.5.1, p.~474 of Ref.~\cite{Maggiore2018}),
\begin{align}
ds^2=c^2dt^2-a^2(t)[\delta_{ij}+\chi_{ij}(t, \boldsymbol{x})]dx^idx^j \label{fRT101}
\end{align}
with $\partial_i\chi_{ij}=0$ and $\delta^{ij}\chi_{ij}=0$.
The purpose of introducing the tensor perturbation $\chi_{ij}$
into the FLRW metric is to investigate the existence and propagation
of gravitational waves on the background of the
expanding Universe. If we use only the exact FLRW metric, which describes a
homogeneous and isotropic spacetime, we
cannot describe the tensor degrees of freedom corresponding to
gravitational waves.

At linear order, pure tensor perturbations do not induce perturbations in the scalar quantities $\epsilon,P,T$. For a perfect fluid without anisotropic stress, the TT part of $\delta T^i{}_{j}^{\rm eff}$ vanishes, since $T^i{}_{j}^{\rm eff}=-P_{\rm eff}\delta^i_j$ in the comoving frame at the order under consideration. Therefore, taking the TT part of Eq.~\eqref{fRT93} for the metric \eqref{fRT101}, we readily obtain (see Sec.~19.5.1, p.~474 of Ref.~\cite{Maggiore2018}, noting that here we neglect the anisotropic stress $ \sigma_{ij} $)
\begin{equation}
\ddot\chi_{ij}+3H\dot\chi_{ij}-\frac{c^2}{a^2}\nabla^2\chi_{ij}=0.
\label{fRT102}
\end{equation}
To obtain Eq.~\eqref{fRT102}, it should be noted that
the background metric and the background matter quantities
satisfy the field equations. Therefore, when
expanding the full field equations,
the zeroth-order terms cancel, and in the
linear approximation (neglecting terms of second and higher orders in $ \chi_{ij} $), we only need to retain
the first-order terms involving $ \chi_{ij} $.

Note that the Laplace operator in Eq.~\eqref{fRT102}
is defined with respect to the comoving coordinates
$\boldsymbol{x}$. In terms of the physical coordinates
$\boldsymbol{\ell}=a(t)\boldsymbol{x}$,
at a given time, we have
\begin{equation}
\nabla_{\boldsymbol{x}}^2
=a^2\nabla_{\boldsymbol{\ell}}^2.
\end{equation}
Therefore,
\begin{equation}
\ddot\chi_{ij}+3H\dot\chi_{ij}-c^2\nabla_{\boldsymbol{\ell}}^2\chi_{ij}=0.
\label{fRT103}
\end{equation}
From the coefficient of the physical gradient term and that
of the second-order time derivative in
Eq.~\eqref{fRT103}, we determine the propagation speed
of gravitational waves measured by a comoving
observer to be
\begin{equation}
c_{\rm GW}=c.
\end{equation}
The term $3H\dot{\chi}_{ij}$ is the
Hubble friction term, which describes the effect
of cosmic expansion on the evolution of
the amplitude of gravitational waves. This term has the same form
as in general relativity and does not change
the characteristic propagation speed of gravitational waves.

In the gravitational-wave propagation equation \eqref{fRT102} (or equivalently \eqref{fRT103}), the difference between the present gravity model and the $\Lambda$CDM model arises solely
from the different expansion histories of the Universe,
characterized by the different expressions for the Hubble parameter $H(a)$ (and, of course, the scale factor $a(t)$) in the two theories.

Unlike a general $f(R)$ theory, in which the
curvature dependence can modify the tensor damping
term, the present model has $f_R=1$ identically.
Thus, in the absence of a TT matter source, the
differences from the reference $\Lambda$CDM model
arise through the background functions $a(t)$ and
$H(t)$ rather than through an additional damping
term. Nevertheless, as shown below, the present
gravity model can still lead to significant
differences in the evolution of gravitational waves
compared with the $\Lambda$CDM model.

Equation~\eqref{fRT102} does not depend on the initial origin of the tensor perturbations. Therefore, in the linear approximation on a spatially flat FLRW background and when the TT part of the effective source vanishes, this equation describes the free propagation of gravitational waves regardless of their generation mechanism: from astrophysical sources, from the inflationary epoch, or from other physical processes in the early Universe after the source has ceased to operate. The differences between the sources are reflected in the initial or boundary conditions of the perturbations. In this section, we investigate only the evolution of primordial gravitational waves after their generation, without considering the mechanism of their generation during inflation. We retain the radiation component in Eq.~\eqref{fRT27}, but neglect the anisotropic stress of free-streaming neutrinos and other tensor sources. This is an approximation rather than a complete calculation of the primordial gravitational-wave spectrum.

In the wave equation~\eqref{fRT102}, we expand the tensor perturbation in the form
\begin{equation}
\chi_{ij}(t,\boldsymbol x)=\sum_{s=+,\times}\int\frac{d^3K}{(2\pi)^3}
 e^s_{ij}(\boldsymbol K)\chi_K^s(t)e^{i\boldsymbol K\cdot\boldsymbol x},
\end{equation}
where $\boldsymbol{K}$ is the comoving wave vector, $K=|\boldsymbol K|$, and
$s=+,\times$ denotes the two independent polarization states, while $ e^s_{ij} $ are the polarization tensors.\\ Since $\nabla^2 e^{i\boldsymbol K\cdot\boldsymbol x}=-K^2e^{i\boldsymbol K\cdot\boldsymbol x}$, it is easy to see that Eq.~\eqref{fRT102} becomes the equation for each tensor mode
\begin{equation}
\ddot\chi_K^s +3H\dot\chi_K^s +\frac{c^2K^2}{a^2}\chi_K^s =0.
\label{fRT110}
\end{equation}
We see that the two polarization states $ s $ obey the same equation. Therefore, in the following equations, when using Eq.~\eqref{fRT110}, we omit the index $ s $. We now express the amplitude of each tensor mode in the form
\begin{equation}
\chi_K(t)=\chi_K^{\rm prim}X_K(t), \label{fRT111}
\end{equation}
where $\chi_K^{\rm prim}$ is the primordial amplitude
of the tensor mode, which depends only on the comoving
wavenumber $K$ and is independent of time,
while $X_K(t)$ is the tensor transfer function describing
the time evolution of this mode. Assuming that primordial gravitational waves are generated at time $t_i$, we can choose the initial conditions as
\begin{equation}
X_K(t_i)=1,\qquad
\dot{X}_K(t_i)\simeq0.
\label{fRT115}
\end{equation}

Using Eq.~\eqref{fRT111} and taking into account the deceleration parameter~\eqref{fRT29}, Eq.~\eqref{fRT110} becomes
\begin{equation}
\frac{d^2X_K}{da^2}+\frac{3-q}{a}\frac{dX_K}{da}+
\frac{c^2K^2}{a^4H^2}X_K=0. \label{fRT112}
\end{equation}
In addition, if we use the variable $N=\ln a$, we obtain
\begin{equation}
\frac{d^2X_K}{dN^2}+(2-q)\frac{dX_K}{dN}
+\frac{c^2K^2}{a^2H^2}X_K=0.
\end{equation}
Equation~\eqref{fRT112}, together with the exact expressions~\eqref{fRT27} and~\eqref{fRT30}, determines the evolution of each tensor mode.

To investigate the evolution of tensor modes
relative to the Hubble scale, we define the dimensionless
quantity
\begin{equation}
\xi_K(t)=\frac{cK}{aH(a)},
\label{fRT113}
\end{equation}
The condition $\xi_K\ll1$ corresponds to a wave mode lying well outside the Hubble scale, with wavelength $ \lambda \gg R_H $. The condition $\xi_K\gg1$ corresponds to a wave mode lying well inside the Hubble scale, with wavelength $ \lambda \ll R_H $. Note that the physical Hubble radius is $R_H^{\rm phys}= c/H $, which is the radius at which the physical recession velocity equals $ c $, while the comoving Hubble radius is $R^{\rm com}_H= c/aH $. Since $\boldsymbol{K}$ is the comoving wave vector, the comoving wavelength is $ \lambda_{\rm com}=2\pi/K $, and the physical wavelength is $ \lambda_{\rm phys}=2\pi a/K $.

When $\xi_K\ll1$, it is easy to see that the solution of Eq.~\eqref{fRT110}, obtained by neglecting the last term on the left-hand side, is
\begin{equation}
\chi_K(t)\simeq C_1(K)
+C_2(K)\int\frac{dt'}{a^3(t')},
\label{fRT114}
\end{equation}
where $C_1(K)$ and $C_2(K)$ are integration constants
for each mode $K$, which depend on the initial conditions. The above solution consists of a constant mode and a
second mode, which can easily be seen to be a decaying mode.

Conversely, when $\xi_K\gg1$, in the short-wavelength approximation, the solution of Eq.~\eqref{fRT110} takes the form (see Appendix~\ref{fRT176})
\begin{equation}
\chi_K\simeq\frac{A_K}{a}\cos\left(cK\int\frac{dt}{a}+\varphi_K\right).
\label{fRT116}
\end{equation}
Here, $ A_K $ is an integration constant for the mode $ K $, which depends on the initial conditions. Thus, from Eq.~\eqref{fRT116}, we see that the oscillation amplitude decreases in proportion to $a^{-1}$, while the phase depends on the expansion history.\\

The limiting solutions \eqref{fRT114} and \eqref{fRT116} are standard properties of free tensor perturbations on an expanding background \cite{Boyle:2005se, Maggiore2018}. The question addressed here is which of these limits is realized in the distant future of each scenario, given that the dark energy density tends to zero in both cases.

For the two scenarios under consideration, in the distant future, from Eq.~\eqref{fRT43} we have
\begin{equation}
\xi_K(a)\simeq\frac{cK}{H_0\sqrt{2\Omega_{\Phi0}}}a^{3n/2-1}.
\label{fRT117}
\end{equation}
In Scenario I, $n_{\rm I}=0.16528256<2/3$, so $\xi_K\to0$ as $a\to\infty$. Using Eq.~\eqref{fRT63} in Eq.~\eqref{fRT114}, we see that the solution gradually approaches a time-independent constant, $ \chi_K(t)\to C_1(K) $, as in the $\Lambda$CDM model, although $H\to0$ rather than approaching a positive constant as in the $\Lambda$CDM model. Thus, the amplitude of gravitational waves tends to a constant (the wave curve asymptotically becomes a horizontal line).

Conversely, in Scenario II, $n_{\rm II}=0.67114989>2/3$, so $\xi_K\to\infty$ for all $K>0$. The solution is then given by Eq.~\eqref{fRT116}, and the oscillation amplitude of gravitational waves decreases in proportion to $a^{-1}$.

From Eq.~\eqref{fRT117}, it is also easy to see that all modes with finite and positive comoving wavenumbers eventually lie well inside the Hubble radius ($ \xi_K(a) \gg 1 $) in Scenario II, whereas they eventually lie outside the Hubble radius ($ \xi_K(a) \ll 1 $) in Scenario I and in the $\Lambda$CDM model. This difference is a direct consequence of the transition from accelerated expansion to decelerated expansion in Scenario II. However, the exponent $3n_{\rm II}/2-1\simeq0.00672$ is very small, so this process can occur very slowly.

In addition, it is easy to see that
the evolution of the quantity $ \xi_K(a) $ is determined
directly by the deceleration parameter:
\begin{equation}
\frac{d\ln\xi_K}{d\ln a}=q(a).
\end{equation}
Therefore, the transitions between the phases of
accelerated and decelerated expansion directly affect
the Hubble-scale crossing
of tensor modes.\\

For numerical calculations, in which the radiation contribution is retained, and for comparison with the $\Lambda$CDM model, we adopt the same physical densities of matter and radiation at the present time. That is, in addition to the assumption~\eqref{fRT58}, we also have
\begin{equation}
H_0^2\Omega_{r0}=(H_0^{\Lambda\mathrm{CDM}})^2\Omega_{r0}^{\Lambda\mathrm{CDM}},
\label{fRT119}
\end{equation}
 with $\Omega^{\Lambda\mathrm{CDM}}_{r0}=9.2\times10^{-5}$, estimated from the Planck cosmological parameters \cite{Planck:2018vyg} by including photons and neutrinos in the relativistic approximation. We then have $\Omega_{\Phi0}=1-\Omega_{m0}-\Omega_{r0}$, while for the reference model, $\Omega_{\Lambda0}=1-\Omega_{m0}^{\Lambda\mathrm{CDM}}-\Omega_{r0}^{\Lambda\mathrm{CDM}}$. In the limit $a\to0$ of the matter--radiation background solution under consideration, the dark energy contribution becomes negligible and $H/H_{\Lambda\mathrm{CDM}}\to1$. Therefore,  for the same initial conditions, the evolution of the modes in the early Universe is approximately the same for all three models.

\begin{figure}[htbp]
    \centering
    \caption{\textit{Evolution of the tensor transfer function
    $X_K(a)=\chi_K(a)/\chi_K^{\rm prim}$
    for the comoving wavenumber
    $K=10^{-3}\,\mathrm{Mpc}^{-1}$ in Scenario I
    (blue solid curve), Scenario II (red dashed curve),
    and the $\Lambda$CDM model (black dash-dotted curve).
    In the early universe, the transfer function remains
    nearly constant at unity while the mode is outside
    the Hubble scale. After entering the Hubble scale,
    the mode oscillates with a decreasing amplitude.
    The small-amplitude oscillations at late times
    are not clearly resolved in the main panel
    because of the scale of the vertical axis.
    The inset therefore magnifies the future evolution
    over the interval $1\leq a\leq10^2$, clearly
    revealing the different behaviors of the three models.
    In Scenario I and the $\Lambda$CDM model, the curves
    become nearly horizontal as the mode exits the
    Hubble scale again and the transfer function
    approaches different nonzero constant values.
    In contrast, in Scenario II, the mode remains
    inside the Hubble scale and continues to oscillate
    with a decreasing amplitude, which asymptotically
    scales as $a^{-1}$.
    These numerical results are consistent with the
    analytical predictions discussed in the text.
    The vertical dotted line in the main panel indicates
    the present epoch ($a=1$), while the horizontal
    dotted lines correspond to $X_K=0$.}}
    \includegraphics[width=1.02\linewidth]
    {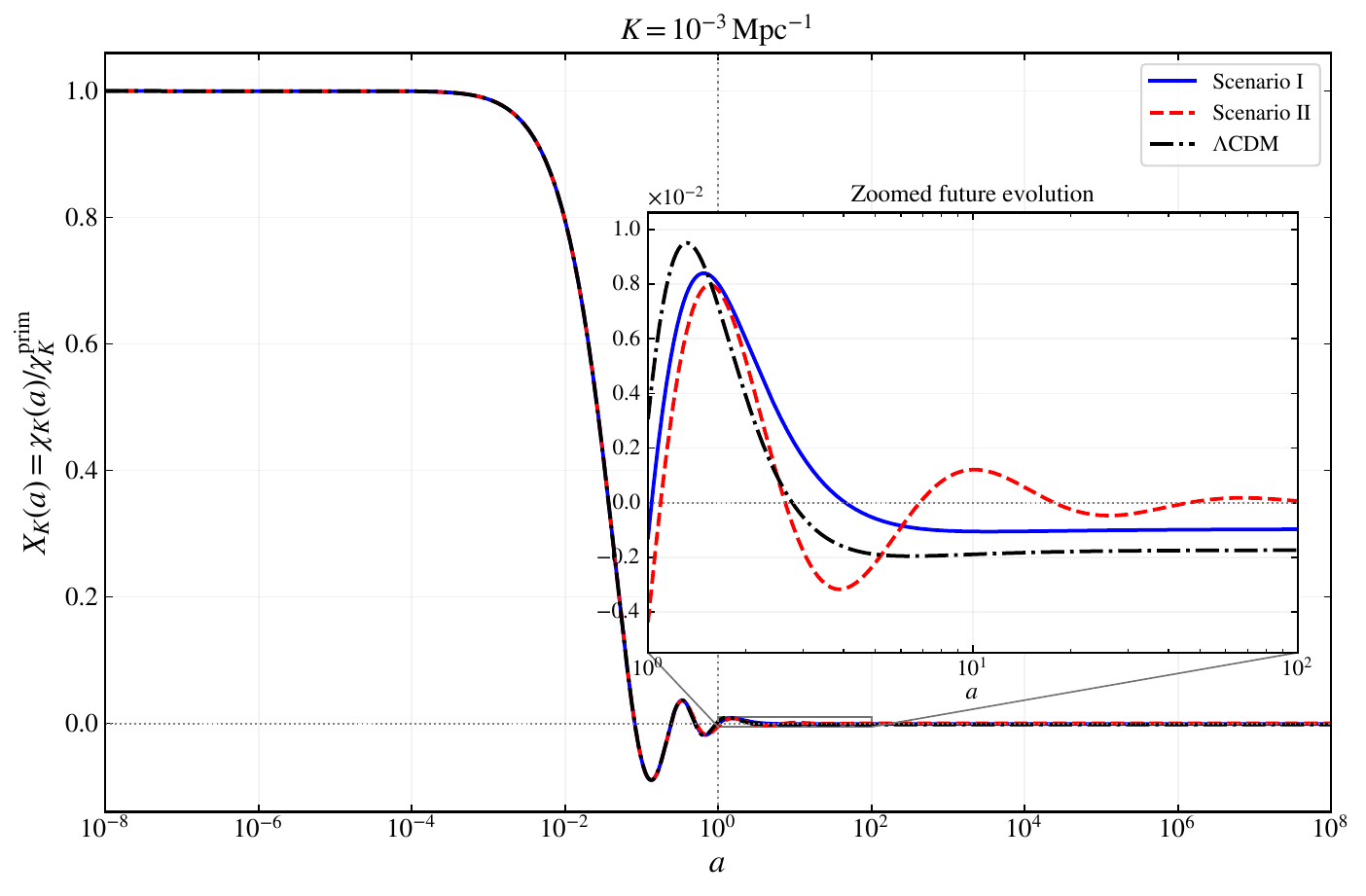}
    \label{fig:tensor_transfer}
\end{figure}

The numerical results for the evolution of the tensor transfer function $X_K(a)$ according to Eq.~\eqref{fRT112} with the initial conditions \eqref{fRT115} are presented in Fig.~\ref{fig:tensor_transfer}. The initial epoch is chosen at $ a_i=10^{-8} $, corresponding to $ N_i=-18.42068 $. The asymptotic behaviors of these numerical results are consistent with the analytical predictions presented above. Detailed discussions of the numerical results and their physical implications are presented in the caption of Fig.~\ref{fig:tensor_transfer}.

The above results show that the weakening of dark energy
can lead to significant differences in the evolution history
of tensor modes compared with the $\Lambda$CDM model.
In particular, in the distant future, the tensor modes in
Scenario I approach constant values, as in
the $\Lambda$CDM model, whereas in Scenario II,
they continue to oscillate with an amplitude envelope decreasing
in proportion to $a^{-1}$.
The calculation of the tensor power spectrum and the gravitational-wave energy density spectrum, as well as comparisons with observational data,
is left for future studies.

\section{Discussion and Conclusions}

In this study, we have proposed an $f(R,T)$ gravity model in which $T$ is simply the trace of the energy--momentum tensor of standard matter, without introducing additional exotic scalar fields. The modified gravity term acts as a dark energy component whose density decreases monotonically with time and approaches zero in the distant future. The rate at which the dark energy density decreases, as well as the evolution of the Universe, depends on the value of the exponent $n$ in the gravitational Lagrangian.

Using both analytical and numerical methods, we have demonstrated two possible scenarios of cosmic evolution. In both scenarios, the Universe undergoes a transition from decelerated expansion in the past to accelerated expansion at late times. However, while the Universe undergoes accelerated expansion forever in Scenario I, in Scenario II, the Universe undergoes a transition to decelerated expansion approximately 66.3 billion years from the present time. In both scenarios, the Universe continues to expand forever, but both the Hubble parameter and the dark energy density approach zero in the distant future, unlike in the $\Lambda$CDM model.

Comparisons of the Hubble parameter $H(z)$ and the transition redshift from decelerated expansion to accelerated expansion with observational data show better agreement of Scenario I with some measurements, but there is not yet sufficient evidence to rule out Scenario II. In addition, by investigating the effective Hubble constant $H_{0,\mathrm{eff}}(z)$, we have demonstrated the potential of both scenarios to alleviate the Hubble tension through modifications to the dynamics of the Universe mainly at late times.

The present values of the dark energy equation-of-state
parameter in Scenario I, Scenario II, and the $\Lambda$CDM
model deviate from the central value of $w_0$ inferred
from DESI DR2 data combined with CMB data within the
framework of the CPL parameterization by approximately
$2.37\sigma$, $1.16\sigma$, and $2.76\sigma$, respectively.
Thus, considering this quantity alone, Scenario II gives
a result closer to the central value inferred from
observational data. The decrease in the dark energy
density in both scenarios at low redshifts is also
qualitatively consistent with the results reconstructed
from observational data.
However, unlike some reconstruction results
\cite{Li:2025ops}, which suggest that the dark energy
density reaches a maximum at $z\simeq0.5$ and that
$w_{\mathrm{DE}}$ crosses the phantom divide,
in our model, the dark energy density decreases
monotonically with time and $w_{\mathrm{DE}}>-1$
throughout the expansion of the Universe.
These properties are qualitatively consistent with
the findings of Ref.~\cite{Gialamas:2025pwv},
which indicate that the observational evidence for
the weakening of dark energy at late times is
stronger than that for phantom behavior, and that
dark energy models without a phantom phase remain
compatible with observational data at the $2\sigma$
confidence level.

From the exact field equation, we have obtained the general expression for the effective gravitational mass of a static, spherically symmetric matter source that can be matched to the Schwarzschild vacuum solution. We have also demonstrated the consistency of this result with the weak-field limit. The direct relative correction to Newtonian gravity at the characteristic matter density of the Sun is of the order of $10^{-29}$. Thus, although the model gives significant corrections to the dynamics of the Universe at late times, the direct corrections to gravity in high-density matter environments are very small.

For gravitational waves on the FLRW cosmological background, we have demonstrated that the evolution equation for tensor perturbations has the same form as in GR when anisotropic stress is neglected, and that the propagation speed of gravitational waves is equal to the speed of light in vacuum. However, owing to the differences in the dynamics of the background Universe, the evolution of primordial gravitational waves in the distant future is qualitatively different in the two scenarios. In Scenario I, the tensor modes exit the Hubble scale and the wave amplitudes approach constant values, as in the $\Lambda$CDM model. In contrast, in Scenario II, the tensor modes eventually lie well inside the Hubble scale and continue to oscillate with an amplitude envelope decreasing in inverse proportion to the scale factor $a(t)$. The numerical results are consistent with the analytical predictions.

The results obtained show that the weakening of dark energy can not only change the future evolution of the Universe but also lead to qualitatively different behaviors in the evolution of primordial gravitational waves. In general, the results obtained in Scenario I are closer to those of the $\Lambda$CDM model than those obtained in Scenario II. However, for some physical quantities, Scenario II gives results closer to the central values inferred from observational data.

\section*{Acknowledgement}
This research is funded by the National Foundation for Science and Technology Development (NAFOSTED) of Vietnam under contract No. 103.01-2025.23.

\appendix

\section{Effective gravitational mass of a static, spherically symmetric source}
\label{fRT120}

In this appendix, we determine the effective gravitational mass from the exact field equation and then check its consistency with the weak-field limit. We assume that the source has a regular center, satisfies $T\geq0$, and can be matched to the Schwarzschild vacuum region. Separate conservation of the matter energy--momentum tensor is not imposed.

\subsection{Mass function from the exact field equation}

Let $h(T)=-\lambda\Phi(T/T_0)$ and $h_T=dh/dT$. In SI units, $k=8\pi G/c^4$, $\epsilon$ and $P$ have units of energy density, while $\rho$ is the rest mass density. Consider the metric
\begin{equation}
ds^2=e^{a(r)}c^2dt^2-e^{b(r)}dr^2-r^2d\Omega^2.
\end{equation}
According to Eqs.~\eqref{fRT8}, \eqref{fRT10}, and \eqref{fRT11}, the field equation can be written in the form of Einstein's field equation but with the effective energy density and pressure
\begin{align}
\epsilon_{\rm eff}&=\epsilon-\frac{h(T)}{2k},\\
P_{\rm eff}&=P+\frac{h(T)}{2k}
-\frac{\rho h_T}{2k}\frac{\partial T}{\partial\rho}.
\label{fRT121}
\end{align}
Here, $T=\epsilon-3P$.

We define the mass function $m(r)$ by
\begin{equation}
e^{-b(r)}=1-\frac{2Gm(r)}{c^2r}.
\end{equation}
The temporal component of the Einstein tensor is
\begin{equation}
G^0{}_0=-\frac{1}{r^2}\frac{d}{dr}
\left[r(1-e^{-b})\right].
\end{equation}
Since $T^0{}_0+\Theta^0{}_0=0$, the field equation gives
\begin{equation}
\frac{dm}{dr}=\frac{4\pi r^2}{c^2}\epsilon_{\rm eff}
=\frac{4\pi r^2}{c^2}\epsilon
+\frac{\lambda c^2}{4G}r^2\Phi(x).
\label{fRT122}
\end{equation}
With $m(0)=0$, integrating this equation gives
\begin{align}
&m(r)=M(r)+\frac{\lambda c^2}{4G}
\int_0^r\Phi(x(s))s^2ds, \nonumber\\
&M(r)=\frac{4\pi}{c^2}\int_0^r\epsilon(s)s^2ds. \label{Mx}
\end{align}
The quantity $ m(r) $ can be referred to as the total effective mass enclosed within a sphere of radius $ r $.\\

In the vacuum region, using the continuous extension of the field equation as presented in Section~\ref{fRT79}, we have $G_{\mu\nu}=0$. The exterior solution is the Schwarzschild solution with the mass parameter $M_{\rm eff}$. The matching conditions at $r=R_\star$ require
\begin{equation}
M_{\rm eff}=m(R_\star),\qquad P_{\rm eff}(R_\star)=0.
\label{fRT123}
\end{equation}
Therefore, according to Eq.~\eqref{Mx}, we have
\begin{equation}
M_{\rm eff}=M+\frac{\lambda c^2}{4G}
\int_0^{R_\star}\Phi(x(r))r^2dr,
\label{fRT124}
\end{equation}
with $M=M(R_\star)$.

If $\epsilon$, $P$, and $\rho$ continuously approach zero at the surface, with $T\simeq\rho c^2$ and $\partial T/\partial\rho\to c^2$, then $h\to0$ and $\rho h_T\partial T/\partial\rho\to0$. In this case, $P_{\rm eff}\to0$ if $P\to0$. Note that if the surface density is nonzero, the condition $P=0$ is generally not equivalent to $P_{\rm eff}=0$.

\subsection{Consistency with the weak-field limit}

The radial component of the exact field equation gives
\begin{equation}
\frac{a'}{2}=
\frac{G}{c^2}\frac{m+4\pi r^3P_{\rm eff}/c^2}
{r^2(1-2Gm/(c^2r))}.
\end{equation}
Setting $e^a\simeq1+2U/c^2$ and taking the weak-field limit, we have
\begin{equation}
U'(r)\simeq\frac{Gm(r)}{r^2}
+\frac{4\pi G}{c^2}rP_{\rm eff}(r).
\label{fRT125}
\end{equation}
In the high-density region, if $\Phi\simeq1$ and
$|\rho h_T\partial T/\partial\rho|\ll\lambda$, we have
$P_{\rm eff}\simeq P-\lambda/(2k)$. The above equation becomes
\begin{equation}
U'(r)\simeq\frac{GM(r)}{r^2}
+\frac{4\pi G}{c^2}rP(r)-\frac{\lambda c^2r}{6}. \label{fRT126}
\end{equation}
When the matter pressure is neglected, it is easy to see that this result is consistent with the Poisson equation \eqref{fRT84} in the high-density region. This can readily be seen by expressing the operator $ \nabla^2U(r) $ in Eq.~\eqref{fRT84} in spherical coordinates and then integrating the equation to obtain the solution in the form of Eq.~\eqref{fRT126} (neglecting the pressure). However, the pressure cannot be neglected when matching to the vacuum region at the accuracy of the term containing $\lambda$.

Note that $ g(r)=-U'(r) $. To isolate the direct correction introduced by the model, we compare with the GR expression for the same energy density and pressure profiles at the same weak-field order:
\begin{equation}
g_{\rm GR}(r)\simeq-\frac{GM(r)}{r^2}-\frac{4\pi G}{c^2}rP(r).
\end{equation}
Let $g_{\rm in}=-U'$ and $\Delta g_{\rm in}=g_{\rm in}-g_{\rm GR}$. From Eqs.~\eqref{fRT121}, \eqref{fRT122}, and \eqref{fRT125}, at the weak-field order under consideration, we obtain
\begin{align}
\Delta g_{\rm in}(r)\simeq{}&-\frac{\lambda c^2}{4r^2}\int_0^r\Phi(x(s))s^2ds\nonumber\\
&+\frac{\lambda c^2r}{4}\left[\Phi(x)-\frac{\rho}{T_0}\Phi'(x)\frac{\partial T}{\partial\rho}\right].
\label{fRT127}
\end{align}
In the high-density saturation limit, $x^n\gg1$, with $x=T/T_0$, if $\Phi\simeq1$ throughout the spherical region under consideration and $|\rho h_T\partial T/\partial\rho|\ll\lambda$, this expression gives
\begin{equation}
\Delta g_{\rm in}(r)\simeq \frac{\lambda c^2r}{6},
\qquad
\frac{|\Delta g_{\rm in}(r)|}{|g_N(r)|}\simeq\frac{\lambda c^2r^3}{6GM(r)}.
\end{equation}
Here, the Newtonian gravitational acceleration is $g_N(r)=-GM(r)/r^2$. The usual post-Newtonian terms are not assumed to be smaller than the correction containing $\lambda$; the comparison only isolates the direct contribution at the same order of approximation and for the same matter distribution. Outside the saturation regime, the full expression \eqref{fRT127} must be retained. This is the acceleration derived from the metric and does not include any additional force arising from the possible nonconservation of the matter energy--momentum tensor.

Specifically, at the surface satisfying Eq.~\eqref{fRT123}, the effective pressure term in Eq.~\eqref{fRT125} vanishes. Therefore,
\begin{equation}
U'(R_\star)\simeq\frac{GM_{\rm eff}}{R_\star^2},
\end{equation}
which is consistent with the exterior Schwarzschild solution. In the weak-field vacuum region,
\begin{equation}
U_{\rm out}(r)=-\frac{GM_{\rm eff}}{r},
\qquad
g_{\rm out}(r)=-\frac{GM_{\rm eff}}{r^2}.
\label{fRT128}
\end{equation}
The weak-field expressions are used only to check consistency at the corresponding order of approximation; the mass in Eq.~\eqref{fRT124} is determined from the exact field equation.

\subsection{Numerical estimate for the Sun}

For $n>0$ and $x\geq0$, we have $0\leq\Phi(x)\leq1$. Therefore, the maximum value of the integral in Eq.~\eqref{fRT124} is obtained by setting $ \Phi =1 $, and hence
\begin{equation}
0\leq M_{\rm eff}-M\leq\frac{\lambda c^2R_\star^3}{12G}.
\end{equation}
Similarly, for any $0<r\leq R_\star$ with $M(r)>0$,
\begin{equation}
0\leq\frac{m(r)-M(r)}{M(r)}\leq\frac{\lambda c^2r^3}{12GM(r)}.
\end{equation}
This inequality applies to the mass function, not to the acceleration derived from the metric inside the source.
In the high-density saturation limit, we obtain
\begin{equation}
M_{\rm eff}\simeq M+\frac{\lambda c^2R_\star^3}{12G}.
\label{fRT129}
\end{equation}
Defining $\bar\rho=3M/(4\pi R_\star^3)$ and
$\rho_{\rm crit,0}=3H_0^2/(8\pi G)$, and using Eq.~\eqref{fRT26} after restoring $c$, we obtain
\begin{equation}
0\leq\frac{M_{\rm eff}-M}{M}
\leq\frac{\lambda c^2}{16\pi G\bar\rho}
=\frac{2\Omega_{\Phi0}\rho_{\rm crit,0}}{\bar\rho}.
\label{fRT130}
\end{equation}
This bound does not depend on the particular value of $n>0$ and does not require a uniform density.

Using $\lambda=5.46618\times10^{-52}~\mathrm{m^{-2}}$,
$M\simeq1.98847\times10^{30}~\mathrm{kg}$,
$R_\star=6.957\times10^8~\mathrm{m}$,
$G=6.67259\times10^{-11}~\mathrm{m^3\,kg^{-1}\,s^{-2}}$
and $c=299792458~\mathrm{m/s}$, we obtain
\begin{equation}
0\leq M_{\rm eff}-M\lesssim20.7~\mathrm{kg},
\qquad
\frac{M_{\rm eff}-M}{M}\lesssim1.04\times10^{-29}.
\label{fRT131}
\end{equation}
For the exterior region, $|g_{\rm out}-g_N|/|g_N|=(M_{\rm eff}-M)/M$ at Newtonian order, with $g_N=-GM/r^2$.

\section{Derivation of the quadrupole radiation formula for gravitational waves}
\label{fRT132}

The corresponding general-relativistic formulas for Eqs.~\eqref{fRT98}, \eqref{fRT99}, \eqref{tmunu}, and \eqref{fRT100} can be found in Ref.~\cite{Maggiore2008}. In the present model, analogous expressions are obtained using the effective energy--momentum tensor $T^{\rm eff}_{\mu\nu}$ within the weak-field and slow-motion approximations considered here. To clarify this result and the notation for the transverse-traceless (TT) component, we derive Eqs.~\eqref{fRT98} and \eqref{fRT99} below.

\subsection{Retarded solution of the gravitational-wave equation}

In the weak gravitational field limit, the spacetime metric
is expressed in the form
\begin{equation}
g_{\mu\nu}=\eta_{\mu\nu}+\gamma_{\mu\nu},
\qquad
|\gamma_{\mu\nu}|\ll 1,
\label{fRT133}
\end{equation}
where
$\eta_{\mu\nu}=\mathrm{diag}(1,-1,-1,-1)$
is the Minkowski metric and $\gamma_{\mu\nu}$
is the metric perturbation.

We define the trace-reversed perturbation
\begin{equation}
\bar{\gamma}_{\mu\nu}
=\gamma_{\mu\nu}
-\frac{1}{2}\eta_{\mu\nu}\gamma,
\qquad
\gamma=\eta^{\alpha\beta}\gamma_{\alpha\beta}.
\label{fRT134}
\end{equation}

Taking the trace of both sides of Eq.~(\ref{fRT134}), we obtain
\begin{equation}
\bar{\gamma}
=\eta^{\mu\nu}\bar{\gamma}_{\mu\nu}
=-\gamma.
\end{equation}

Therefore, the inverse transformation takes the form
\begin{equation}
\gamma_{\mu\nu}
=\bar{\gamma}_{\mu\nu}
-\frac{1}{2}\eta_{\mu\nu}\bar{\gamma}.
\label{fRT135}
\end{equation}

In the Lorenz gauge,
\begin{equation}
\partial^\mu\bar{\gamma}_{\mu\nu}=0,
\end{equation}
the linearized field equation is written in the form
\begin{equation}
\Box_\eta\bar{\gamma}_{\mu\nu}
=-\frac{16\pi G}{c^4}T_{\mu\nu}^{\rm eff},
\label{fRT136}
\end{equation}
where
\begin{equation}
\Box_\eta
=\eta^{\alpha\beta}\partial_\alpha\partial_\beta
=\frac{1}{c^2}\frac{\partial^2}{\partial t^2}
-\nabla^2
\end{equation}
is the d'Alembert operator on the Minkowski background.

The effective energy--momentum tensor
is defined by
\begin{equation}
T_{\mu\nu}^{\rm eff}
=T_{\mu\nu}
-\frac{h(T)}{2k}g_{\mu\nu}
+\frac{h_T(T)}{k}
\left(T_{\mu\nu}+\Theta_{\mu\nu}\right),
\label{fRT137}
\end{equation}
with $k=8\pi G/c^4$.

The retarded solution of Eq.~(\ref{fRT136}),
with the condition that there are no incoming waves from infinity, is given by
\begin{equation}
\bar{\gamma}_{\mu\nu}(t,\boldsymbol{x})
=-\frac{4G}{c^4}
\int
\frac{
T_{\mu\nu}^{\rm eff}
\left(t_{\rm ret},\boldsymbol{x}'\right)
}{
|\boldsymbol{x}-\boldsymbol{x}'|
}
\,d^3x',
\label{fRT138}
\end{equation}
where
\begin{equation}
t_{\rm ret}
=t-\frac{|\boldsymbol{x}-\boldsymbol{x}'|}{c}
\end{equation}
is the retarded time.

Let $L$ be the characteristic size of the source,
$D=|\boldsymbol{x}|$ be the distance from the source
to the observation point, and
\begin{equation}
\hat{\boldsymbol{n}}
=\frac{\boldsymbol{x}}{D}
\end{equation}
be the unit vector along the direction of wave propagation.

In the far zone, $D\gg L$, we have the expansion
\begin{equation}
|\boldsymbol{x}-\boldsymbol{x}'|
=D-\hat{\boldsymbol{n}}\cdot\boldsymbol{x}'
+\mathcal{O}\left(\frac{L^2}{D}\right).
\end{equation}

If the characteristic wavelength of gravitational radiation
is much larger than the size of the source,
then at leading quadrupole order, we can use
the approximations
\begin{equation}
\frac{1}{|\boldsymbol{x}-\boldsymbol{x}'|}
\simeq\frac{1}{D},
\qquad
t_{\rm ret}\simeq t-\frac{D}{c}.
\end{equation}

Let
\begin{equation}
t_D=t-\frac{D}{c}.
\end{equation}

The spatial components of the solution
(\ref{fRT138}) then become
\begin{equation}
\bar{\gamma}_{ij}(t,\boldsymbol{x})
\simeq-\frac{4G}{c^4D}
\int T_{ij}^{\rm eff}
(t_D,\boldsymbol{x}')\,d^3x'.
\label{fRT139}
\end{equation}

\subsection{Relation between the effective energy--momentum tensor
and the quadrupole moment}

The exact field equation of the model
can be written in the form
\begin{equation}
G_{\mu\nu}=-kT_{\mu\nu}^{\rm eff}.
\end{equation}

From the Bianchi identity
$\nabla_\mu G^{\mu\nu}=0$, we obtain
\begin{equation}
\nabla_\mu T_{\rm eff}^{\mu\nu}=0.
\label{fRT140}
\end{equation}

At linear order on the Minkowski background,
with the effective source treated consistently
at the corresponding order of approximation, Eq.~(\ref{fRT140})
becomes
\begin{equation}
\partial_\mu T_{\rm eff}^{\mu\nu}=0.
\label{fRT141}
\end{equation}

With the convention $x^0=ct$, Eq.~(\ref{fRT141})
gives
\begin{equation}
\frac{\partial T_{\rm eff}^{00}}{\partial t}
=-c\partial_k T_{\rm eff}^{k0},
\label{fRT142}
\end{equation}
and
\begin{equation}
\frac{\partial T_{\rm eff}^{0i}}{\partial t}
=-c\partial_k T_{\rm eff}^{ki}.
\label{fRT143}
\end{equation}

We define the second moment of the effective
energy distribution by
\begin{equation}
I_{ij}^{\rm eff}(t)
=\frac{1}{c^2}
\int T_{\rm eff}^{00}(t,\boldsymbol{x}')
x'_i x'_j\,d^3x'.
\label{fRT144}
\end{equation}

Here, the spatial indices of the coordinates
$\boldsymbol{x}'$ are understood with respect to the
Euclidean metric $\delta_{ij}$.

Taking the time derivative of Eq.~(\ref{fRT144}) and using
Eq.~(\ref{fRT142}), we obtain
\begin{align}
\dot{I}_{ij}^{\rm eff}
&=\frac{1}{c^2}
\int
\frac{\partial T_{\rm eff}^{00}}{\partial t}
x'_i x'_j\,d^3x'
\nonumber\\
&=-\frac{1}{c}
\int
\partial'_k T_{\rm eff}^{k0}
x'_i x'_j\,d^3x'.
\label{fRT145}
\end{align}

Integration by parts gives
\begin{align}
\dot{I}_{ij}^{\rm eff}
={}&-\frac{1}{c}
\oint_{\partial V}
T_{\rm eff}^{k0}x'_i x'_j\,dS'_k
\nonumber\\
&+\frac{1}{c}
\int_V T_{\rm eff}^{k0}
\partial'_k(x'_i x'_j)\,d^3x'.
\end{align}

For an isolated source with a localized matter
distribution, or one that decreases sufficiently rapidly at infinity,
the surface integral vanishes when the integration
region encloses the entire source.

Using the relation
\begin{equation}
\partial'_k(x'_i x'_j)
=\delta_{ki}x'_j+\delta_{kj}x'_i,
\end{equation}
we obtain
\begin{equation}
\dot{I}_{ij}^{\rm eff}
=\frac{1}{c}
\int
\left(
T_{\rm eff}^{i0}x'_j
+T_{\rm eff}^{j0}x'_i
\right)d^3x'.
\label{fRT146}
\end{equation}

Taking the time derivative of Eq.~(\ref{fRT146}) once again, we have
\begin{align}
\ddot{I}_{ij}^{\rm eff}
=\frac{1}{c}\int
\left(
\frac{\partial T_{\rm eff}^{i0}}{\partial t}x'_j
+\frac{\partial T_{\rm eff}^{j0}}{\partial t}x'_i
\right)d^3x'.
\end{align}
Owing to the symmetry of the effective energy--momentum
tensor,
$T_{\rm eff}^{i0}=T_{\rm eff}^{0i}$,
and using Eq.~(\ref{fRT143}),
we obtain
\begin{align}
\ddot{I}_{ij}^{\rm eff}
=-\int
\left(
\partial'_k T_{\rm eff}^{ki}x'_j
+\partial'_k T_{\rm eff}^{kj}x'_i
\right)d^3x'.
\end{align}

Integrating by parts once again and using
the condition that the surface terms vanish,
we obtain
\begin{align}
\ddot{I}_{ij}^{\rm eff}
&=\int
\left(
T_{\rm eff}^{ki}\partial'_k x'_j
+T_{\rm eff}^{kj}\partial'_k x'_i
\right)d^3x'
\nonumber\\
&=\int
\left(
T_{\rm eff}^{ki}\delta_{kj}
+T_{\rm eff}^{kj}\delta_{ki}
\right)d^3x'
\nonumber\\
&=\int
\left(
T_{\rm eff}^{ji}+T_{\rm eff}^{ij}
\right)d^3x'
\nonumber\\
&=2\int T_{\rm eff}^{ij}\,d^3x'.
\end{align}

In Minkowski coordinates with the sign convention
$(+,-,-,-)$, we have
$T_{\rm eff}^{ij}=T_{ij}^{\rm eff}$.
Therefore,
\begin{equation}
\int T_{ij}^{\rm eff}\,d^3x'
=\frac{1}{2}\ddot{I}_{ij}^{\rm eff}.
\label{fRT147}
\end{equation}

Substituting Eq.~(\ref{fRT147})
into Eq.~(\ref{fRT139}), we obtain
\begin{equation}
\bar{\gamma}_{ij}(t,\boldsymbol{x})
\simeq-\frac{2G}{c^4D}
\ddot{I}_{ij}^{\rm eff}
\left(t-\frac{D}{c}\right).
\label{fRT148}
\end{equation}

\subsection{Transverse-traceless projection operator}

The transverse-traceless part of the spatial
metric perturbation is denoted by
$\gamma_{ij}^{\rm TT}$ and is constructed to satisfy
the conditions:
\begin{equation}
\partial_i\gamma_{ij}^{\rm TT}=0,
\qquad
\delta_{ij}\gamma_{ij}^{\rm TT}=0.
\label{fRT149}
\end{equation}
For a wave mode propagating in the direction of the unit vector
$\hat{\boldsymbol{n}}$, the transverse condition
is equivalent to
\begin{equation}
n_i\gamma_{ij}^{\rm TT}=0.
\end{equation}

To satisfy the above properties, $\gamma_{ij}^{\rm TT}$ is constructed as follows. We define the projection operator onto the plane
perpendicular to the direction of wave propagation by
\begin{equation}
P_{ij}=\delta_{ij}-n_i n_j,
\qquad
n_i n_i=1.
\label{fRT150}
\end{equation}
For a wave mode with wave vector $\mathbf{K}$, we define the components of the unit vector along
the direction of wave propagation by
$n_i=K_i/K$, where $K=|\mathbf{K}|$.

From the definition
(\ref{fRT150}),
we can easily demonstrate the properties
\begin{equation}
P_{ij}=P_{ji},
\qquad
P_{ik}P_{kj}=P_{ij},
\label{fRT151}
\end{equation}
and
\begin{equation}
n_iP_{ij}=0,
\qquad
P_{ii}=2.
\label{fRT152}
\end{equation}

Indeed,
\begin{align}
P_{ik}P_{kj}
&=(\delta_{ik}-n_i n_k)
  (\delta_{kj}-n_k n_j)
\nonumber\\
&=\delta_{ij}-2n_i n_j
+n_i n_j(n_k n_k)
\nonumber\\
&=\delta_{ij}-n_i n_j
=P_{ij},
\end{align}
and
\begin{equation}
n_iP_{ij}
=n_j-(n_i n_i)n_j=0.
\end{equation}

In addition,
\begin{equation}
P_{ii}=\delta_{ii}-n_i n_i=3-1=2.
\end{equation}

For an arbitrary symmetric tensor $A_{ij}$,
the transverse part of this tensor is defined by
\begin{equation}
A_{ij}^{\perp}=P_{ik}P_{jl}A_{kl}.
\end{equation}

The trace of the transverse tensor is
\begin{align}
\delta_{ij}A_{ij}^{\perp}
&=\delta_{ij}P_{ik}P_{jl}A_{kl}
\nonumber\\
&=P_{ik}P_{il}A_{kl}
=P_{kl}A_{kl}.
\end{align}

Since the transverse space is two-dimensional,
the transverse-traceless part of $A_{ij}$
is defined by
\begin{align}
A_{ij}^{\rm TT}
&=A_{ij}^{\perp}
-\frac{1}{2}P_{ij}
\delta_{mn}A_{mn}^{\perp}
\nonumber\\
&=\left(
P_{ik}P_{jl}
-\frac{1}{2}P_{ij}P_{kl}
\right)A_{kl}.
\label{fRT153}
\end{align}

Equivalently, we define the TT projection operator
in the symmetric form
\begin{equation}
\Lambda_{ij,kl}
=\frac{1}{2}
\left(
P_{ik}P_{jl}
+P_{il}P_{jk}
-P_{ij}P_{kl}
\right).
\label{fRT154}
\end{equation}

Since $A_{kl}=A_{lk}$, we have
\begin{equation}
P_{il}P_{jk}A_{kl}
=P_{ik}P_{jl}A_{lk}
=P_{ik}P_{jl}A_{kl}.
\end{equation}

Therefore, Eq.~(\ref{fRT153})
can be written in the form
\begin{equation}
A_{ij}^{\rm TT}
=\Lambda_{ij,kl}A_{kl}
=\left(
P_{ik}P_{jl}
-\frac{1}{2}P_{ij}P_{kl}
\right)A_{kl}.
\label{fRT155}
\end{equation}

In particular, for the metric perturbation,
we have
\begin{equation}
\gamma_{ij}^{\rm TT}
=\Lambda_{ij,kl}\gamma_{kl}
=\left(
P_{ik}P_{jl}
-\frac{1}{2}P_{ij}P_{kl}
\right)\gamma_{kl}.
\label{fRT156}
\end{equation}

From the properties of $P_{ij}$,
we obtain
\begin{equation}
n_i\Lambda_{ij,kl}=0.
\end{equation}

On the other hand,
\begin{align}
\delta_{ij}\Lambda_{ij,kl}
&=\frac{1}{2}
\left(
P_{ik}P_{il}
+P_{il}P_{ik}
-P_{ii}P_{kl}
\right)
\nonumber\\
&=\frac{1}{2}
\left(2P_{kl}-2P_{kl}\right)
=0.
\end{align}

Therefore,
\begin{equation}
n_i\gamma_{ij}^{\rm TT}=0,
\qquad
\delta_{ij}\gamma_{ij}^{\rm TT}=0,
\end{equation}
consistent with the definition of the
transverse-traceless perturbation.

Furthermore, owing to the symmetry
\begin{align}
\Lambda_{ij,kl}=\Lambda_{kl,ij}
\end{align}
which follows from Eq.~\eqref{fRT154}, we have
\begin{equation}
\Lambda_{ij,kl}\delta_{kl}
=\delta_{kl}\Lambda_{kl,ij}
=0.
\label{fRT157}
\end{equation}
This relation shows that the TT projection operator
eliminates any input tensor component proportional
to $\delta_{kl}$.

\subsection{Transverse-traceless solution of the metric perturbation}

From Eq.~(\ref{fRT135})
and noting that $\eta_{ij}=-\delta_{ij}$,
we have
\begin{equation}
\gamma_{ij}
=\bar{\gamma}_{ij}
+\frac{1}{2}\delta_{ij}\bar{\gamma}.
\end{equation}

Applying the TT projection to both sides
of the above equation, we obtain
\begin{align}
\gamma_{ij}^{\rm TT}
&=\Lambda_{ij,kl}\gamma_{kl}
\nonumber\\
&=\Lambda_{ij,kl}\bar{\gamma}_{kl}
+\frac{1}{2}
\Lambda_{ij,kl}\delta_{kl}\bar{\gamma}.
\end{align}

Using Eq.~(\ref{fRT157}),
we obtain
\begin{equation}
\gamma_{ij}^{\rm TT}
=\Lambda_{ij,kl}\bar{\gamma}_{kl}
=\bar{\gamma}_{ij}^{\rm TT}.
\label{fRT158}
\end{equation}

Thus, the metric perturbation and the trace-reversed
perturbation have the same transverse-traceless part.

Substituting the solution
(\ref{fRT148})
into Eq.~(\ref{fRT158}),
we obtain
\begin{equation}
\gamma_{ij}^{\rm TT}(t,\boldsymbol{x})
\simeq-\frac{2G}{c^4D}
\Lambda_{ij,kl}
\ddot{I}_{kl}^{\rm eff}
\left(t-\frac{D}{c}\right).
\label{fRT159}
\end{equation}

Next, we define the trace-free quadrupole moment
of the effective energy distribution by
\begin{equation}
Q_{ij}^{\rm eff}
=I_{ij}^{\rm eff}
-\frac{1}{3}\delta_{ij}I_{kk}^{\rm eff}.
\label{fRT160}
\end{equation}

Using Eq.~(\ref{fRT144}),
we have the explicit expression
\begin{equation}
Q_{ij}^{\rm eff}(t)
=\frac{1}{c^2}
\int T_{\rm eff}^{00}(t,\boldsymbol{x}')
\left(
x'_i x'_j
-\frac{1}{3}r'^2\delta_{ij}
\right)d^3x',
\label{fRT161}
\end{equation}
where
$r'^2=\delta_{kl}x'_k x'_l$. This quadrupole moment satisfies the trace-free condition
\begin{equation}
\delta_{ij}Q_{ij}^{\rm eff}=0.
\end{equation}

From Eq.~(\ref{fRT160}),
we have
\begin{equation}
I_{kl}^{\rm eff}
=Q_{kl}^{\rm eff}
+\frac{1}{3}\delta_{kl}I_{mm}^{\rm eff}.
\end{equation}

Taking the second time derivative
and applying the TT projection, we obtain
\begin{align}
\Lambda_{ij,kl}\ddot{I}_{kl}^{\rm eff}
={}&\Lambda_{ij,kl}\ddot{Q}_{kl}^{\rm eff}
\nonumber\\
&+\frac{1}{3}
\Lambda_{ij,kl}\delta_{kl}
\ddot{I}_{mm}^{\rm eff}.
\end{align}

Once again, using Eq.~(\ref{fRT157}),
we obtain
\begin{equation}
\Lambda_{ij,kl}\ddot{I}_{kl}^{\rm eff}
=\Lambda_{ij,kl}\ddot{Q}_{kl}^{\rm eff}.
\label{fRT162}
\end{equation}

Substituting Eq.~(\ref{fRT162})
into Eq.~(\ref{fRT159}), we have
\begin{equation}
\gamma_{ij}^{\rm TT}(t,\boldsymbol{x})
\simeq-\frac{2G}{c^4D}
\Lambda_{ij,kl}(\hat{\boldsymbol{n}})
\ddot{Q}_{kl}^{\rm eff}
\left(t-\frac{D}{c}\right).
\label{fRT163}
\end{equation}

Finally, using the notation
\begin{equation}
\left[\ddot{Q}_{ij}^{\rm eff}\right]^{\rm TT}
\equiv
\Lambda_{ij,kl}\ddot{Q}_{kl}^{\rm eff},
\end{equation}
we obtain the quadrupole radiation solution
for gravitational waves
\begin{equation}
\gamma_{ij}^{\rm TT}(t,\boldsymbol{x})
=-\frac{2G}{c^4D}
\left[
\ddot{Q}_{ij}^{\rm eff}
\left(t-\frac{D}{c}\right)
\right]^{\rm TT}.
\label{fRT164}
\end{equation}

Here, the equality is understood at leading
quadrupole order in the far wave zone.

The result (\ref{fRT164})
has the same form as the quadrupole radiation formula
in Einstein's general theory of relativity,
with the quadrupole moment of the ordinary matter
distribution replaced by the effective quadrupole moment
$Q_{ij}^{\rm eff}$.

This is a consequence of the fact that the field equation
of the model can be expressed
in the form of Einstein's field equation with
the effective energy--momentum tensor.

It should be noted that the above derivation is performed
in the weak-field and slow-motion approximations,
for an isolated source and at leading
quadrupole order. For self-gravitating systems,
when the nonlinear contributions of the gravitational field
are of the same order as the stresses of the source,
an appropriate conserved total source must be used,
including the contributions of the gravitational field,
as in the gravitational radiation formalism
of general relativity.

\section{Tensor transfer function equation and asymptotic solutions}
\label{fRT176}

In terms of conformal time $d\eta=dt/a$, the mode equation \eqref{fRT110} becomes
\begin{equation}
\chi_K''+2\frac{a'}a\chi_K'+c^2K^2\chi_K=0.
\end{equation}
The primes denote derivatives with respect to the variable $ \eta $. Setting $v_K=a\chi_K$, we obtain
\begin{equation}
v_K''+\left(c^2K^2-\frac{a''}{a}\right)v_K=0,
\qquad \frac{a''}{a}=(1-q)a^2H^2. \label{vK}
\end{equation}
When $\xi_K\gg1$, that is, $c^2K^2\gg |a''/a|$, neglecting the term $ a''/a $ in Eq.~\eqref{vK}, the solution of the equation is
\begin{align}
v_K=A_K\cos(cK\eta+\varphi_K),
\end{align}
from which Eq.~\eqref{fRT116} follows.


\begin{thebibliography}{99}

\bibitem{VanKy:2026mdt}
P.~Van Ky,
\textit{``Metric variation of the energy-momentum tensor of a perfect fluid and its applications to cosmology and neutron stars,''}
Eur. Phys. J. C \textbf{86}, no.8, 912 (2026).

\bibitem{Gialamas:2025pwv}
I.~D.~Gialamas, G.~H{\"u}tsi, M.~Raidal, J.~Urrutia, M.~Vasar and H.~Veerm{\"a}e,
\textit{``Quintessence and phantoms in light of DESI 2025,''}
Phys. Rev. D \textbf{112}, no.6, 063551 (2025)
[arXiv:2506.21542 [astro-ph.CO]].

\bibitem{VanRaamsdonk:2025wvj}
M.~Van Raamsdonk and C.~Waddell,
\textit{``Suggestions of decreasing dark energy from supernova and BAO data: an update,''} JCAP \textbf{06} (2024) 047
[arXiv:2505.10662 [astro-ph.CO]].



\bibitem{DESI:2025wyn}
G.~Gu \textit{et al.} [DESI],
\textit{``Dynamical dark energy in light of the DESI DR2 baryonic acoustic oscillations measurements,''}
Nature Astron. \textbf{9}, no.12, 1879-1889 (2025)
[erratum: Nature Astron. \textbf{9}, no.12, 1898 (2025)]
[arXiv:2504.06118 [astro-ph.CO]].

\bibitem{DESI:2025zgx}
M.~Abdul Karim \textit{et al.} [DESI],
\textit{``DESI DR2 results. II. Measurements of baryon acoustic oscillations and cosmological constraints,''}
Phys. Rev. D \textbf{112}, no.8, 083515 (2025)
[arXiv:2503.14738 [astro-ph.CO]].

\bibitem{Wang:2025bkk}
D.~Wang and D.~Mota,
\textit{``Did DESI DR2 truly reveal dynamical dark energy?,''}
Eur. Phys. J. C \textbf{85}, no.11, 1356 (2025)
[arXiv:2504.15222 [astro-ph.CO]].

\bibitem{Planck:2018vyg}
N.~Aghanim \textit{et al.} [Planck],
\textit{``Planck 2018 results. VI. Cosmological parameters,''}
Astron. Astrophys. \textbf{641}, A6 (2020)
[erratum: Astron. Astrophys. \textbf{652}, C4 (2021)]
[arXiv:1807.06209 [astro-ph.CO]].


\bibitem{Riess:2021jrx}
A.~G.~Riess, W.~Yuan, L.~M.~Macri, D.~Scolnic, D.~Brout, S.~Casertano, D.~O.~Jones, Y.~Murakami, L.~Breuval and T.~G.~Brink, \textit{et al.}
\textit{``A Comprehensive Measurement of the Local Value of the Hubble Constant with 1 km $ s^{-1} $ $ Mpc^{-1} $ Uncertainty from the Hubble Space Telescope and the SH0ES Team,''}
Astrophys. J. Lett. \textbf{934}, no.1, L7 (2022)
[arXiv:2112.04510 [astro-ph.CO]].

\bibitem{Breuval:2024lsv}
L.~Breuval, A.~G.~Riess, S.~Casertano, W.~Yuan, L.~M.~Macri, M.~Romaniello, Y.~S.~Murakami, D.~Scolnic, G.~S.~Anand and I.~Soszy{\'n}ski,
\textit{``Small Magellanic Cloud Cepheids Observed with the Hubble Space Telescope Provide a New Anchor for the SH0ES Distance Ladder,''}
Astrophys. J. \textbf{973}, no.1, 30 (2024)
[arXiv:2404.08038 [astro-ph.CO]].

\bibitem{Li:2025ife}
S.~Li, A.~G.~Riess, D.~Scolnic, S.~Casertano and G.~S.~Anand,
\textit{``JAGB 2.0: Improved Constraints on the J-region Asymptotic Giant Branch{\textendash}based Hubble Constant from an Expanded Sample of JWST Observations,''}
Astrophys. J. \textbf{988}, no.1, 97 (2025)
[arXiv:2502.05259 [astro-ph.CO]].

\bibitem{Hart:2019dxi}
L.~Hart and J.~Chluba,
\textit{``Updated fundamental constant constraints from Planck 2018 data and possible relations to the Hubble tension,''}
Mon. Not. Roy. Astron. Soc. \textbf{493}, no.3, 3255-3263 (2020)
[arXiv:1912.03986 [astro-ph.CO]].

\bibitem{Krishnan:2020vaf}
C.~Krishnan, E.~{\'O}.~Colg{\'a}in, M.~M.~Sheikh-Jabbari and T.~Yang,
\textit{``Running Hubble Tension and a H0 Diagnostic,''}
Phys. Rev. D \textbf{103}, no.10, 103509 (2021)
[arXiv:2011.02858 [astro-ph.CO]].

\bibitem{Harko:2011kv}
T.~Harko, F.~S.~N.~Lobo, S.~Nojiri and S.~D.~Odintsov,
\textit{``$f(R,T)$ gravity,''}
Phys. Rev. D \textbf{84}, 024020 (2011)
[arXiv:1104.2669 [gr-qc]].



\bibitem{Boyle:2005se}  
L.~A.~Boyle and P.~J.~Steinhardt,
\textit{``Probing the early universe with inflationary gravitational waves,''}
Phys. Rev. D \textbf{77}, 063504 (2008)
[arXiv:astro-ph/0512014 [astro-ph]].

\bibitem{Micheletti:2025cit}
S.~M.~R.~Micheletti,
\textit{``Primordial gravitational waves: Model effects on time evolution and spectrum,''}
Phys. Dark Univ. \textbf{48}, 101869 (2025)
[arXiv:2502.16643 [gr-qc]].

\bibitem{Ananda:2007xh}  
K.~N.~Ananda, S.~Carloni and P.~K.~S.~Dunsby,
\textit{``The Evolution of cosmological gravitational waves in f(R) gravity,''}
Phys. Rev. D \textbf{77}, 024033 (2008)
[arXiv:0708.2258 [gr-qc]].

\bibitem{Sharif:2019hyl}
M.~Sharif and A.~Siddiqa,
\textit{``Propagation of polar gravitational waves in $f (R,T)$ scenario,''}
Gen. Rel. Grav. \textbf{51}, no.6, 74 (2019)
[arXiv:1907.05714 [gr-qc]].





\bibitem{Moresco:2016mzx}
M.~Moresco, L.~Pozzetti, A.~Cimatti, R.~Jimenez, C.~Maraston, L.~Verde, D.~Thomas, A.~Citro, R.~Tojeiro and D.~Wilkinson,
\textit{``A 6{\%} measurement of the Hubble parameter at $z\sim0.45$: direct evidence of the epoch of cosmic re-acceleration,''}
JCAP \textbf{05}, 014 (2016)
[arXiv:1601.01701 [astro-ph.CO]].

\bibitem{Jimenez:2023flo}
R.~Jimenez, M.~Moresco, L.~Verde and B.~D.~Wandelt,
\textit{``Cosmic chronometers with photometry: a new path to H(z),''}
JCAP \textbf{11}, 047 (2023)
[arXiv:2306.11425 [astro-ph.CO]].

\bibitem{Loubser:2025fzl}
S.~I.~Loubser,
\textit{``Measuring the expansion history of the Universe with DESI cosmic chronometers,''}
Mon. Not. Roy. Astron. Soc. \textbf{544}, no.4, 3064-3075 (2025)
[arXiv:2511.02730 [astro-ph.CO]].

\bibitem{Myrzakulov:2024auu}
Y.~Myrzakulov, O.~Donmez, M.~Koussour, S.~Muminov, S.~Bekchanov and J.~Rayimbaev,
\textit{``Model-independent parameterization of H(z) and its implications for cosmic evolution,''}
JHEAp \textbf{43}, 209-216 (2024)

\bibitem{Hu:2025fsz}
J.~Hu, X.~Jia, D.~Gao, J.~Gao, B.~Gao and F.~Wang,
\textit{``Constraints on transition redshift utilizing the latest H(z) measurements and comments on the Hubble tension,''}
Mon. Not. Roy. Astron. Soc. \textbf{542}, no.2, 1063-1075 (2025)
[arXiv:2508.05389 [astro-ph.CO]].


\bibitem{Hu:2022kes}
J.~P.~Hu and F.~Y.~Wang,
\textit{``Revealing the late-time transition of H0: relieve the Hubble crisis,''}
Mon. Not. Roy. Astron. Soc. \textbf{517}, no.1, 576-581 (2022)
[arXiv:2203.13037 [astro-ph.CO]].

\bibitem{Jia:2022ycc}
X.~D.~Jia, J.~P.~Hu and F.~Y.~Wang,
\textit{``Evidence of a decreasing trend for the Hubble constant,''}
Astron. Astrophys. \textbf{674}, A45 (2023)
[arXiv:2212.00238 [astro-ph.CO]].


\bibitem{Li:2025ops}   
J.~X.~Li and S.~Wang,
\textit{``Reconstructing dark energy with model independent methods after DESI DR2,''}
Eur. Phys. J. C \textbf{85}, no.11, 1308 (2025)
[arXiv:2506.22953 [astro-ph.CO]].

\bibitem{Dolgov:2003px}
A.~D.~Dolgov and M.~Kawasaki,
\textit{``Can modified gravity explain accelerated cosmic expansion?,''}
Phys. Lett. B \textbf{573}, 1-4 (2003)
[arXiv:astro-ph/0307285 [astro-ph]].

\bibitem{Faraoni:2006sy}
V.~Faraoni,
\textit{``Matter instability in modified gravity,''}
Phys. Rev. D \textbf{74}, 104017 (2006)
[arXiv:astro-ph/0610734 [astro-ph]].

\bibitem{Maggiore2008} 
M. Maggiore, \textit{Gravitational Waves,
Vol. 1: Theory and Experiments}, Oxford University Press, Oxford, 2008.

\bibitem{Maggiore2018}
M. Maggiore,
\textit{Gravitational Waves, Vol. 2: Astrophysics and Cosmology},
Oxford University Press, Oxford, 2018.

\end{thebibliography}
\end{document}